%% file: main.tex
\documentclass[pdflatex,iicol,twocolumn,sn-mathphys-num]{sn-jnl}
\usepackage{amsmath,amssymb,amsfonts}
\usepackage{algorithmic}
\usepackage{graphicx}
\usepackage{textcomp}
\usepackage{xcolor}

\usepackage{amsmath, calc}
\usepackage{graphicx}
\usepackage{tcolorbox}
\usepackage{multirow}
\usepackage{url}
\usepackage{hyperref}
\usepackage{textcomp}
\usepackage{placeins}
\usepackage{fontawesome}
\usepackage{comment}
\usepackage{tabularx}
\usepackage{enumitem}
\usepackage{booktabs}
\usepackage{hyperref}
\usepackage{framed}
\usepackage{tcolorbox}
\usepackage{fancybox} 
\usepackage{tabularx}
\usepackage{makecell}
\usepackage{multirow}
\usepackage{csquotes}
\usepackage{graphicx}
\usepackage{multicol}
\usepackage{colortbl}
\usepackage{fancybox,framed}
\usepackage{soul}
\usepackage{array} 
\usepackage{subcaption}
\usepackage{amsthm}
\usepackage{lmodern} 
\usepackage[T1]{fontenc}

\usepackage{pgfplots}
\pgfplotsset{compat=1.18}

\theoremstyle{plain}

\theoremstyle{remark}

\theoremstyle{definition}

\ifdefined\XeTeXversion
\usepackage{newunicodechar}
\newunicodechar{’}{'}
\newunicodechar{‘}{`}
\newunicodechar{–}{--}
\newunicodechar{—}{---}
\newunicodechar{“}{``}
\newunicodechar{”}{''}
\fi
\definecolor{revision}{RGB}{128,0,128}

\begin{document}

\title[Eliciting Explainability Requirements]{Eliciting Explainability Requirements: Comparing Methods and the Role of Taxonomy Use}

\author*[1]{\fnm{Martin} \sur{Obaidi}}\email{martin.obaidi@inf.uni-hannover.de}
\author[1]{\fnm{Jakob} \sur{Droste}}\email{jakob.droste@inf.uni-hannover.de}
\author[1]{\fnm{Hannah} \sur{Deters}}\email{hannah.deters@inf.uni-hannover.de}
\author[1]{\fnm{Marc} \sur{Herrmann}}\email{marc.herrmann@inf.uni-hannover.de}
\author[1]{\fnm{Raymond} \sur{Ochsner}}\email{raymond.ochsner@stud.uni-hannover.de}
\author[2]{\fnm{Jil} \sur{Klünder}}\email{jil.kluender@fhdw.de}
\author[1]{\fnm{Kurt} \sur{Schneider}}\email{kurt.schneider@inf.uni-hannover.de}
\affil*[1]{\orgname{Leibniz University Hannover},
\orgdiv{Software Engineering Group},
\orgaddress{\city{Hannover}, \country{Germany}}}
\affil[2]{\orgname{University of Applied Sciences FHDW Hannover},
\orgaddress{\city{Hannover}, \country{Germany}}}

\abstract{
Modern software systems are growing increasingly complex and opaque, highlighting the need for transparency, user trust, and regulatory compliance. As such, explainability has become a key non-functional requirement, making systems more understandable and, in turn, more trustworthy. Eliciting explainability requirements is challenging because users may overreport explanation needs, for example due to hypothetical bias and a why-not mentality. Requirements elicitation methods also differ in structure and in the type and granularity of data they produce, which affects how requirements engineers analyze and consolidate the resulting requirements.
In this work, we examine the efficiency and effectiveness of three traditional elicitation methods -- (1) focus groups, (2) interviews, and (3) online surveys. Furthermore, we assess the role and reliability of taxonomy usage in structuring and improving the elicitation process.
We report on a case study at a large German IT consulting company, eliciting explanation needs for a web-based personnel management software. In this context, we conducted and analyzed a total of two focus groups, 18 interviews, and an online survey with 188 valid responses.
Our findings indicate that interviews yielded the highest number of distinct needs per participant and the highest time- and effort-normalized yields in this case study. Surveys elicited the highest overall number of needs, with more repetition across responses. Delayed taxonomy introduction was associated with more distinct needs per participant than direct introduction in the qualitative sessions. This pattern is suggestive: the independent timing comparison comprises nine interviews and one focus group per condition, and the survey used only the delayed procedure.
Overall participant--analyst agreement was descriptively higher with delayed taxonomy introduction in the focus groups and interviews, although the difference in interview medians was small. Some categories remained difficult for participants to distinguish. These observations support further evaluation of an initial open elicitation phase followed by taxonomy-based prompting and categorization. Combining interviews and surveys may balance normalized yield and broader participation.
}


\maketitle

\noindent{\small\itshape Author manuscript accepted for publication in
Requirements Engineering. See the
\href{https://doi.org/10.1007/s00766-026-00482-9}{publisher's Version of Record}.}\par\medskip

\section{Introduction}
\label{sec:intro}
As the complexity of modern software systems continues to increase, explainability is gaining importance as a non-functional requirement (NFR) in software engineering~\cite{kohl2019explainability,chazette2020explainability}. Explainability requirements may concern and affect different system aspects~\cite{chazette2021exploring,droste2024taxonomy,droste2025operationaltaxonomy}, such as privacy~\cite{brunotte2023context,brunotte2023privacy}, security~\cite{vigano2020explainable}, human-computer interaction~\cite{deters2024UXandExplainability,obaidi2025explanationneeds}, or artificial intelligence~\cite{adadi2018peeking}. As such, the effective implementation of system-integrated explanations depends on the use of appropriate requirements engineering techniques for identifying and operationalizing suitable explanations~\cite{chazette2022can}. These explainability requirements may be elicited via a variety of different methods~\cite{chazette2022can}. More generally, prior requirements engineering research has shown that the choice of elicitation technique should itself be treated as a systematic decision problem. In particular, framework-oriented work has emphasized that the appropriateness of a technique depends on situational characteristics such as stakeholder availability, domain knowledge, project constraints, and the type of knowledge to be acquired~\cite{maiden1996acquisition,hickey2003elicitation,hickey2003elicitationselection}. This is especially relevant for explainability requirements, which are strongly shaped by stakeholder perspective and context of use. 

One approach is to analyze direct user feedback~\cite{anders2023userfeedback,anders2022mentalmodels}, such as app store reviews, support channels like emails, or help-desk queries~\cite{obaidi2025explanationneeds,unterbusch2023explanation,obaidi2026usefulness}. Alternatively, more traditional methods such as surveys, interviews, and workshops or focus groups can be employed~\cite{chazette2022can}. Depending on the method, the elicited requirements differ in number, depth, and quality~\cite{zowghi2005requirements}. Earlier empirical work has already shown that elicitation performance can vary substantially depending on how information is solicited and structured. For example, Agarwal and Tanniru compared structured and unstructured interviewing and found advantages of structured interviewing with respect to both efficiency and effectiveness~\cite{agarwal1990interviewing}. Browne and Rogich compared different prompting techniques for user requirements elicitation and showed that theory-driven prompting can increase the quantity of elicited requirements~\cite{browne01elicitation}. Likewise, Marakas and Elam demonstrated that semantically structured questioning can improve the correctness of logical representations derived during requirements analysis~\cite{marakas1998requirements}. These studies indicate that differences between elicitation approaches are not limited to the choice of method alone, but also concern the internal structuring of the elicitation process. Similar observations have been made in adjacent requirements engineering contexts. Existing research in security requirements engineering has revealed that different elicitation methods have distinct strengths~\cite{fabian2010comparison}. Related work in the context of explainability has shown that while methods like surveys and questionnaires yield quantitative data that provide an insightful overview, qualitative data from interviews or workshops provide the detailed feedback needed to implement explanations sensibly~\cite{droste2023designing}.

To facilitate the efficient handling of explainability requirements, requirements engineers can use taxonomies, i.e., structured classification systems that organize concepts into categories and subcategories, to classify user needs based on system-specific or general elements~\cite{droste2024taxonomy,unterbusch2023explanation,droste2025operationaltaxonomy}. Related work has long emphasized the value of structured, hierarchical organization of knowledge during elicitation. For example, laddering has been proposed as a structured questioning technique for deriving hierarchies of concepts in knowledge acquisition. Although laddering is methodologically distinct from a taxonomy, both approaches highlight the usefulness of hierarchical structuring when eliciting and organizing knowledge~\cite{corbridge1994taxonomy}. In requirements elicitation, taxonomies can help stakeholders understand what kinds of requirements exist and what they entail, and they can provide a shared terminology for discussing elicited needs~\cite{droste2024taxonomy,droste2025operationaltaxonomy}. Furthermore, taxonomies may be used for automation in requirements management, as demonstrated in recent research~\cite{obaidi2025explanationneeds}.

To investigate the efficiency and effectiveness of different elicitation methods for collecting explainability requirements, this paper examines three commonly used manual approaches: focus groups, interviews, and online surveys. In conducting this study, we utilized the explanation need taxonomy developed by Droste et al.~\cite{droste2024taxonomy} to structure and support the elicitation process. To understand how these methods compare to each other, we conducted a case study at a large German IT consulting company, utilizing a web-based personnel management software as the case. We applied these three methods in multiple iterations with stakeholders at the case company to capture their explainability requirements. To gain additional insights into how taxonomy usage affects the completeness, structure, and diversity of elicited explanation needs, we investigated the impact of introducing the explainability need taxonomy during the data collection process.

While Droste et al.~\cite{droste2025operationaltaxonomy} have demonstrated their taxonomy’s conceptual soundness in a controlled research setting, it remains unclear to what extent users understand and apply the taxonomy’s categories consistently in practice. Moreover, no prior study has validated lay users’ categorizations against those of a professional requirements analyst, which would provide insights into the taxonomy’s interpretability and practical usability. 

To address this gap, we designed our study such that participants not only elicited their own explanation needs but also categorized them according to the taxonomy. This allowed us to assess both how consistently users applied the taxonomy among themselves and how closely their categorizations aligned with those of the requirements analyst.

This work extends our study reported at the \textit{33rd IEEE International Requirements Engineering Conference (RE'25)}~\cite{obaidi2025elicitation}. The conference paper reported the comparison of focus groups, interviews, and surveys, including the number, diversity, category distribution, redundancy, and overlap of explanation needs and the timing of taxonomy introduction. These analyses form the basis of RQ1--RQ4 in the present paper. The present paper examines these aspects alongside the reliability of taxonomy-based categorization. Both versions draw on the same case study: two focus groups, 18 interviews, and 188 valid survey responses. No additional participants or elicitation sessions were recruited for the journal extension.

The journal extension adds an evaluation of how reliably participants apply the taxonomy, addressed by the new RQ5 and RQ6. Participant categorizations collected in the same study are compared with the analyst's classifications and, in the focus groups, with those of other participants. This evaluates the taxonomy's interpretability and practical usability beyond the elicitation yields reported at RE'25.

The contributions added in this journal extension are:
\begin{itemize}
    \item An explicit Goal--Question--Metric (GQM) mapping for the expanded set of six research questions, distinguishing elicitation performance from categorization reliability.
    \item Chance-corrected reliability analyses at main-category and subcategory levels: Fleiss' $\kappa$ among focus-group participants, and Cohen's $\kappa$ between participants or group-majority classifications and the requirements analyst.
    \item Descriptive participant--analyst matching rates for the survey, supplemented by an exploratory analysis of self-reported role group and software usage frequency.
    \item Implications of these reliability results for category clarification, facilitation, and cautious interpretation of taxonomy-based elicitation findings.
\end{itemize}

These findings provide context-specific estimates of how consistently stakeholders interpret and apply explanation need categories. They identify both areas of agreement and limitations in the taxonomy’s interpretability, rather than establishing its reliability across settings.

The rest of this paper is structured as follows: Section~\ref{sec:background} reviews relevant background and related work. The study design is presented in Section~\ref{sec:research}. Section~\ref{sec:results} outlines the results of the study, which are analyzed and discussed in Section~\ref{sec:discussion}. Finally, the conclusions are drawn in Section~\ref{sec:conclusion}.

\section{Background and Related Work}
\label{sec:background}

\subsection{Software Explainability} \label{sec:software-explainability}
Software explainability refers to the ability of a software system to provide explanations that make relevant system aspects understandable to its stakeholders~\cite{chazette2021exploring,chazette2020explainability}. In recent years, it has become an increasingly important research topic, especially in requirements engineering~\cite{chazette2021exploring,chazette2022can,chazette2020explainability,kohl2019explainability}.

One challenge in this field is the high degree of individuality in users' needs for explanation~\cite{ramos2021modeling}. In addition, different stakeholders (e.g., engineers, end-users, legal professionals) require different types of explanations~\cite{kohl2019explainability}. This heterogeneity makes explainability requirements difficult to elicit and specify, because the relevant explanatory content depends on the stakeholder, the usage context, and the system aspect to be explained. In particular, it is important not to overestimate users' needs, as explanations may also negatively affect other non-functional requirements~\cite{chazette2021exploring}. For example, Chazette et al.~\cite{chazette2020explainability} revealed that explainability can impair a system's usability. Furthermore, explanations can negatively impact user experience~\cite{deters2024UXandExplainability}, causing stress~\cite{gruning2024stressful} and increasing users' cognitive load~\cite{nunes2017systematic}.
Chazette et al.~\cite{chazette2020explainability} proposed user-centered design techniques to mitigate these negative effects and recommended balancing the costs and benefits of providing explanations. Köhl et al.~\cite{kohl2019explainability} suggested treating explainability requirements as trade-offs during development.

To facilitate the handling of explainability requirements, several taxonomies have been created in previous work~\cite{unterbusch2023explanation, droste2024taxonomy}. Unterbusch et al.~\cite{unterbusch2023explanation} developed a taxonomy for explanation needs derived from app reviews, distinguishing between primary and secondary concerns. Droste et al.~\cite{droste2024taxonomy} created a taxonomy for explanation needs in everyday software systems using an online survey. They found that the categories \textit{interaction} and \textit{system behavior} were the most prevalent explanation needs in everyday software. Speith~\cite{speith2022XAITaxonomies} reviewed eleven existing explainability taxonomies and provided recommendations for their development.

Chazette et al.~\cite{chazette2022can} identified six key activities for developing explainable systems, which they validated through interviews with 19 practitioners. They emphasized that existing user-centered practices could be effectively utilized to gather and implement explainability requirements.

\subsection{Requirement Elicitation}

\subsubsection{Elicitation of Explainability Requirements}
\label{sec:elicitation-of-explainability-requirements}
In recent years, the elicitation of explainability requirements has gained increasing attention~\cite{droste2024taxonomy, unterbusch2023explanation,obaidi2025mood,obaidi2025explanationneeds,deters2024qualitymodel,obaidi2025explainreqs,obaidi2025appfeatures,deters2025metrics,deters2025explanationcatalog,obaidi2025appknowledge}. Identifying the need for explanations is challenging because directly asking users what explanations they require may introduce hypothetical bias~\cite{hypotheticalBiasPlott} and the so-called \textit{why-not mentality}~\cite{droste2023designing}. The \textit{why-not mentality} refers to users' tendency to always answer affirmatively when asked whether they need an explanation, as they do not perceive any negative consequences. To mitigate these biases, Deters et al.~\cite{deters2024pulse} attempted to objectively detect the need for explanations using biometric data. However, their results showed that biometric data is not yet a reliable predictor of explanation needs. A complementary experimental approach induces explanation needs through mental-model conflicts created by erroneous tutorial material~\cite{droste2026misunderstandings}, allowing researchers to observe needs during interaction rather than relying solely on hypothetical questions.

Ramos et al.~\cite{ramos2021modeling} sought to support the elicitation process by developing explainability personas. Based on the responses of 61 users to a questionnaire, they identified five distinct personas to represent different explanation needs.

To systematically categorize explanation needs, Droste et al.~\cite{droste2024taxonomy,droste2025operationaltaxonomy} conducted an online survey with 84 participants, identifying explanation needs in everyday software systems. The taxonomy used in the present study distinguishes seven main categories: \textit{System behavior}, \textit{Interaction}, \textit{Missing feature}, \textit{Domain knowledge}, \textit{Business}, \textit{Privacy \& security}, and \textit{User interface}. These are the seven categories represented in our study materials and results tables.

To initiate a structured requirements engineering process for explainability, Chazette et al.~\cite{chazette2022framework} developed a quality framework for explainability, summarizing external dependencies, characteristics of explanations, and evaluation methods. Their framework facilitates the analysis, operationalization, and assessment of explainability requirements and was validated through a case study involving a navigation app. Complementary guideline-based workflows support the formulation and quality checking of explainability requirements~\cite{obaidi2026guidelineReq} and software explanations~\cite{obaidi2026guidelineExp}. These approaches address the quality of the resulting artifacts, whereas the present study compares elicitation yields and categorization agreement.

\subsubsection{Requirement Elicitation in General}
The elicitation of requirements is a fundamental phase in requirements engineering, as it lays the foundation for all subsequent development activities~\cite{pacheco2018requirements}. The integration of stakeholders is crucial at this stage, as the software must be designed according to their needs and expectations~\cite{mishra2008successful}. Various methods exist for requirement elicitation, including interviews, surveys, observations, focus groups, brainstorming, and prototyping~\cite{younas2017non, alflen2020model, pacheco2018requirements}.

For complex projects with frequently changing requirements, Mishra et al.~\cite{mishra2008successful} recommend combining interviews, workshops, and iterative development to improve requirement accuracy and completeness.

Younas et al.~\cite{younas2017non} highlighted the need to address non-functional requirements (NFRs) early in the software development process, as they influence technology selection, hardware allocation, and security standards.

\subsubsection{Comparison of Elicitation Methods}
\label{sec:anforderungserhebung-qualitative-oder-quantitative-erhebungsmethoden}

Prior research has shown that elicitation techniques differ in how effectively and efficiently they support requirements discovery and structuring~\cite{alflen2020model}. Earlier empirical work has already compared different ways of structuring elicitation and questioning. Agarwal and Tanniru~\cite{agarwal1990interviewing} compared structured and unstructured interviewing in the context of knowledge acquisition and reported improved efficiency and effectiveness for the structured interview format. Marakas and Elam~\cite{marakas1998requirements} examined semantic structuring in analyst questioning and found that certain question types were associated with more accurate logical representations during requirements analysis. Browne and Rogich~\cite{browne01elicitation} compared different prompting techniques for requirements elicitation and showed that theory-driven prompting can elicit a greater quantity of requirements than alternative questioning schemes.

In addition to studies on interview and prompting structure, Burton et al.~\cite{burton1990elicitation} compared multiple knowledge elicitation techniques across domains and levels of expertise, including interviews and protocol-based approaches. Their results suggest that elicitation techniques differ not only in efficiency, but also in the type and amount of knowledge they uncover. Taken together, these studies indicate that elicitation outcomes are influenced both by the overall method chosen and by the way the interaction is structured internally.

In parallel to empirical comparisons of elicitation techniques, previous work has also proposed frameworks for selecting suitable methods. For example, several framework-oriented studies emphasize that elicitation outcomes depend not only on the intrinsic strengths of individual methods, but also on whether the chosen method fits the situational characteristics of the project~\cite{maiden1996acquisition,hickey2003elicitation,hickey2003elicitationselection}.

Anwar and Razali~\cite{anwar2012practical} conducted an empirical study to establish practical guidelines for selecting requirement elicitation methods. They identified four main factors influencing the choice of methods: technical characteristics, stakeholder traits, requirement sources, and the project environment. Their study found that experts prefer conversational methods, such as interviews and workshops, when users have deep domain knowledge~\cite{anwar2012practical}. Conversely, questionnaires are more suitable when analysts possess some knowledge of the system, as they can guide users through the questions more effectively~\cite{anwar2012practical}.

Pacheco et al.~\cite{pacheco2018requirements} conducted a systematic literature review on frequently used elicitation methods. They found that approximately 22\% of the studies employed more than one method, suggesting that combining multiple approaches is beneficial. However, they did not provide specific recommendations on how to integrate these methods, noting that each has unique advantages in different situations.

Alflen et al.~\cite{alflen2020model} examined various requirement elicitation methods and developed a model analyzing the impact of team involvement and the number of techniques used. They conducted a systematic literature review to identify the most common and effective techniques, such as interviews, questionnaires, use cases, brainstorming, scenarios, prototypes, focus groups, workshops, Joint Application Development (JAD), and user stories. The model, applied and validated in an experimental framework with 53 students, showed that the selection and combination of the right techniques, along with active user involvement, can improve the quality and accuracy of collected requirements~\cite{alflen2020model}.

Overall, prior work provides substantial evidence that elicitation techniques differ in performance and that structured questioning can improve results. However, this literature has largely focused on general requirements analysis, knowledge acquisition, or conceptual modeling tasks. In contrast, little is known about how traditional elicitation methods compare specifically for the elicitation of explainability requirements, and how the timing of taxonomy introduction affects both the diversity of elicited needs and the reliability of taxonomy-based categorization.

\subsection{Selection of Elicitation Methods}
Requirements engineering research indicates that combining multiple elicitation methods can be effective~\cite{alflen2021using,jiang2005combining,sabahat2010iterative}. Beyond general recommendations to combine methods, prior work has also addressed the problem of \emph{how} elicitation techniques should be selected. Maiden and Rugg~\cite{maiden1996acquisition} proposed ACRE, a framework intended to support requirements engineers in choosing acquisition methods systematically rather than relying on familiarity or habit. Their framework emphasizes that no single method is sufficient in isolation and that method selection should take into account factors such as the purpose of requirements, the type of knowledge to be acquired, internal filtering of knowledge, observable phenomena, acquisition context, and interdependencies between methods~\cite{maiden1996acquisition}. 

Hickey and Davis~\cite{hickey2003elicitation} likewise argue that one elicitation technique cannot be expected to work for all situations and investigate how experienced analysts actually choose techniques in practice. Based on in-depth interviews with highly experienced analysts, they show that experts select elicitation techniques based on situational assessments rather than by applying a single default method~\cite{hickey2003elicitation}. In a related paper, Hickey and Davis~\cite{hickey2003elicitationselection} further model elicitation technique selection itself as a knowledge-intensive process that depends on the current state of the requirements as well as characteristics of the problem domain, solution domain, and project context~\cite{hickey2003elicitationselection}. 

These studies are particularly relevant for our work because they highlight that the suitability of an elicitation method is context-dependent and that technique selection should be treated as an explicit design decision rather than an implicit analyst preference.

Against this background, conversational techniques such as interviews are among the most commonly used~\cite{alflen2020model,anwar2012practical}. Workshops, focus groups, and interviews are all considered conversational methods. Interviews are particularly effective when the system involves users with different roles~\cite{anwar2012practical} and are beneficial for gathering detailed information in both global software development and traditional environments~\cite{pacheco2018requirements}. They are often preferred because they foster deeper discussions through direct communication~\cite{anwar2012practical}.

Workshops help resolve discrepancies between users~\cite{anwar2012practical}, encouraging collaboration and discussion~\cite{pacheco2018requirements}, and are often recommended for requirement elicitation~\cite{tiwari2017methodology}. A study by Chazette et al.~\cite{chazette2022can} found that interviews, focus groups, workshops, surveys, and personas are among the most effective methods for eliciting explainability requirements, as reported by experienced IT professionals.

Krüger~\cite{krueger2014focus} defines focus groups as collaborative discussions aimed at elaborating stakeholder opinions, with a moderator facilitating a comfortable environment for discussion. Focus groups are effective for gathering multiple opinions to formalize requirements~\cite{pacheco2018requirements}. Given the aim of this work to identify a broad range of explainability needs, focus groups were considered suitable because users may benefit from an introduction to explainability and moderated discussion can help participants articulate and refine their views.

For large user groups, surveys are recommended~\cite{anwar2012practical}, although they require careful planning of questions~\cite{anwar2012practical}. However, surveys alone are less suitable for analyzing user experience~\cite{fehlmann2013customer}, and should be combined with other methods~\cite{carod2010cognitive,droste2023designing}. Interviews, as the primary method, enhance requirement quality when combined with other techniques~\cite{sabahat2010iterative}. Involving participants with product experience positively impacts requirement elicitation~\cite{engelbrektsson2000eliciting}, which is considered in this work.

\section{Study Design}
\label{sec:research}
We conducted a comparative analysis of three requirement elicitation methods -- focus groups, interviews, and an online survey -- within a company that uses personnel management software. Our objective was to determine which elicitation method is the most effective and efficient for capturing explainability requirements.  

The study was conducted in the industrial context of a large German IT consulting company. The case system was an internally used web-based personnel management software through which employees handled routine HR-related tasks such as maintaining profile and employment data, managing absences and time off, accessing documents, and interacting with related administrative workflows.

\begin{figure*}[htbp]
    \centering
    \includegraphics[width=\linewidth]{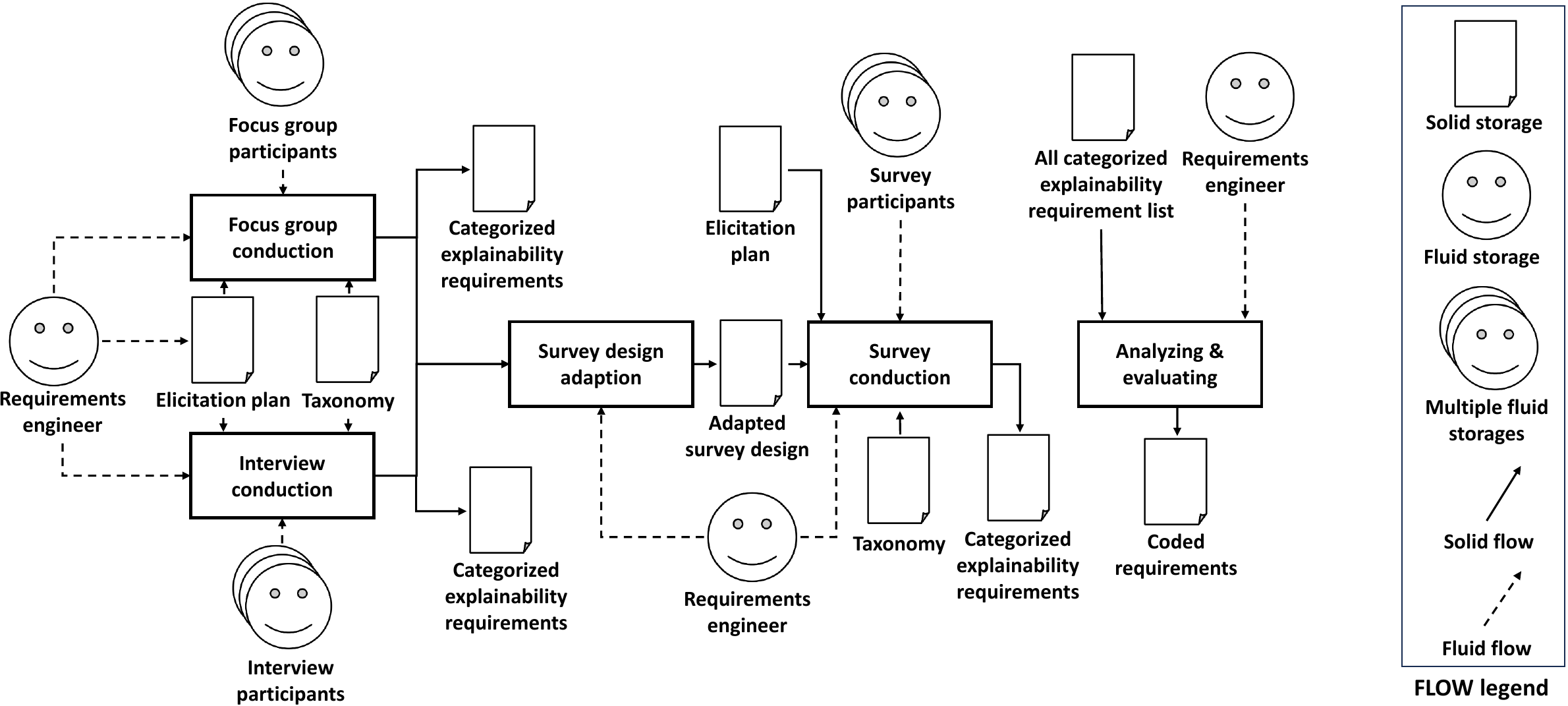}
    \caption{Overview of our research design in FLOW notation~\cite{stapel2009flow}.}
    \label{fig:online-studie}
\end{figure*}

The design of the overall research for this work is illustrated in Figure~\ref{fig:online-studie}. Our process began with a requirements engineer defining a common step-by-step elicitation protocol, including the introduction, background questions, explanation need elicitation tasks, and taxonomy-based categorization activities, which served as the foundation for all three elicitation methods. This included the application of an existing taxonomy for categorizing explanation needs into categories such as \textit{Interaction} or \textit{System behavior}. During each elicitation method, participants were asked to assign their identified explanation needs to one of the taxonomy categories proposed by Droste et al.~\cite{droste2024taxonomy}. Based on the results of the focus groups and interviews, the online survey was conducted using the delayed taxonomy approach, meaning that participants first elicited explanation needs openly and were introduced to the taxonomy only afterward for additional elicitation and categorization. Once the survey was completed, a third categorized list of explanation needs was generated. The lists of needs collected throughout the three elicitation methods were then consolidated, analyzed, and evaluated to address the research questions. Eventually, the evaluation resulted in a comprehensive coded list of explanation needs. 

\subsection{Research Goal and Research Questions}
\label{sec:researchgoal}

We strive to achieve the following goal, formulated using Wohlin et al.'s Goal-Definition Template~\cite{wohlin2024experimentation}, which builds on the GQM template by Basili and Rombach~\cite{basili1988goaltemplate}:\\

\noindent
\fbox{%
\begin{minipage}[t]{\dimexpr\columnwidth-2\fboxsep-2\fboxrule\relax}
\textbf{Research Goal:} \textit{Analyze} the efficiency and effectiveness of different elicitation methods
\textit{for the purpose of} comparing them and identifying the most suitable approach for gathering explanation needs
\textit{with respect to} the elicitation methods focus groups, interviews, and online surveys
\textit{from the point of view of} a requirements engineer
\textit{in the context of} a large German IT consulting company and a web-based personnel management software.
\end{minipage}%
}

We investigate the following research questions:

\begin{itemize}

\item \textbf{RQ1: Which of the elicitation methods (focus groups, interviews, or online surveys) is the most \textit{efficient} for collecting explainability requirements?}
Answering this research question will help us identify which data collection method optimizes resource usage, such as time and effort, while collecting explainability requirements from users.

\item \textbf{RQ2: Which of the elicitation methods (focus groups, interviews, or online surveys) is the most \textit{effective} for collecting explainability requirements?}
This question will allow us to determine which method yields the most comprehensive and diverse set of elicited explanation needs.

\item \textbf{RQ3: How do the \textit{results} from the focus groups, interviews, and online survey \textit{differ}?}
By addressing this question, we can compare how different methods influence the types and frequencies of explanation needs captured, providing insight into the strengths and limitations of each method.

\item \textbf{RQ4: How do the collected explanation needs differ depending on when an explainability need taxonomy is applied?}
The answer to this question will help us understand the impact of introducing a taxonomy at different stages of data collection on the comprehensiveness and categorization of explanation needs, providing guidance on when to apply a taxonomy to maximize the quality and completeness of elicited requirements in practice.

\item \textbf{RQ5: To what extent do users’ categorizations of explanation needs differ from those made by the requirements analyst?}  
This research question examines the level of agreement between users and the professional requirements analyst when assigning explanation needs to taxonomy categories. Understanding these deviations helps evaluate the quality and consistency of the categorization process and provides insights into how clearly the taxonomy is understood by users.

\item \textbf{RQ6: To what extent do users' categorizations of explanation needs differ among themselves?}  
This question focuses on the variability of categorizations among different users. By measuring the consistency between participants’ assignments, we can evaluate the clarity and interpretability of the taxonomy categories and how consistently different individuals apply them.

\end{itemize}

\subsection{GQM-Based Metrics for Answering the Research Questions}

The overall research goal of this study is defined in Section~\ref{sec:researchgoal}. Based on the Goal--Question--Metric (GQM) approach~\cite{caldiera1994goal}, we operationalize the research questions (RQs) introduced above through measurable indicators. In the following, we therefore list the metrics used to answer each RQ. For the interrater analyses, Cohen’s $\kappa$ was used for two-rater comparisons between a participant and the requirements engineer (RQ5), whereas Fleiss’ $\kappa$ was used when analyzing agreement among multiple participants (RQ6). Where chance-corrected agreement could not be meaningfully calculated, we report descriptive matching rates instead.

\vspace{0.5em}
\noindent\textbf{RQ1: Which of the elicitation methods (focus groups, interviews, or online surveys) is the most \textit{efficient} for collecting explainability requirements?}
\begin{itemize}
    \item \textbf{Metric 1.1:} Number of unique explanation needs per participant per minute.
    \item \textbf{Metric 1.2:} Number of unique explanation needs per personnel hour of adjusted elapsed time.
\end{itemize}

\vspace{0.5em}
\noindent\textbf{RQ2: Which of the elicitation methods (focus groups, interviews, or online surveys) is the most \textit{effective} for collecting explainability requirements?}
\begin{itemize}
    \item \textbf{Metric 2.1:} Average number of unique explanation needs per participant.
    \item \textbf{Metric 2.2:} Total number of unique explanation needs per method.
\end{itemize}

\vspace{0.5em}
\noindent\textbf{RQ3: How do the \textit{results} from the focus groups, interviews, and online survey \textit{differ}?}
\begin{itemize}
    \item \textbf{Metric 3.1:} Percentage distribution of explanation needs per taxonomy category for each method.
    \item \textbf{Metric 3.2:} Number of overlapping and unique explanation needs across methods.
\end{itemize}

\vspace{0.5em}
\noindent\textbf{RQ4: How do the collected explanation needs differ depending on when an explainability need taxonomy is applied?}
\begin{itemize}
    \item \textbf{Metric 4.1:} Number of unique explanation needs across taxonomy conditions (without, direct, delayed).
    \item \textbf{Metric 4.2:} Distribution of explanation needs across taxonomy conditions (without, direct, delayed).
\end{itemize}

\vspace{0.5em}
\noindent\textbf{RQ5: To what extent do users’ categorizations of explanation needs differ from those made by the requirements analyst?}
\begin{itemize}
    \item \textbf{Metric 5.1:} Cohen’s $\kappa$ coefficient (overall and per category) between user and analyst categorizations.
\end{itemize}

\vspace{0.5em}
\noindent\textbf{RQ6: To what extent do users' categorizations of explanation needs differ among themselves?}
\begin{itemize}
    \item \textbf{Metric 6.1:} Fleiss’ $\kappa$ coefficient (overall and per category) among user categorizations.
\end{itemize}

\subsection{Participant Recruitment}
Participants were recruited within the case company via internal email distribution lists targeting employees who use the personnel management software examined in this study. Focus-group participants were recruited at two company locations, while interview and survey participants were recruited more broadly through company-wide email invitations. The focus groups were conducted in person at company offices, while interviews and the online survey were administered remotely. The survey was distributed using LimeSurvey, ensuring broad accessibility for employees across different locations.

\subsection{Methodology to Compare the Different Elicitation Methods}
This paper compares three different elicitation methods. To support the elicitation processes, we provided the stakeholders with a taxonomy that details possible types of explanation needs. In particular, we used the taxonomy by Droste et al.~\cite{droste2024taxonomy}, which serves as a checklist and provides guidance for the requirements engineer to identify the desired explanation needs. 

To enable a detailed analysis, we designed two main study variants: one with direct taxonomy usage from the outset, and one where the taxonomy was introduced only after an initial open elicitation phase. 

For both focus groups and interviews, these two variants were implemented identically: in the first variant, the taxonomy was used from the start (\textit{direct}). In the second, needs were first collected openly without the taxonomy and additional needs were collected after its introduction (\textit{delayed}). The \textit{without} condition is the initial open phase of those same delayed sessions. Delayed results include the open-phase needs and the additional needs elicited afterward. Thus, without and delayed are dependent, cumulative observations, rather than independently assigned conditions. The independent timing comparison is direct versus delayed: nine interviews and one focus group per condition.

The same procedures were applied to both focus groups and interviews to keep them comparable. 

The delayed taxonomy variant follows a two-step logic that is compatible with established requirements elicitation practice: participants first articulate needs openly and only afterward use a structuring aid to refine and categorize them. This ordering was intended to reduce premature framing while still benefiting from the guidance provided by the taxonomy.

Across all elicitation procedures, participants were introduced to the taxonomy through the respective study materials. In the qualitative sessions, the requirements engineer introduced the taxonomy visually and provided concrete examples and clarifications to delineate category boundaries. Participants were then asked to assign exactly one of the taxonomy categories proposed by Droste et al.~\cite{droste2024taxonomy,droste2025operationaltaxonomy} to each of their identified explanation needs. To ensure consistency, respondents were instructed to categorize their needs based strictly on their explicit wording, rather than unstated underlying intentions. This participant-based categorization enabled a comparison between user-assigned and analyst-assigned categories, which was later used to calculate interrater agreement metrics such as Cohen's and Fleiss' $\kappa$.

During the categorization step, the interviewer/facilitator acted only as a methodological guide and did not suggest categories for specific explanation needs. However, the facilitator enforced procedural rules for consistency, in particular that each explanation need had to be assigned to exactly one category and that classifications had to follow the explicit wording of the stated need rather than implicit underlying wishes.

For the online survey, the same general procedure as used in the focus groups and interviews served as the basis for its design. At the time the survey was distributed, the eventual number of valid responses was unknown, so implementing multiple taxonomy conditions would have risked insufficient sample sizes per condition. We therefore selected the delayed taxonomy usage variant, as it had yielded the highest number of distinct needs in the preceding qualitative study and was considered the most promising option for scaling. However, this design does not allow a within-method comparison of taxonomy timing effects for the survey.

Tables \ref{tab:vorgehen} and \ref{tab:vorgehen2} provide an overview of the steps in the two study procedures. For both interviews and focus groups, we used a structured elicitation guide with predefined steps and questions. The corresponding study materials are included in the anonymized supplementary material accompanying this paper. In the first approach, the taxonomy was introduced at the beginning and used immediately to elicit explainability requirements (\textit{direct} condition). In the second approach, requirements were initially collected without the taxonomy (\textit{without} condition), allowing participants to express their needs freely. The taxonomy was then introduced, and additional requirements were gathered from the same participants, enabling the analysis of the \textit{delayed} taxonomy usage condition. In this delayed version, some of the questions that were asked as closing questions in Step~9 of Table~\ref{tab:vorgehen} were moved to Step~7 in Table~\ref{tab:vorgehen2} and asked before the taxonomy was introduced, in order to capture participants’ reflections after the open elicitation phase.

\begin{table}[htb]
\scriptsize
\caption{Overview of the study steps with details for the version with direct taxonomy introduction.}
\label{tab:vorgehen}
\centering
\begin{tabularx}{\columnwidth}{rp{3cm}X}
\toprule
& \textbf{Step} & \textbf{Details} \\ \midrule
\textbf{1}   & Introduction & Greeting + introduction, Purpose + duration of the session \\ \midrule
\textbf{2}   & Background Information & Role, Gender + age \\ \midrule
\textbf{3}   & General Usage Information & Duration of use, Frequency of use \\ \midrule
\textbf{4}   & Software Description and Use & Have the software introduced, Allow 3 minutes for software use \\ \midrule
\textbf{5}   & Introduction to Explainability & Brief introduction to the topic, Introduction to explanation needs \\ \midrule
\textbf{6}   & Introduction to Taxonomy with Examples & Going through the taxonomy, Associated example list \\ \midrule
\textbf{7}   & Identifying Explanation Needs & Collecting needs using the taxonomy \\ \midrule
\textbf{8}   & Categorization of Needs & Categorizing the mentioned needs using the taxonomy \\ \midrule
\textbf{9}   & Closing Questions & Ending the session with a follow-up question \\ \bottomrule
\end{tabularx}
\end{table}

\begin{table}[htb]
\scriptsize
\caption{Overview of the steps for the delayed taxonomy procedure. Underlining identifies the steps that differ from direct taxonomy introduction.}
\label{tab:vorgehen2}
\begin{tabularx}{\columnwidth}{rXX}
\toprule
& \textbf{Step} & \textbf{Details} \\ \midrule
\textbf{5} & Introduction to Explainability & Brief introduction to the topic, ... \\ \midrule
\textbf{6} & \ul{Identifying Explanation Needs without Taxonomy} & \ul{Collecting the needs} \\ \midrule
\textbf{7} & \ul{Interim Questions} & \ul{Answering interim questions} \\ \midrule
\textbf{8} & Introduction to Taxonomy with Examples & Going through the taxonomy, ... \\ \bottomrule
\end{tabularx}
\end{table}

To keep the manuscript concise, Tables~\ref{tab:vorgehen} and~\ref{tab:vorgehen2} summarize the common elicitation protocol at the level of study steps. The exact wording of the interview, focus-group, and survey questions, as well as the full study materials, is provided in the anonymized supplementary material accompanying this paper.
In the direct condition, the taxonomy was introduced before the main elicitation task and was then used both to prompt additional explanation needs and to categorize the elicited needs. In the delayed condition, participants first articulated explanation needs openly without taxonomy support. The taxonomy was introduced only afterward and then used for additional elicitation and categorization. During this step, the interviewer or facilitator provided procedural clarification and examples, but did not suggest categories for specific explanation needs.

\subsubsection{Focus Groups}

Two focus groups were conducted, each consisting of six participants. One group used the taxonomy from the beginning and the other followed the delayed procedure. The full sessions lasted 73 minutes (direct) and 71 minutes (delayed), including categorization and closing questions. Table~\ref{table:Overview_Methods} instead reports adjusted elapsed times of 54:18 and 52:00 minutes, respectively, after excluding those activities. The adjusted time for the initial open phase of the delayed focus group was 27:36 minutes. These time measures are defined in Section~\ref{sec:metrics}.

\subsubsection{Interviews}

A total of 18 participants took part in the interviews, with nine assigned to the direct procedure and nine to the delayed procedure. All interviews were conducted online. Full session durations ranged from 30:12 to 55:18 minutes in the direct group (mean 44:53) and from 34:00 to 73:00 minutes in the delayed group (mean 48:44). Table~\ref{table:Overview_Methods} reports adjusted elapsed times, excluding categorization and separately recorded closing/follow-up question blocks: the means were 33:59 minutes for direct interviews, 38:13 for delayed interviews, and 23:28 for the initial open phase of the delayed interviews.

\subsubsection{Survey}

For the online survey, the variant with delayed taxonomy usage was chosen. This decision was based on the increased average number of explanation needs per participant, as indicated in Table \ref{table:Overview_Methods}. The survey was designed and conducted using LimeSurvey\footnote{\url{https://www.limesurvey.org/}}.
A total of 895 participants started the survey, of whom 277 completed it. However, responses containing irrelevant answers, such as \enquote{I have no needs} or nonsensical input (e.g., \enquote{??????}), were excluded from the final dataset. After filtering, 188 valid responses remained for analysis.
The adjusted elapsed time for the initial open phase ranged from 1:55 to 62:23 minutes (mean 11:24; median 9:16). For the cumulative delayed procedure, it ranged from 2:29 to 87:28 minutes (mean 14:08; median 11:09). These adjusted times exclude the interim questions, categorization, and final questions, as applicable. The mean full survey completion time, including all recorded activities, was 21:55 minutes. The same 188 respondents contribute to both phase summaries.

\subsection{Data Analysis}

\subsubsection{Metrics}\label{sec:metrics}
To compare efficiency, we distinguish three time measures. \textit{Full session time} is the recorded duration from the beginning to the end, including categorization and closing questions. \textit{Adjusted elapsed time} $t$ is the time used for the efficiency calculations in Table~\ref{table:Overview_Methods}. For focus groups and interviews with direct or delayed taxonomy introduction, it excludes categorization and the separately recorded closing/follow-up question blocks. For their initial open phase, it is the recorded pre-taxonomy elapsed time with the subsequent interim questions removed. For the survey, it excludes interim questions, categorization, and final questions. General instructions, background and software-use tasks, and the general explainability introduction remain in adjusted elapsed time. This operational measure is distinct from the duration of a complete session.

\textit{Elicitation time} is the recorded time for collecting needs plus the taxonomy introduction where applicable. It includes both collection phases in the delayed procedure. The general explainability introduction is included in adjusted elapsed time but is not part of this narrower elicitation-time measure. The supplementary calculation file records the included and excluded source fields for each method and condition.

Let $D$ denote the number of distinct needs after analyst-side consolidation within a method and condition, and $n$ the number of participants. The normalized yield $D/n$ is an aggregate count divided by the sample size, rather than the mean of unaggregated individual need counts. The row \enquote{distinct needs per participant per average time} uses the mean adjusted elapsed time $\bar{t}$ in minutes:
\begin{equation*}
Y_{\mathrm{time}} = \frac{D/n}{\bar{t}} = \frac{D}{n\bar{t}}.
\end{equation*}
Its unit is distinct needs per participant per minute. The elicitation-time row is reported for transparency and is not the denominator of this metric. For example, direct interviews yield $105/(9 \times 33.9889)=0.34$ distinct needs per participant per minute. Calculations use unrounded times; displayed durations are rounded to the nearest second.

Personnel effort $E$ uses the same adjusted elapsed time and includes the moderator for focus groups and interviews:
\begin{equation*}
\begin{aligned}
E_{\mathrm{focus}} &= \frac{(n+1)t}{60}, \\
E_{\mathrm{interview}} &= \frac{2\sum_{j=1}^{n}t_j}{60}, \\
E_{\mathrm{survey}} &= \frac{\sum_{j=1}^{n}t_j}{60}.
\end{aligned}
\end{equation*}
Here, $E$ is measured in personnel hours and the times are in minutes. The effort-normalized yield is $D/E$. Preparation and subsequent analyst-side coding are not included. For the initial open interview phase, $E=2 \times 9 \times 23.4667/60=7.04$ hours and $D/E=96/7.04=13.64$ distinct needs per personnel hour. Reported effort durations are rounded to the nearest minute.

To assess effectiveness, we analyzed both the absolute number of reported explanation needs and the number of distinct needs after analyst-side consolidation. Dividing the latter by the participant count gives a sample-size-normalized yield. Additionally, the distribution of distinct needs across the taxonomy categories was examined as an indicator of category coverage.

To evaluate the consistency of categorization, interrater agreement measures were applied. Interrater agreement quantifies the level of agreement between raters who assign explanation needs to predefined taxonomy categories. Two statistical coefficients were used for this purpose: Cohen’s $\kappa$~\cite{cohen1960kappa} for measuring agreement between two raters, and Fleiss’ $\kappa$~\cite{fleiss1971measuring} for measuring agreement among more than two raters. According to the classification proposed by Landis and Koch~\cite{landis1977measurement}, $\kappa$ values can be interpreted as shown in Table~\ref{tab:kappa}.

\begin{table}[!ht]
\centering
\begin{tabular}{|c|c|}
\hline
\textbf{$\kappa$ Value} & \textbf{Strength of Agreement} \\ \hline
\textless 0.00      & Poor                            \\ \hline
0.00–0.20           & Slight                          \\ \hline
0.21–0.40           & Fair                            \\ \hline
0.41–0.60           & Moderate                        \\ \hline
0.61–0.80           & Substantial                     \\ \hline
0.81–1.00           & Almost perfect                  \\ \hline
\end{tabular}
\caption{\label{tab:kappa}Classification of $\kappa$ values according to Landis and Koch~\cite{landis1977measurement}}
\end{table}

\subsubsection{Types of Explanation Needs}
To evaluate the effectiveness of the different elicitation methods, all explanation needs were categorized based on the taxonomy by Droste et al.~\cite{droste2024taxonomy}. The taxonomy has also been applied in related studies from an overlapping research group~\cite{obaidi2025explanationneeds,obaidi2025mood,droste2025operationaltaxonomy}. These applications provide methodological context, but do not constitute independent validation of the taxonomy. This categorization refers to an independent analyst-side coding performed after data collection and separately from the categorizations made by the participants during elicitation. The taxonomy was treated in this study as an object of empirical evaluation rather than as a validated gold standard. Participants assigned taxonomy categories independently, facilitators did not suggest categories for specific needs, and analyst-side coding was conducted separately after data collection.
The coding was carried out by one requirements engineer with experience in explainability. In cases of uncertainty, a second requirements engineer, also experienced in explainability, was consulted to support a consistent classification. Furthermore, the taxonomy was extended with additional software-specific subcategories, in alignment with Obaidi et al.~\cite{obaidi2025explanationneeds}, to distinguish recurring needs more precisely within the same taxonomy category and to identify repeated explanation needs across responses more reliably~\cite{obaidi2026multidimensionaltaxonomy}. For example, needs within the same broader category could thus be differentiated into software-specific aspects such as a PDF export function or a welcome text. This extension supports the determination of the number of distinct explanation needs while preserving the original taxonomy as the overall classification structure.

\subsection{Data Availability Statement}
\label{sec:dataavailability}

The anonymized supplementary material accompanying this paper contains the coded study data, elicitation materials, time and effort calculations, role-group and usage-frequency data, paired survey categorizations, and a script to reproduce the efficiency metrics and exploratory summaries.
The dataset includes coded and aggregated results from all elicitation methods (focus groups, interviews, and survey), the questionnaires, and the coding guidelines used for categorizing explanation needs according to the taxonomy by Droste et al.~\cite{droste2024taxonomy,droste2025operationaltaxonomy}. 
All excerpts and examples in this paper have been anonymized and paraphrased to ensure participant confidentiality. The replication package is available on Zenodo~\cite{obaidi2026replication}.

\section{Results}
\label{sec:results}

This section presents the empirical results of our study. 
First, we analyze the types and distributions of elicited explanation needs across elicitation methods and taxonomy usage (\autoref{sec:results-types}). This includes examining the number of needs, their diversity, and the effort required to elicit them, thereby assessing the effectiveness and efficiency of each method.
Subsequently, we examine the interrater agreement (\autoref{sec:results-interrater}) to assess how consistently participants and the requirements engineer applied the taxonomy categories.
Together, these results provide both a comprehensive comparison of elicitation performance and insights into the taxonomy’s practical interpretability and reliability.

\subsection{Types of Explanation Needs}
\label{sec:results-types}

This subsection summarizes the quantitative results regarding the number, diversity, and distribution of explanation needs elicited across the three methods—focus groups, interviews, and surveys—and the different taxonomy usage conditions (without, direct, and delayed). 
We compare how the elicitation method and the taxonomy usage condition influence efficiency and effectiveness, including the total and distinct needs collected, the time and personnel effort required, and the distribution of needs across taxonomy categories. 
Furthermore, we analyze overlaps between methods to assess the complementarity of different elicitation approaches.

The quantitative results of the elicitation methods are summarized in Table \ref{table:Overview_Methods}. The without columns describe the initial phase of the corresponding delayed sessions; delayed counts are cumulative. They must not be treated as independent samples.

\begin{table*}[htb]
\scriptsize
\setlength{\tabcolsep}{2.9pt}
\caption{Comparison of elicitation methods and taxonomy procedures (selected values are shown in bold to aid comparison). Without is the initial open phase of the delayed sessions; delayed counts and times are cumulative. \# indicates counts and \O~averages. Time-based yields use adjusted elapsed time, not full session or elicitation time; definitions and formulas are given in Section~\ref{sec:metrics}.}
\label{table:Overview_Methods}
\begin{tabularx}{\textwidth}{@{}X | >{\columncolor{gray!20}}r >{\columncolor{gray!10}}r r | >{\columncolor{gray!20}}r >{\columncolor{gray!10}}r r | >{\columncolor{gray!20}}r r@{}}
\toprule
\textbf{Elicitation method} & \multicolumn{3}{c}{\textbf{Focus group}} & \multicolumn{3}{|c}{\textbf{Interviews}} & \multicolumn{2}{|c}{\textbf{Survey}} \\
\midrule
\textbf{Taxonomy usage} & \rotatebox{90}{Without} & \rotatebox{90}{Direct} & \rotatebox{90}{Delayed} & \rotatebox{90}{Without} & \rotatebox{90}{Direct} & \rotatebox{90}{Delayed} & \rotatebox{90}{Without} & \rotatebox{90}{Delayed} \\
\midrule
\textbf{\# Participants} & 6 & 6 & 6 & 9 & 9 & 9 & 188 & 188 \\
\textbf{\# Needs} & 20 & 27 & 28 & 103 & \textbf{109} & 147 & \textbf{409} & \textbf{471} \\
\textbf{\# Distinct needs} & 19 & 23 & 27 & 96 & \textbf{105} & 133 & \textbf{327} & \textbf{364} \\
\midrule
\textbf{Personnel effort \hfill [hh:mm]} & \textbf{3:13} & 6:20 & 6:04 & \textbf{7:02} & 10:12 & 11:28 & \textbf{35:45} & 44:17 \\
\textbf{\O~adjusted elapsed time \hfill [mm:ss]} & 27:36 & 54:18 & 52:00 & 23:28 & \textbf{33:59} & 38:13 & \textbf{11:24} & \textbf{14:08} \\
\textbf{\O~elicitation time \hfill [mm:ss]} & 12:30 & 18:48 & 25:54 & 10:39 & 20:18 & 20:20 & 4:06 & 6:50 \\
\textbf{Distinct needs \hfill [/part.]} & 3.17 & 3.83 & 4.50 & \textbf{10.67} & \textbf{11.67} & \textbf{14.78} & 1.74 & 1.94 \\
\textbf{Distinct needs \hfill [/part./min]} & 0.11 & 0.07 & 0.09 & \textbf{0.45} & \textbf{0.34} & \textbf{0.39} & 0.15 & 0.14 \\
\textbf{Distinct needs \hfill [/personnel h]} & \textbf{5.90} & 3.63 & 4.45 & \textbf{13.64} & \textbf{10.30} & \textbf{11.60} & 9.15 & 8.22 \\
\bottomrule
\end{tabularx}
\end{table*}

The survey yielded the largest total number of needs (471) and distinct needs (364) in the cumulative delayed procedure. Delayed interviews yielded the largest number of distinct needs per participant (14.78), compared with 11.67 in direct interviews. These are descriptive results from different interview participants; the survey has no direct-taxonomy comparison.
The initial open phase of the delayed interviews had the highest effort-normalized yield (13.64 distinct needs per personnel hour). This phase corresponds to the \textit{without} column in Table~\ref{table:Overview_Methods}. Considering only the independent direct-versus-delayed comparison, the corresponding interview yields were 10.30 and 11.60 distinct needs per personnel hour.
Adjusted elapsed times were shortest for the survey's initial open phase (11:24 minutes). Its elicitation time was 4:06 minutes. Total personnel effort was lower for focus groups and interviews than for the survey, largely reflecting their smaller samples. After normalization, interviews yielded the most distinct needs per participant per minute and per personnel hour. For all three methods, the initial open phase had a higher effort-normalized yield than the cumulative delayed procedure, which required additional time.
The relative ranking depends on the response variable: surveys provided the largest overall pool of distinct needs, whereas interviews provided the highest sample-size-normalized yield. Delayed qualitative sessions had higher distinct-need counts per participant than direct sessions, but this is suggestive evidence from nine interviews and one focus group per procedure. The increase from without to delayed additionally reflects the dependent design and the extra collection phase.

Tables \ref{table:Elicitation_Comparison_Absolute} and \ref{table:Elicitation_Comparison_Percentage} provide an overview of the number of distinct needs per taxonomy category, reported as absolute values and percentage distributions, respectively.

\begin{table*}[htb]
\scriptsize
\caption{Comparison of elicitation methods and taxonomy usage across absolute numbers of distinct explanation needs per taxonomy category (bold numbers indicate the highest value in each row within each taxonomy-use group).}
\label{table:Elicitation_Comparison_Absolute}

\begin{tabularx}{\textwidth}{X | r r r | r r | r r r}
\toprule
\textbf{Taxonomy usage} & \multicolumn{3}{c|}{\textbf{Without}} & \multicolumn{2}{c|}{\textbf{Direct}} & \multicolumn{3}{c}{\textbf{Delayed}} \\\midrule

\textbf{Elicitation method}
& \rotatebox{90}{{Focus Group}}
& \rotatebox{90}{{Interviews}}
& \rotatebox{90}{{Survey}}
& \rotatebox{90}{{Focus Group}}
& \rotatebox{90}{{Interviews}}
& \rotatebox{90}{{Focus Group}}
& \rotatebox{90}{{Interviews}}
& \rotatebox{90}{{Survey}} \\\midrule

\textbf{\# Participants}
& 6 & 9 & 188 & 6 & 9 & 6 & 9 & 188 \\

\midrule

\rowcolor{gray!20}\textbf{System behavior}
& 3 & 22 & \textbf{70} & 4 & \textbf{27} & 4 & 27 & \textbf{77} \\

\textbf{Interaction}
& 4 & 9 & \textbf{47} & 1 & \textbf{10} & 4 & 14 & \textbf{52} \\

\rowcolor{gray!20}\textbf{Feature missing}
& 4 & 12 & \textbf{49} & 1 & \textbf{7} & 6 & 16 & \textbf{58} \\

\textbf{Domain}
& 5 & 41 & \textbf{95} & 13 & \textbf{42} & 8 & 54 & \textbf{102} \\

\rowcolor{gray!20}\textbf{Business}
& 0 & 0 & \textbf{6} & 0 & 0 & 0 & 0 & \textbf{9} \\

\textbf{Sec. \& priv.}
& \textbf{1} & 0 & \textbf{1} & 1 & \textbf{3} & 2 & 3 & \textbf{4} \\

\rowcolor{gray!20}UI
& 2 & 12 & \textbf{59} & 3 & \textbf{16} & 3 & 19 & \textbf{62} \\

\midrule
\textbf{Total}
& 19 & 96 & \textbf{327} & 23 & \textbf{105} & 27 & 133 & \textbf{364} \\

\bottomrule
\end{tabularx}
\end{table*}

\begin{table*}[htb]
\scriptsize
\caption{Comparison of elicitation methods and taxonomy usage across percentage distributions of distinct explanation needs per taxonomy category (bold numbers indicate the highest value in each row within each taxonomy-use group).}
\label{table:Elicitation_Comparison_Percentage}

\begin{tabularx}{\textwidth}{X | r r r | r r | r r r}
\toprule
\textbf{Taxonomy usage} & \multicolumn{3}{c|}{\textbf{Without}} & \multicolumn{2}{c|}{\textbf{Direct}} & \multicolumn{3}{c}{\textbf{Delayed}} \\\midrule

\textbf{Elicitation method}
& \rotatebox{90}{{Focus Group}}
& \rotatebox{90}{{Interviews}}
& \rotatebox{90}{{Survey}}
& \rotatebox{90}{{Focus Group}}
& \rotatebox{90}{{Interviews}}
& \rotatebox{90}{{Focus Group}}
& \rotatebox{90}{{Interviews}}
& \rotatebox{90}{{Survey}} \\\midrule

\textbf{\# Participants}
& 6 & 9 & 188 & 6 & 9 & 6 & 9 & 188 \\

\midrule

\rowcolor{gray!20}\textbf{System behavior \%}
& 16 & \textbf{23} & 21 & 17 & \textbf{26} & 15 & 20 & \textbf{21} \\

\textbf{Interaction \%}
& \textbf{21} & 9 & 14 & 4 & \textbf{10} & \textbf{15} & 11 & 14 \\

\rowcolor{gray!20}\textbf{Feature missing \%}
& \textbf{21} & 13 & 15 & 4 & \textbf{7} & \textbf{22} & 12 & 16 \\

\textbf{Domain \%}
& 26 & \textbf{43} & 29 & \textbf{57} & 40 & 30 & \textbf{41} & 28 \\

\rowcolor{gray!20}\textbf{Business \%}
& 0 & 0 & \textbf{2} & 0 & 0 & 0 & 0 & \textbf{2} \\

\textbf{Sec. \& priv. \%}
& \textbf{5} & 0 & 0 & \textbf{4} & 3 & \textbf{7} & 2 & 1 \\

\rowcolor{gray!20}\textbf{UI \%}
& 11 & 13 & \textbf{18} & 13 & \textbf{15} & 11 & 14 & \textbf{17} \\

\bottomrule
\end{tabularx}
\end{table*}

Considering the highest observed values per method, the survey collected the highest number of distinct needs (364), followed by interviews (133) and focus groups (27). However, the percentage distribution of explanation needs across taxonomy categories varies between methods. While focus groups resulted in a higher proportion of needs related to \textit{Feature missing} (up to 22\%) and \textit{Domain} (26–57\%), interviews captured a relatively balanced distribution across categories, with a notable emphasis on \textit{System behavior} (20–26\%) and \textit{Feature missing} (7–13\%). Surveys, in contrast, yielded the highest absolute number of UI-related needs (up to 62), while the percentage share remained comparable to the other methods (17–18\%), suggesting that larger-scale participation may surface additional concerns in this category.

\begin{figure}[htb]
    \centering
    \includegraphics[width=1\linewidth]{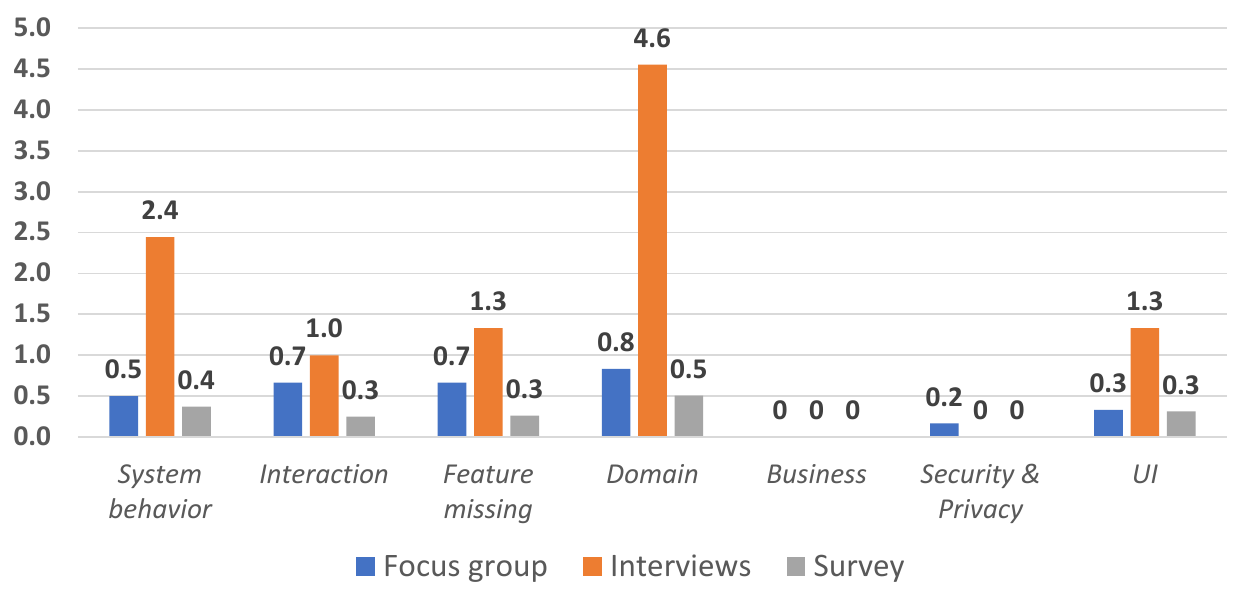}
    \caption{Number of explanation needs per participant without taxonomy usage, categorized by explanation need type.}
    \label{fig:evaluation-without}
\end{figure}

Figure \ref{fig:evaluation-without} presents the number of distinct explanation needs per participant, categorized by explanation need type, without the use of a taxonomy. The normalized values reveal notable differences between elicitation methods. Interviews generated the highest number of needs per participant (10.7), clearly outperforming focus groups (3.2) and surveys (1.7). Across categories, interviews elicited a particularly high number of \textit{Domain} needs (4.6 per participant), while focus groups distributed explanation needs more evenly. Surveys yielded fewer distinct needs per participant in these categories. The normalized counts do not by themselves measure the detail or quality of individual needs.

\begin{figure}[htb]
    \centering
    \includegraphics[width=1\linewidth]{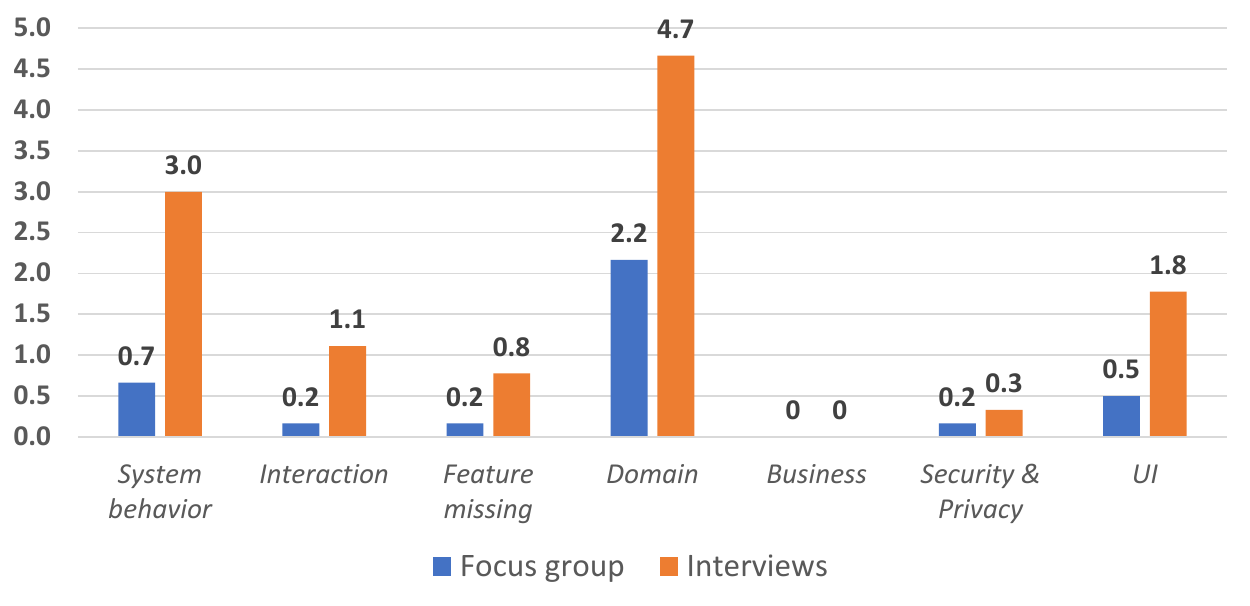}
    \caption{Number of explanation needs per participant with direct taxonomy usage, categorized by explanation need type.}
    \label{fig:evaluation-direct}
\end{figure}

Figure \ref{fig:evaluation-direct} presents the number of distinct explanation needs per participant when the taxonomy was introduced at the beginning. Interviews yielded 11.7 distinct needs per participant, compared with 3.8 in the focus group. Domain-related needs were the most frequent category in both methods, reaching 4.7 per participant in interviews. These descriptive differences concern the observed sessions. The design does not isolate effects of individual versus group interaction or demonstrate that taxonomy guidance caused the category distribution.

\begin{figure}[htb]
    \centering
    \includegraphics[width=1\linewidth]{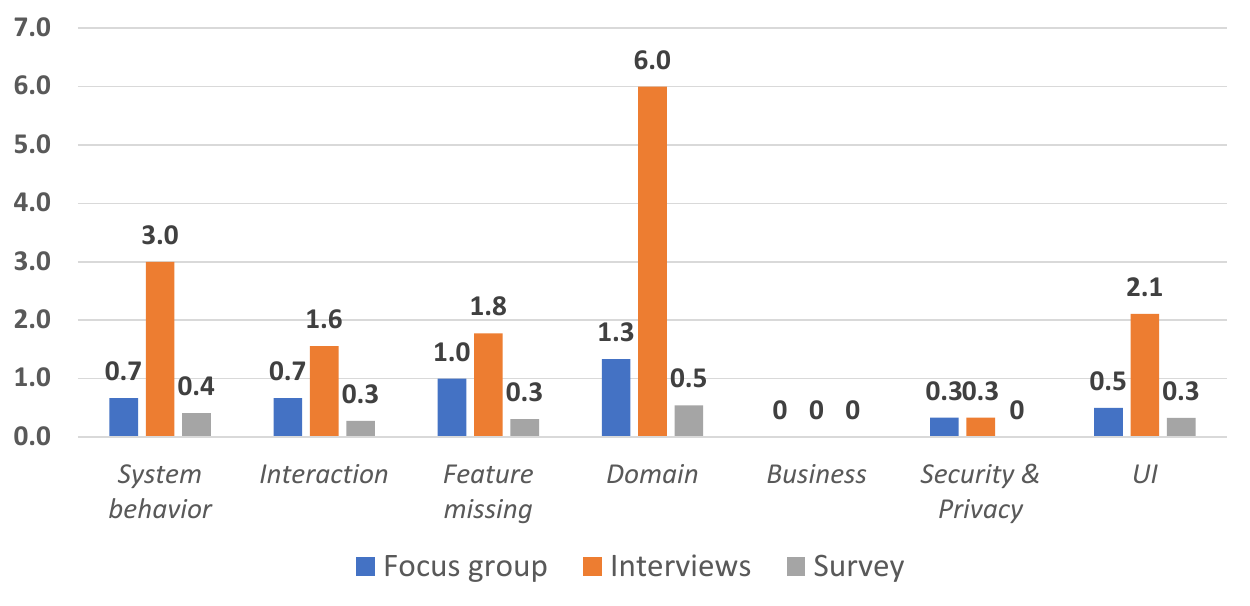}
    \caption{Number of explanation needs per participant with delayed taxonomy usage, categorized by explanation need type.}
    \label{fig:evaluation-delayed}
\end{figure}

Figure \ref{fig:evaluation-delayed} shows the number of distinct needs per participant for the cumulative delayed procedure. Interviews yielded 14.8, focus groups 4.5, and the survey 1.9. Compared with direct introduction, the observed qualitative-session values were higher, particularly for interviews, but the small independent samples limit conclusions about timing. Domain-related needs were the most frequent category in these qualitative sessions, at 6.0 per participant in interviews and 1.3 in the focus group. For the survey, the comparison is with its own initial open phase (1.7 distinct needs per participant), not a direct-taxonomy survey condition. The cumulative increase partly reflects the additional elicitation phase and time.

\begin{table*}[htb]
\scriptsize
\setlength{\tabcolsep}{5pt}
\caption{Comparison of elicitation methods and taxonomy usage, showing category-wise redundancy (percentage of repeated need occurrences among all reported occurrences, calculated as 100 times (all minus distinct) divided by all). The highest values per taxonomy usage group are bolded.}
\label{table:Elicitation_Comparison}

\begin{tabularx}{\textwidth}{@{}X | >{\columncolor{gray!20}}r >{\columncolor{gray!10}}r r | >{\columncolor{gray!20}}r >{\columncolor{gray!10}}r | >{\columncolor{gray!20}}r >{\columncolor{gray!10}}r r@{}}
\toprule
\textbf{Taxonomy usage} & \multicolumn{3}{c|}{\textbf{Without}} & \multicolumn{2}{c|}{\textbf{Direct}} & \multicolumn{3}{c}{\textbf{Delayed}} \\ 

\hline

\textbf{Elicitation method} 
& \rotatebox{90}{Focus Group} 
& \rotatebox{90}{Interviews} 
& \rotatebox{90}{Survey} 
& \rotatebox{90}{Focus Group} 
& \rotatebox{90}{Interviews} 
& \rotatebox{90}{Focus Group} 
& \rotatebox{90}{Interviews} 
& \rotatebox{90}{Survey} \\

\midrule

\textbf{Needs} 
& 20 & 103 & \textbf{409} & \textbf{27} & 109 & 28 & 147 & \textbf{471} \\

\textbf{Distinct Needs} 
& 19 & 96 & \textbf{327} & \textbf{23} & 105 & 27 & 133 & \textbf{364} \\\midrule

\textbf{System behavior (\%)} 
& 0.00 & 4.35 & \textbf{17.65} 
& 0.00 & 0.00 
& 0.00 & 6.90 & \textbf{21.43} \\

\textbf{Interaction (\%)} 
& 0.00 & 0.00 & 9.62 
& 0.00 & \textbf{9.09} 
& 0.00 & 6.67 & \textbf{11.86} \\

\textbf{Feature missing (\%)} 
& 0.00 & \textbf{7.69} & 3.92 
& 0.00 & 0.00 
& 0.00 & \textbf{15.79} & 6.45 \\

\textbf{Domain (\%)} 
& \textbf{16.67} & \textbf{10.87} & 34.48 
& \textbf{18.75} & 6.67 
& 11.11 & 12.90 & \textbf{36.65} \\

\textbf{Business (\%)} 
& 0.00 & 0.00 & 0.00 
& 0.00 & 0.00 
& 0.00 & 0.00 & 0.00 \\

\textbf{Sec. \& Priv. (\%)} 
& 0.00 & 0.00 & 0.00 
& \textbf{50.00} & 0.00 
& 0.00 & 0.00 & \textbf{20.00} \\

\textbf{UI (\%)} 
& 0.00 & 0.00 & \textbf{14.49} 
& 0.00 & 0.00 
& 0.00 & 0.00 & \textbf{19.48} \\

\midrule
\textbf{Total (\%)} 
& 5.00 & 6.80 & \textbf{20.05} 
& \textbf{14.81} & 3.67 
& 3.57 & 9.52 & \textbf{22.72} \\

\bottomrule
\end{tabularx}
\end{table*}

The cumulative delayed results had the highest number of distinct needs per participant within each method. Only focus groups and interviews permit an independent timing comparison with direct introduction. Their delayed-versus-direct values were 4.5 versus 3.8 and 14.8 versus 11.7, respectively. These observations suggest a possible benefit of an initial open phase, but do not establish a consistent or causal timing effect. The survey's increase from 1.7 to 1.9 concerns successive phases of the same respondents and cannot demonstrate that delayed introduction is preferable to direct introduction.

Table \ref{table:Elicitation_Comparison} reports repeated need occurrences as a proportion of all reported occurrences. Category-specific percentages use the consolidated distinct counts in Table~\ref{table:Elicitation_Comparison_Absolute} and the corresponding total occurrence counts. The survey showed 20.05\% redundancy in its initial open phase and 22.72\% in the cumulative delayed procedure. The most frequently repeated survey need appeared 17 times. With direct taxonomy introduction, redundancy was 14.81\% in the focus group and 3.67\% in interviews. These are descriptive results from sessions that differ in participant numbers and interaction format. They do not establish whether the taxonomy caused repetition or whether group interaction explains the between-method differences.

\begin{figure*}[!t]
    \centering
    \begin{subfigure}{0.45\linewidth}
        \centering
        \includegraphics[width=0.62\linewidth]{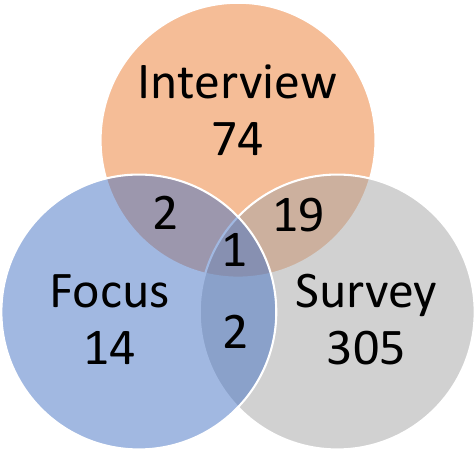}
        \caption{Without taxonomy}
        \label{fig:venn-without}
    \end{subfigure}
    \hfill
    \begin{subfigure}{0.45\linewidth}
        \centering
        \includegraphics[width=0.62\linewidth]{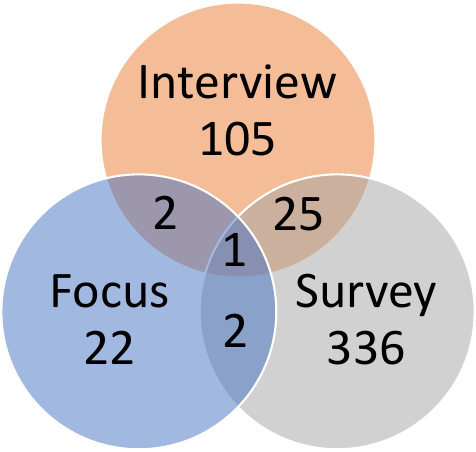}
        \caption{Delayed taxonomy usage}
        \label{fig:venn-delayed}
    \end{subfigure}
    \caption{Comparison of explanation needs across elicitation methods: left without taxonomy usage, right with delayed taxonomy usage.}
    \label{fig:venn-comparison}
\end{figure*}

The Venn diagrams in Figure \ref{fig:venn-comparison} illustrate the overlap of explanation needs across elicitation methods for two different taxonomy usage conditions: without taxonomy usage and with delayed taxonomy usage.

For the initial open phase (Figure~\ref{fig:venn-without}), 305 needs were exclusive to the survey, 74 to interviews, and 14 to the focus group. The pairwise-exclusive intersections contained 19 survey--interview needs, two survey--focus-group needs, and two interview--focus-group needs. One need appeared in all three methods. Thus, the inclusive survey--interview intersection contains 20 needs (19 plus one), and the method totals are 327, 96, and 19, respectively.

For the cumulative delayed procedure (Figure~\ref{fig:venn-delayed}), 336 needs were exclusive to the survey, 105 to interviews, and 22 to the focus group. The pairwise-exclusive intersections contained 25 survey--interview needs and two needs in each of the other two intersections. One need appeared in all three methods. The inclusive survey--interview intersection therefore contains 26 needs, and the method totals are 364, 133, and 27. The low overlap suggests complementary coverage across methods in this case study.

For the direct taxonomy usage condition, only focus groups and interviews were conducted, with 20 needs exclusive to focus groups, 102 to interviews, and only three shared between both. This indicates that direct taxonomy usage does not necessarily increase the overlap between methods, but rather helps structure the responses within each method.

\noindent\fbox{%
\parbox{\dimexpr\columnwidth-2\fboxsep-2\fboxrule\relax}{%
\textbf{Findings.} 
Surveys collected the highest overall number of explanation needs, while interviews, especially with delayed taxonomy introduction, were the most effective in terms of distinct needs per participant and produced the greatest diversity of distinct needs per participant. 
Focus groups yielded fewer, but more discussion-driven and feature-oriented needs. 
Delayed qualitative sessions yielded more distinct needs per participant than direct sessions. This is suggestive evidence from small independent samples. Increases over the without phase are cumulative and also involve additional elicitation time. 
The low overlap between methods highlights their complementarity, suggesting that a combination of elicitation approaches provides the most comprehensive coverage of user explanation needs.%
}}

\subsection{Interrater Agreement}
\label{sec:results-interrater}

To assess the consistency of categorization across different participants and methods, we analyzed interrater agreement using chance-corrected measures where applicable. In the focus groups, several participants categorized the identified explanation needs according to the taxonomy by Droste et al.~\cite{droste2024taxonomy,droste2025operationaltaxonomy}. This allowed for multiple types of comparison: among the participants themselves, between each participant and the requirements engineer, and between the collective majority decision of the group and the requirements engineer.
In contrast, in the interviews and the online survey, participants only categorized their own explanation needs, meaning that comparisons could only be made between each participant and the requirements engineer.  
For the survey, Cohen’s $\kappa$ values could not be meaningfully calculated, since, as shown in Table~\ref{table:Overview_Methods}, participants provided on average only 2.51 explanation needs each. Because at least two statements per rater are required to compute a valid $\kappa$ value, these calculations could not be performed consistently. The $\kappa$-based interrater analyses therefore focus on the focus groups and interviews.

\subsubsection{Focus group}

In the focus groups, multiple participants assigned categories to the same set of explanation needs using the taxonomy. This setup enables a detailed analysis of interrater agreement at different levels.
First, we measured the agreement \textit{among the participants themselves} to assess the consistency of their understanding and use of the taxonomy (Table~\ref{tab:fokusg_zwischen_rater}).
Second, we compared each participant’s categorization individually with that of the requirements engineer using Cohen’s $\kappa$ (Table~\ref{table:cohen_kappa_rater_mir_fokusg}).
Finally, we evaluated \textit{group-level} agreement by comparing the majority decision of the focus group with the categorization of the requirements engineer (Table~\ref{tab:majority_voting_fokusg}).
Here, the majority decision was not formed during the session but was computed afterward, defined as the first most frequently assigned category among the six participant ratings.
Together, these analyses provide a comprehensive picture of the reliability and consistency of categorization in the group setting.

\paragraph{Agreement among Participants}

\begin{table*}[!t]
\centering
\resizebox{\textwidth}{!}{
\begin{tabular}{|lrrrr|}
\hline
\multicolumn{1}{|l|}{\multirow{2}{*}{\textbf{Category}}} &
  \multicolumn{2}{c|}{\textbf{Direct taxonomy introduction}} &
  \multicolumn{2}{c|}{\textbf{Delayed taxonomy introduction}} \\ 
  \cmidrule{2-5}
\multicolumn{1}{|l|}{} &
  \multicolumn{1}{r|}{\textbf{Fleiss' $\kappa$}} &
  \multicolumn{1}{r|}{\textbf{n}} &
  \multicolumn{1}{r|}{\textbf{Fleiss' $\kappa$}} &
  \multicolumn{1}{r|}{\textbf{n}} \\ \hline
\multicolumn{5}{|c|}{\textbf{System behavior}} \\ \hline
\multicolumn{1}{|l|}{System behavior (main cat.)} &
  \multicolumn{1}{r|}{0.07} &
  \multicolumn{1}{r|}{10} &
  \multicolumn{1}{r|}{0.83} &
  6 \\ \hline
\multicolumn{1}{|l|}{Unexpected system behavior} &
  \multicolumn{1}{r|}{0.03} &
  \multicolumn{1}{r|}{5} &
  \multicolumn{1}{r|}{0.38} &
  3 \\
\multicolumn{1}{|l|}{Bugs \& crashes} &
  \multicolumn{1}{r|}{0.17} &
  \multicolumn{1}{r|}{4} &
  \multicolumn{1}{r|}{0.61} &
  2 \\
\multicolumn{1}{|l|}{Algorithm} &
  \multicolumn{1}{r|}{-0.01} &
  \multicolumn{1}{r|}{1} &
  \multicolumn{1}{r|}{0.68} &
  4 \\
\multicolumn{1}{|l|}{Consequences} &
  \multicolumn{1}{r|}{-0.01} &
  \multicolumn{1}{r|}{2} &
  \multicolumn{1}{r|}{0.19} &
  1 \\ \hline
\multicolumn{5}{|c|}{\textbf{Interaction}} \\ \hline
\multicolumn{1}{|l|}{Interaction (main cat.)} &
  \multicolumn{1}{r|}{0.34} &
  \multicolumn{1}{r|}{18} &
  \multicolumn{1}{r|}{0.47} &
  20 \\ \hline
\multicolumn{1}{|l|}{Operation} &
  \multicolumn{1}{r|}{0.02} &
  \multicolumn{1}{r|}{11} &
  \multicolumn{1}{r|}{0.17} &
  9 \\
\multicolumn{1}{|l|}{Navigation} &
  \multicolumn{1}{r|}{0.10} &
  \multicolumn{1}{r|}{6} &
  \multicolumn{1}{r|}{0.32} &
  7 \\
\multicolumn{1}{|l|}{Introduction} &
  \multicolumn{1}{r|}{0.26} &
  \multicolumn{1}{r|}{14} &
  \multicolumn{1}{r|}{0.46} &
  13 \\ \hline
\multicolumn{5}{|c|}{\textbf{Feature missing}} \\ \hline
\multicolumn{1}{|l|}{Feature missing (main cat.)} &
  \multicolumn{1}{r|}{0.50} &
  \multicolumn{1}{r|}{8} &
  \multicolumn{1}{r|}{0.49} &
  7 \\ \hline
\multicolumn{5}{|c|}{\textbf{Domain knowledge}} \\ \hline
\multicolumn{1}{|l|}{Domain knowledge (main cat.)} &
  \multicolumn{1}{r|}{0.20} &
  \multicolumn{1}{r|}{14} &
  \multicolumn{1}{r|}{0.41} &
  5 \\ \hline
\multicolumn{1}{|l|}{System-specific elements} &
  \multicolumn{1}{r|}{0.17} &
  \multicolumn{1}{r|}{12} &
  \multicolumn{1}{r|}{0.22} &
  3 \\
\multicolumn{1}{|l|}{Terminology} &
  \multicolumn{1}{r|}{0.23} &
  \multicolumn{1}{r|}{6} &
  \multicolumn{1}{r|}{0.08} &
  3 \\ \hline
\multicolumn{5}{|c|}{\textbf{Business}} \\ \hline
\multicolumn{1}{|l|}{Business (main cat.)} &
  \multicolumn{1}{r|}{-} &
  \multicolumn{1}{r|}{0} &
  \multicolumn{1}{r|}{-0.01} &
  2 \\ \hline
\multicolumn{5}{|c|}{\textbf{Security \& Privacy}} \\ \hline
\multicolumn{1}{|l|}{Security \& Privacy (main cat.)} &
  \multicolumn{1}{r|}{0.84} &
  \multicolumn{1}{r|}{4} &
  \multicolumn{1}{r|}{1.00} &
  2 \\ \hline
\multicolumn{1}{|l|}{Privacy} &
  \multicolumn{1}{r|}{-0.01} &
  \multicolumn{1}{r|}{2} &
  \multicolumn{1}{r|}{0.90} &
  2 \\
\multicolumn{1}{|l|}{Security} &
  \multicolumn{1}{r|}{0.64} &
  \multicolumn{1}{r|}{4} &
  \multicolumn{1}{r|}{-0.01} &
  1 \\ \hline
\multicolumn{5}{|c|}{\textbf{User Interface}} \\ \hline
\multicolumn{1}{|l|}{User Interface (main cat.)} &
  \multicolumn{1}{r|}{0.19} &
  \multicolumn{1}{r|}{4} &
  \multicolumn{1}{r|}{0.38} &
  14 \\ \hline
\multicolumn{1}{|l|}{\textbf{Overall main categories}} &
  \multicolumn{1}{r|}{\textbf{0.36}} &
  \multicolumn{1}{r|}{25} &
  \multicolumn{1}{r|}{\textbf{0.55}} &
  28 \\ \hline
\multicolumn{1}{|l|}{\textbf{Overall subcategories}} &
  \multicolumn{1}{r|}{\textbf{0.26}} &
  \multicolumn{1}{r|}{25} &
  \multicolumn{1}{r|}{\textbf{0.43}} &
  28 \\ \hline
\end{tabular}}
\caption{Interrater agreement among raters in both focus groups, measured with Fleiss’ $\kappa$, where $n$ indicates the number of relevant explanation needs in which the respective category was assigned by at least one participant (bold values summarize agreement across all main categories or all subcategories).}
\label{tab:fokusg_zwischen_rater}
\end{table*}

Table~\ref{tab:fokusg_zwischen_rater} presents the interrater agreement among participants within both focus groups. Here, $n$ denotes the number of relevant explanation needs in which the respective category was assigned by at least one participant.

For the category \textit{System behavior}, the focus group with direct taxonomy introduction showed only slight agreement, with a Fleiss’ $\kappa$ value of 0.07 across ten coded items. In contrast, the group with delayed taxonomy introduction reached an almost perfect agreement of 0.83 for the same category. The corresponding subcategories, such as \textit{Bugs \& Crashes} and \textit{Algorithm}, also achieved substantial agreement under this condition.  

The category \textit{Interaction} exhibited moderate agreement in the delayed taxonomy condition and only fair agreement when the taxonomy was introduced directly. The subcategory \textit{Operation}, in particular, showed the lowest consistency (0.02 and 0.17).  
\textit{Feature missing} yielded comparatively high values (0.50 and 0.49). \textit{Security \& Privacy} had the highest $\kappa$ scores (0.84 and 1.00), but these estimates are based on only four items in the direct focus group and two in the delayed focus group.  

In contrast, \textit{UI} showed slight agreement under the direct condition ($\kappa$ = 0.19) and fair agreement under the delayed condition ($\kappa$ = 0.38). The category \textit{Business} appeared rarely and resulted in negative $\kappa$ values due to the very low number of occurrences.  

In the two observed focus groups, overall Fleiss' $\kappa$ was higher with delayed introduction: 0.55 versus 0.36 for main categories and 0.43 versus 0.26 for subcategories. These are descriptive differences between one group per procedure. They suggest a possible timing benefit, but do not establish stronger shared understanding in general.

\paragraph{Agreement between Participants and Requirements Engineer}

To assess the consistency between participants and the requirements engineer in the focus groups, we compared each participant’s categorization individually with that of the requirements engineer using Cohen’s $\kappa$, which accounts for chance agreement. Table~\ref{table:cohen_kappa_rater_mir_fokusg} presents the corresponding results across both focus groups, where $n$ indicates the number of participants considered for each category.

\begin{table*}[!t]
\centering
\resizebox{\textwidth}{!}{
\begin{tabular}{lrrrrrrrrrr|}
\cmidrule{2-11}
\multicolumn{1}{l|}{} &
  \multicolumn{5}{c|}{Direct taxonomy introduction} &
  \multicolumn{5}{c|}{Delayed taxonomy introduction} \\ \hline
\multicolumn{1}{|l|}{Category} &
  \multicolumn{1}{r|}{Min} &
  \multicolumn{1}{r|}{Max} &
  \multicolumn{1}{r|}{Avg} &
  \multicolumn{1}{r|}{Median} &
  \multicolumn{1}{r|}{n} &
  \multicolumn{1}{r|}{Min} &
  \multicolumn{1}{r|}{Max} &
  \multicolumn{1}{r|}{Avg} &
  \multicolumn{1}{r|}{Median} &
  \multicolumn{1}{r|}{n} \\ \hline
\multicolumn{11}{|c|}{System behavior} \\ \hline
\multicolumn{1}{|l|}{System behavior (main cat.)} &
  \multicolumn{1}{r|}{-0.12} &
  \multicolumn{1}{r|}{0.32} &
  \multicolumn{1}{r|}{0.20} &
  \multicolumn{1}{r|}{0.25} &
  \multicolumn{1}{r|}{6} &
  \multicolumn{1}{r|}{0.71} &
  \multicolumn{1}{r|}{1.00} &
  \multicolumn{1}{r|}{0.79} &
  \multicolumn{1}{r|}{0.73} &
  6 \\ \hline
\multicolumn{1}{|l|}{Unexpected system behavior} &
  \multicolumn{1}{r|}{-0.06} &
  \multicolumn{1}{r|}{0.47} &
  \multicolumn{1}{r|}{0.10} &
  \multicolumn{1}{r|}{-0.03} &
  \multicolumn{1}{r|}{6} &
  \multicolumn{1}{r|}{0} &
  \multicolumn{1}{r|}{0} &
  \multicolumn{1}{r|}{0} &
  \multicolumn{1}{r|}{0} &
  5 \\
\multicolumn{1}{|l|}{Bugs \& crashes} &
  \multicolumn{1}{r|}{0} &
  \multicolumn{1}{r|}{0} &
  \multicolumn{1}{r|}{0} &
  \multicolumn{1}{r|}{0} &
  \multicolumn{1}{r|}{4} &
  \multicolumn{1}{r|}{0} &
  \multicolumn{1}{r|}{1.00} &
  \multicolumn{1}{r|}{0.66} &
  \multicolumn{1}{r|}{0.65} &
  6 \\
\multicolumn{1}{|l|}{Algorithm} &
  \multicolumn{1}{r|}{0} &
  \multicolumn{1}{r|}{0} &
  \multicolumn{1}{r|}{0} &
  \multicolumn{1}{r|}{0} &
  \multicolumn{1}{r|}{1} &
  \multicolumn{1}{r|}{0.36} &
  \multicolumn{1}{r|}{1.00} &
  \multicolumn{1}{r|}{0.72} &
  \multicolumn{1}{r|}{0.65} &
  6 \\
\multicolumn{1}{|l|}{Consequences} &
  \multicolumn{1}{r|}{0} &
  \multicolumn{1}{r|}{0.65} &
  \multicolumn{1}{r|}{0.10} &
  \multicolumn{1}{r|}{0} &
  \multicolumn{1}{r|}{6} &
  \multicolumn{1}{r|}{0} &
  \multicolumn{1}{r|}{1.00} &
  \multicolumn{1}{r|}{0.33} &
  \multicolumn{1}{r|}{0} &
  6 \\ \hline
\multicolumn{11}{|c|}{Interaction} \\ \hline
\multicolumn{1}{|l|}{Interaction (main cat.)} &
  \multicolumn{1}{r|}{-0.08} &
  \multicolumn{1}{r|}{0.19} &
  \multicolumn{1}{r|}{0.06} &
  \multicolumn{1}{r|}{0.06} &
  \multicolumn{1}{r|}{6} &
  \multicolumn{1}{r|}{-0.21} &
  \multicolumn{1}{r|}{0.52} &
  \multicolumn{1}{r|}{0.28} &
  \multicolumn{1}{r|}{0.34} &
  6 \\ \hline
\multicolumn{1}{|l|}{Operation} &
  \multicolumn{1}{r|}{-0.06} &
  \multicolumn{1}{r|}{0.12} &
  \multicolumn{1}{r|}{0.01} &
  \multicolumn{1}{r|}{0} &
  \multicolumn{1}{r|}{6} &
  \multicolumn{1}{r|}{-0.05} &
  \multicolumn{1}{r|}{1.00} &
  \multicolumn{1}{r|}{0.41} &
  \multicolumn{1}{r|}{0.36} &
  6 \\
\multicolumn{1}{|l|}{Navigation} &
  \multicolumn{1}{r|}{0} &
  \multicolumn{1}{r|}{0} &
  \multicolumn{1}{r|}{0} &
  \multicolumn{1}{r|}{0} &
  \multicolumn{1}{r|}{3} &
  \multicolumn{1}{r|}{0} &
  \multicolumn{1}{r|}{0.78} &
  \multicolumn{1}{r|}{0.50} &
  \multicolumn{1}{r|}{0.56} &
  6 \\
\multicolumn{1}{|l|}{Introduction} &
  \multicolumn{1}{r|}{0} &
  \multicolumn{1}{r|}{0} &
  \multicolumn{1}{r|}{0} &
  \multicolumn{1}{r|}{0} &
  \multicolumn{1}{r|}{5} &
  \multicolumn{1}{r|}{0} &
  \multicolumn{1}{r|}{0} &
  \multicolumn{1}{r|}{0} &
  \multicolumn{1}{r|}{0} &
  6 \\ \hline
\multicolumn{11}{|c|}{Feature missing} \\ \hline
\multicolumn{1}{|l|}{Feature missing (main cat.)} &
  \multicolumn{1}{r|}{-0.06} &
  \multicolumn{1}{r|}{0.47} &
  \multicolumn{1}{r|}{0.27} &
  \multicolumn{1}{r|}{0.28} &
  \multicolumn{1}{r|}{6} &
  \multicolumn{1}{r|}{0.16} &
  \multicolumn{1}{r|}{0.78} &
  \multicolumn{1}{r|}{0.52} &
  \multicolumn{1}{r|}{0.53} &
  6 \\ \hline
\multicolumn{11}{|c|}{Domain knowledge} \\ \hline
\multicolumn{1}{|l|}{Domain knowledge (main cat.)} &
  \multicolumn{1}{r|}{0} &
  \multicolumn{1}{r|}{0.33} &
  \multicolumn{1}{r|}{0.20} &
  \multicolumn{1}{r|}{0.27} &
  \multicolumn{1}{r|}{6} &
  \multicolumn{1}{r|}{0} &
  \multicolumn{1}{r|}{0.41} &
  \multicolumn{1}{r|}{0.21} &
  \multicolumn{1}{r|}{0.21} &
  6 \\ \hline
\multicolumn{1}{|l|}{System-specific elements} &
  \multicolumn{1}{r|}{-0.16} &
  \multicolumn{1}{r|}{0.51} &
  \multicolumn{1}{r|}{0.14} &
  \multicolumn{1}{r|}{0.06} &
  \multicolumn{1}{r|}{6} &
  \multicolumn{1}{r|}{0} &
  \multicolumn{1}{r|}{0.20} &
  \multicolumn{1}{r|}{0.12} &
  \multicolumn{1}{r|}{0.16} &
  6 \\
\multicolumn{1}{|l|}{Terminology} &
  \multicolumn{1}{r|}{0} &
  \multicolumn{1}{r|}{0.52} &
  \multicolumn{1}{r|}{0.30} &
  \multicolumn{1}{r|}{0.31} &
  \multicolumn{1}{r|}{6} &
  \multicolumn{1}{r|}{-0.05} &
  \multicolumn{1}{r|}{0.65} &
  \multicolumn{1}{r|}{0.08} &
  \multicolumn{1}{r|}{-0.03} &
  6 \\ \hline
\multicolumn{11}{|c|}{Business} \\ \hline
\multicolumn{1}{|l|}{Business (main cat.)} &
  \multicolumn{1}{r|}{-} &
  \multicolumn{1}{r|}{-} &
  \multicolumn{1}{r|}{-} &
  \multicolumn{1}{r|}{-} &
  \multicolumn{1}{r|}{0} &
  \multicolumn{1}{r|}{0} &
  \multicolumn{1}{r|}{0} &
  \multicolumn{1}{r|}{0} &
  \multicolumn{1}{r|}{0} &
  1 \\ \hline
\multicolumn{11}{|c|}{Security \& Privacy} \\ \hline
\multicolumn{1}{|l|}{Security \& Privacy (main cat.)} &
  \multicolumn{1}{r|}{0.63} &
  \multicolumn{1}{r|}{1.00} &
  \multicolumn{1}{r|}{0.94} &
  \multicolumn{1}{r|}{1.00} &
  \multicolumn{1}{r|}{6} &
  \multicolumn{1}{r|}{1.00} &
  \multicolumn{1}{r|}{1.00} &
  \multicolumn{1}{r|}{1.00} &
  \multicolumn{1}{r|}{1.00} &
  6 \\ \hline
\multicolumn{1}{|l|}{Privacy} &
  \multicolumn{1}{r|}{0} &
  \multicolumn{1}{r|}{0} &
  \multicolumn{1}{r|}{0} &
  \multicolumn{1}{r|}{0} &
  \multicolumn{1}{r|}{1} &
  \multicolumn{1}{r|}{0.65} &
  \multicolumn{1}{r|}{1.00} &
  \multicolumn{1}{r|}{0.71} &
  \multicolumn{1}{r|}{0.65} &
  6 \\
\multicolumn{1}{|l|}{Security} &
  \multicolumn{1}{r|}{0} &
  \multicolumn{1}{r|}{1.00} &
  \multicolumn{1}{r|}{0.78} &
  \multicolumn{1}{r|}{1.00} &
  \multicolumn{1}{r|}{6} &
  \multicolumn{1}{r|}{0} &
  \multicolumn{1}{r|}{1.00} &
  \multicolumn{1}{r|}{0.17} &
  \multicolumn{1}{r|}{0} &
  6 \\ \hline
\multicolumn{11}{|c|}{User Interface} \\ \hline
\multicolumn{1}{|l|}{User Interface (main cat.)} &
  \multicolumn{1}{r|}{0} &
  \multicolumn{1}{r|}{0.62} &
  \multicolumn{1}{r|}{0.22} &
  \multicolumn{1}{r|}{0.17} &
  \multicolumn{1}{r|}{6} &
  \multicolumn{1}{r|}{0.21} &
  \multicolumn{1}{r|}{0.63} &
  \multicolumn{1}{r|}{0.40} &
  \multicolumn{1}{r|}{0.39} &
  6 \\ \hline
\multicolumn{1}{|l|}{Overall main categories} &
  \multicolumn{1}{r|}{0.11} &
  \multicolumn{1}{r|}{0.38} &
  \multicolumn{1}{r|}{0.26} &
  \multicolumn{1}{r|}{0.26} &
  \multicolumn{1}{r|}{6} &
  \multicolumn{1}{r|}{0.29} &
  \multicolumn{1}{r|}{0.62} &
  \multicolumn{1}{r|}{0.46} &
  \multicolumn{1}{r|}{0.48} &
  6 \\ \hline
\multicolumn{1}{|l|}{Overall subcategories} &
  \multicolumn{1}{r|}{0.13} &
  \multicolumn{1}{r|}{0.25} &
  \multicolumn{1}{r|}{0.21} &
  \multicolumn{1}{r|}{0.22} &
  \multicolumn{1}{r|}{6} &
  \multicolumn{1}{r|}{0.15} &
  \multicolumn{1}{r|}{0.61} &
  \multicolumn{1}{r|}{0.37} &
  \multicolumn{1}{r|}{0.36} &
  6 \\ \hline
\end{tabular}}
\caption{Cohen’s $\kappa$ per category between the six raters and the requirements engineer in both focus groups, where $n$ indicates the number of participants considered for each category.}
\label{table:cohen_kappa_rater_mir_fokusg}
\end{table*}

\begin{table*}[!t]
\centering
\resizebox{\textwidth}{!}{
\begin{tabular}{|lrrrr|}
\hline
\multicolumn{1}{|l|}{\multirow{2}{*}{\textbf{Category}}} &
  \multicolumn{2}{c|}{\textbf{Direct taxonomy introduction}} &
  \multicolumn{2}{c|}{\textbf{Delayed taxonomy introduction}} \\
  \cmidrule{2-5}
\multicolumn{1}{|l|}{} &
  \multicolumn{1}{r|}{\textbf{Cohen’s $\kappa$}} &
  \multicolumn{1}{r|}{\textbf{n}} &
  \multicolumn{1}{r|}{\textbf{Cohen’s $\kappa$}} &
  \multicolumn{1}{r|}{\textbf{n}} \\ \hline
\multicolumn{5}{|c|}{\textbf{System behavior}} \\ \hline
\multicolumn{1}{|l|}{System behavior (main cat.)} &
  \multicolumn{1}{r|}{0} &
  \multicolumn{1}{r|}{4} &
  \multicolumn{1}{r|}{0.87} &
  5 \\ \hline
\multicolumn{1}{|l|}{Unexpected system behavior} &
  \multicolumn{1}{r|}{0.47} &
  \multicolumn{1}{r|}{3} &
  \multicolumn{1}{r|}{0} &
  1 \\
\multicolumn{1}{|l|}{Bugs \& crashes} &
  \multicolumn{1}{r|}{0} &
  \multicolumn{1}{r|}{1} &
  \multicolumn{1}{r|}{0.65} &
  2 \\
\multicolumn{1}{|l|}{Algorithm} &
  \multicolumn{1}{r|}{-} &
  \multicolumn{1}{r|}{0} &
  \multicolumn{1}{r|}{0.65} &
  2 \\
\multicolumn{1}{|l|}{Consequences} &
  \multicolumn{1}{r|}{0} &
  \multicolumn{1}{r|}{1} &
  \multicolumn{1}{r|}{0} &
  1 \\ \hline
\multicolumn{5}{|c|}{\textbf{Interaction}} \\ \hline
\multicolumn{1}{|l|}{Interaction (main cat.)} &
  \multicolumn{1}{r|}{0.12} &
  \multicolumn{1}{r|}{10} &
  \multicolumn{1}{r|}{0.46} &
  10 \\ \hline
\multicolumn{1}{|l|}{Operation} &
  \multicolumn{1}{r|}{-0.04} &
  \multicolumn{1}{r|}{2} &
  \multicolumn{1}{r|}{1.00} &
  2 \\
\multicolumn{1}{|l|}{Navigation} &
  \multicolumn{1}{r|}{-} &
  \multicolumn{1}{r|}{0} &
  \multicolumn{1}{r|}{1.00} &
  2 \\
\multicolumn{1}{|l|}{Introduction} &
  \multicolumn{1}{r|}{0} &
  \multicolumn{1}{r|}{9} &
  \multicolumn{1}{r|}{0} &
  5 \\ \hline
\multicolumn{5}{|c|}{\textbf{Feature missing}} \\ \hline
\multicolumn{1}{|l|}{Feature missing (main cat.)} &
  \multicolumn{1}{r|}{0.23} &
  \multicolumn{1}{r|}{6} &
  \multicolumn{1}{r|}{0.66} &
  7 \\ \hline
\multicolumn{5}{|c|}{\textbf{Domain knowledge}} \\ \hline
\multicolumn{1}{|l|}{Domain knowledge (main cat.)} &
  \multicolumn{1}{r|}{0.33} &
  \multicolumn{1}{r|}{14} &
  \multicolumn{1}{r|}{0.15} &
  9 \\ \hline
\multicolumn{1}{|l|}{System-specific elements} &
  \multicolumn{1}{r|}{0.14} &
  \multicolumn{1}{r|}{9} &
  \multicolumn{1}{r|}{0.20} &
  7 \\
\multicolumn{1}{|l|}{Terminology} &
  \multicolumn{1}{r|}{0.19} &
  \multicolumn{1}{r|}{6} &
  \multicolumn{1}{r|}{0} &
  2 \\ \hline
\multicolumn{5}{|c|}{\textbf{Business}} \\ \hline
\multicolumn{1}{|l|}{Business (main cat.)} &
  \multicolumn{1}{r|}{-} &
  \multicolumn{1}{r|}{0} &
  \multicolumn{1}{r|}{-} &
  0 \\ \hline
\multicolumn{5}{|c|}{\textbf{Security \& Privacy}} \\ \hline
\multicolumn{1}{|l|}{Security \& Privacy (main cat.)} &
  \multicolumn{1}{r|}{1.00} &
  \multicolumn{1}{r|}{2} &
  \multicolumn{1}{r|}{1.00} &
  2 \\ \hline
\multicolumn{1}{|l|}{Privacy} &
  \multicolumn{1}{r|}{-} &
  \multicolumn{1}{r|}{0} &
  \multicolumn{1}{r|}{0.65} &
  2 \\
\multicolumn{1}{|l|}{Security} &
  \multicolumn{1}{r|}{0.37} &
  \multicolumn{1}{r|}{4} &
  \multicolumn{1}{r|}{0} &
  1 \\ \hline
\multicolumn{5}{|c|}{\textbf{User Interface}} \\ \hline
\multicolumn{1}{|l|}{User Interface (main cat.)} &
  \multicolumn{1}{r|}{0.34} &
  \multicolumn{1}{r|}{4} &
  \multicolumn{1}{r|}{0.42} &
  6 \\ \hline
\multicolumn{1}{|l|}{\textbf{Overall main categories}} &
  \multicolumn{1}{r|}{\textbf{0.29}} &
  \multicolumn{1}{r|}{25} &
  \multicolumn{1}{r|}{\textbf{0.54}} &
  28 \\ \hline
\multicolumn{1}{|l|}{\textbf{Overall subcategories}} &
  \multicolumn{1}{r|}{\textbf{0.23}} &
  \multicolumn{1}{r|}{25} &
  \multicolumn{1}{r|}{\textbf{0.45}} &
  28 \\ \hline
\end{tabular}}
\caption{Interrater agreement between the majority vote and the requirements engineer in both focus groups, measured with Cohen’s $\kappa$, where $n$ indicates the number of relevant explanation needs (bold values summarize agreement across all main categories or all subcategories).}
\label{tab:majority_voting_fokusg}
\end{table*}

Table~\ref{tab:majority_voting_fokusg} summarizes the interrater agreement between the majority vote of the six participants and the requirements engineer across both focus groups. Here, $n$ indicates the number of relevant explanation needs for which at least one participant selected the respective category. A majority vote was defined as the most frequently chosen category among the six participants for each explanation need.  

The majority-vote comparison showed higher values for several categories in the delayed focus group, but the pattern was not uniform. For \textit{System behavior}, Cohen's $\kappa$ was 0.00 with direct introduction and 0.87 with delayed introduction. \textit{Bugs \& Crashes} and \textit{Algorithm} reached 0.65 with delayed introduction. These descriptive differences concern one focus group per procedure.

The category \textit{Interaction} showed moderate improvement from $\kappa = 0.12$ to $\kappa = 0.46$, while \textit{Feature missing} exhibited a comparable trend, increasing from $\kappa = 0.23$ to $\kappa = 0.66$. The category \textit{Domain} showed inconsistent patterns: while some subcategories improved slightly, the main category itself decreased from the direct to the delayed condition. 
\textit{Business} did not occur under either condition.  

For the main category \textit{Security \& Privacy}, majority-vote--analyst agreement was perfect under both conditions ($\kappa=1.00$), based on only two category-relevant items per condition. The category \textit{UI} also improved slightly under the delayed condition, from $\kappa = 0.34$ to $\kappa = 0.42$.  

The majority-vote results were descriptively higher in the delayed focus group: overall $\kappa$ was 0.54 versus 0.29 for main categories and 0.45 versus 0.23 for subcategories. These results compare one focus group per procedure and therefore provide suggestive evidence rather than a confirmed timing benefit.

\noindent\fbox{%
\parbox{\dimexpr\columnwidth-2\fboxsep-2\fboxrule\relax}{%
\textbf{Findings.} Overall agreement was descriptively higher in the delayed focus group. Overall Fleiss' $\kappa$ for main categories was 0.55 versus 0.36 with direct introduction. Majority-vote results showed a similar overall pattern. Security \& Privacy estimates were high but based on only two to four category-relevant items. Operation, Introduction, and parts of UI remained difficult to distinguish. With one focus group per procedure, the timing comparison is suggestive.%
}}

\subsubsection{Interviews}

Since interviews were conducted individually, participants categorized only their own explanation needs. Therefore, interrater agreement could not be calculated among multiple raters, but only between each participant and the requirements engineer.  
We therefore report Cohen’s $\kappa$ values between the interview participants and the requirements engineer to evaluate how consistently participants applied the taxonomy compared to the analyst’s categorizations.

\begin{table*}[!t]
\centering
\resizebox{\textwidth}{!}{
\begin{tabular}{lrrrrrrrrrr|}
\cmidrule{2-11}
\multicolumn{1}{l|}{} &
  \multicolumn{5}{c|}{\textbf{Direct taxonomy introduction}} &
  \multicolumn{5}{c|}{\textbf{Delayed taxonomy introduction}} \\ \hline
\multicolumn{1}{|l|}{\textbf{Category}} &
  \multicolumn{1}{r|}{\textbf{Min}} &
  \multicolumn{1}{r|}{\textbf{Max}} &
  \multicolumn{1}{r|}{\textbf{Avg}} &
  \multicolumn{1}{r|}{\textbf{Median}} &
  \multicolumn{1}{r|}{\textbf{n}} &
  \multicolumn{1}{r|}{\textbf{Min}} &
  \multicolumn{1}{r|}{\textbf{Max}} &
  \multicolumn{1}{r|}{\textbf{Avg}} &
  \multicolumn{1}{r|}{\textbf{Median}} &
  \multicolumn{1}{r|}{\textbf{n}} \\ \hline
\multicolumn{11}{|c|}{\textbf{System behavior}} \\ \hline
\multicolumn{1}{|l|}{System behavior (main cat.)} &
  \multicolumn{1}{r|}{-0.09} &
  \multicolumn{1}{r|}{1.00} &
  \multicolumn{1}{r|}{0.41} &
  \multicolumn{1}{r|}{0.47} &
  \multicolumn{1}{r|}{7} &
  \multicolumn{1}{r|}{0} &
  \multicolumn{1}{r|}{1.00} &
  \multicolumn{1}{r|}{0.60} &
  \multicolumn{1}{r|}{0.69} &
  \multicolumn{1}{r|}{8} \\ \hline
\multicolumn{1}{|l|}{Unexpected system behavior} &
  \multicolumn{1}{r|}{0} &
  \multicolumn{1}{r|}{0.79} &
  \multicolumn{1}{r|}{0.36} &
  \multicolumn{1}{r|}{0.37} &
  \multicolumn{1}{r|}{6} &
  \multicolumn{1}{r|}{0} &
  \multicolumn{1}{r|}{0.78} &
  \multicolumn{1}{r|}{0.48} &
  \multicolumn{1}{r|}{0.61} &
  \multicolumn{1}{r|}{8} \\
\multicolumn{1}{|l|}{Bugs \& crashes} &
  \multicolumn{1}{r|}{0} &
  \multicolumn{1}{r|}{1.00} &
  \multicolumn{1}{r|}{0.49} &
  \multicolumn{1}{r|}{0.46} &
  \multicolumn{1}{r|}{3} &
  \multicolumn{1}{r|}{0} &
  \multicolumn{1}{r|}{0.74} &
  \multicolumn{1}{r|}{0.19} &
  \multicolumn{1}{r|}{0} &
  \multicolumn{1}{r|}{4} \\
\multicolumn{1}{|l|}{Algorithm} &
  \multicolumn{1}{r|}{0} &
  \multicolumn{1}{r|}{0} &
  \multicolumn{1}{r|}{0} &
  \multicolumn{1}{r|}{0} &
  \multicolumn{1}{r|}{3} &
  \multicolumn{1}{r|}{0} &
  \multicolumn{1}{r|}{1.00} &
  \multicolumn{1}{r|}{0.50} &
  \multicolumn{1}{r|}{0.50} &
  \multicolumn{1}{r|}{2} \\
\multicolumn{1}{|l|}{Consequences} &
  \multicolumn{1}{r|}{0} &
  \multicolumn{1}{r|}{0} &
  \multicolumn{1}{r|}{0} &
  \multicolumn{1}{r|}{0} &
  \multicolumn{1}{r|}{2} &
  \multicolumn{1}{r|}{0} &
  \multicolumn{1}{r|}{0} &
  \multicolumn{1}{r|}{0} &
  \multicolumn{1}{r|}{0} &
  \multicolumn{1}{r|}{3} \\ \hline
\multicolumn{11}{|c|}{\textbf{Interaction}} \\ \hline
\multicolumn{1}{|l|}{Interaction (main cat.)} &
  \multicolumn{1}{r|}{0} &
  \multicolumn{1}{r|}{0.50} &
  \multicolumn{1}{r|}{0.26} &
  \multicolumn{1}{r|}{0.29} &
  \multicolumn{1}{r|}{7} &
  \multicolumn{1}{r|}{0.29} &
  \multicolumn{1}{r|}{1.00} &
  \multicolumn{1}{r|}{0.48} &
  \multicolumn{1}{r|}{0.41} &
  \multicolumn{1}{r|}{7} \\ \hline
\multicolumn{1}{|l|}{Operation} &
  \multicolumn{1}{r|}{-0.10} &
  \multicolumn{1}{r|}{0} &
  \multicolumn{1}{r|}{-0.04} &
  \multicolumn{1}{r|}{0} &
  \multicolumn{1}{r|}{5} &
  \multicolumn{1}{r|}{-0.09} &
  \multicolumn{1}{r|}{0} &
  \multicolumn{1}{r|}{-0.03} &
  \multicolumn{1}{r|}{0} &
  \multicolumn{1}{r|}{5} \\
\multicolumn{1}{|l|}{Navigation} &
  \multicolumn{1}{r|}{0} &
  \multicolumn{1}{r|}{0.63} &
  \multicolumn{1}{r|}{0.18} &
  \multicolumn{1}{r|}{0} &
  \multicolumn{1}{r|}{7} &
  \multicolumn{1}{r|}{0} &
  \multicolumn{1}{r|}{0.62} &
  \multicolumn{1}{r|}{0.38} &
  \multicolumn{1}{r|}{0.41} &
  \multicolumn{1}{r|}{6} \\
\multicolumn{1}{|l|}{Introduction} &
  \multicolumn{1}{r|}{0} &
  \multicolumn{1}{r|}{1.00} &
  \multicolumn{1}{r|}{0.75} &
  \multicolumn{1}{r|}{1.00} &
  \multicolumn{1}{r|}{4} &
  \multicolumn{1}{r|}{0.47} &
  \multicolumn{1}{r|}{1.00} &
  \multicolumn{1}{r|}{0.75} &
  \multicolumn{1}{r|}{0.65} &
  \multicolumn{1}{r|}{5} \\ \hline
\multicolumn{11}{|c|}{\textbf{Feature missing}} \\ \hline
\multicolumn{1}{|l|}{Feature missing} &
  \multicolumn{1}{r|}{0} &
  \multicolumn{1}{r|}{0.64} &
  \multicolumn{1}{r|}{0.30} &
  \multicolumn{1}{r|}{0.23} &
  \multicolumn{1}{r|}{5} &
  \multicolumn{1}{r|}{0.31} &
  \multicolumn{1}{r|}{1.00} &
  \multicolumn{1}{r|}{0.69} &
  \multicolumn{1}{r|}{0.62} &
  \multicolumn{1}{r|}{7} \\ \hline
\multicolumn{11}{|c|}{\textbf{Domain knowledge}} \\ \hline
\multicolumn{1}{|l|}{Domain knowledge (main cat.)} &
  \multicolumn{1}{r|}{0} &
  \multicolumn{1}{r|}{1.00} &
  \multicolumn{1}{r|}{0.23} &
  \multicolumn{1}{r|}{0.03} &
  \multicolumn{1}{r|}{9} &
  \multicolumn{1}{r|}{0} &
  \multicolumn{1}{r|}{1.00} &
  \multicolumn{1}{r|}{0.42} &
  \multicolumn{1}{r|}{0.53} &
  \multicolumn{1}{r|}{9} \\ \hline
\multicolumn{1}{|l|}{System-specific elements} &
  \multicolumn{1}{r|}{-0.24} &
  \multicolumn{1}{r|}{1.00} &
  \multicolumn{1}{r|}{0.15} &
  \multicolumn{1}{r|}{0} &
  \multicolumn{1}{r|}{9} &
  \multicolumn{1}{r|}{0} &
  \multicolumn{1}{r|}{1.00} &
  \multicolumn{1}{r|}{0.35} &
  \multicolumn{1}{r|}{0.20} &
  \multicolumn{1}{r|}{9} \\
\multicolumn{1}{|l|}{Terminology} &
  \multicolumn{1}{r|}{-0.07} &
  \multicolumn{1}{r|}{0.67} &
  \multicolumn{1}{r|}{0.19} &
  \multicolumn{1}{r|}{0} &
  \multicolumn{1}{r|}{6} &
  \multicolumn{1}{r|}{0} &
  \multicolumn{1}{r|}{0.80} &
  \multicolumn{1}{r|}{0.27} &
  \multicolumn{1}{r|}{0.14} &
  \multicolumn{1}{r|}{4} \\ \hline
\multicolumn{11}{|c|}{\textbf{Business}} \\ \hline
\multicolumn{1}{|l|}{Business} &
  \multicolumn{1}{r|}{-} &
  \multicolumn{1}{r|}{-} &
  \multicolumn{1}{r|}{-} &
  \multicolumn{1}{r|}{-} &
  \multicolumn{1}{r|}{0} &
  \multicolumn{1}{r|}{0} &
  \multicolumn{1}{r|}{0} &
  \multicolumn{1}{r|}{0} &
  \multicolumn{1}{r|}{0} &
  \multicolumn{1}{r|}{1} \\ \hline
\multicolumn{11}{|c|}{\textbf{Security \& Privacy}} \\ \hline
\multicolumn{1}{|l|}{\begin{tabular}[c]{@{}l@{}}Security \& Privacy\\ (main cat.)\end{tabular}} &
  \multicolumn{1}{r|}{1.00} &
  \multicolumn{1}{r|}{1.00} &
  \multicolumn{1}{r|}{1.00} &
  \multicolumn{1}{r|}{1.00} &
  \multicolumn{1}{r|}{3} &
  \multicolumn{1}{r|}{0} &
  \multicolumn{1}{r|}{1.00} &
  \multicolumn{1}{r|}{0.40} &
  \multicolumn{1}{r|}{0.30} &
  \multicolumn{1}{r|}{4} \\ \hline
\multicolumn{1}{|l|}{Privacy} &
  \multicolumn{1}{r|}{1.00} &
  \multicolumn{1}{r|}{1.00} &
  \multicolumn{1}{r|}{1.00} &
  \multicolumn{1}{r|}{1.00} &
  \multicolumn{1}{r|}{1} &
  \multicolumn{1}{r|}{1.00} &
  \multicolumn{1}{r|}{1.00} &
  \multicolumn{1}{r|}{1.00} &
  \multicolumn{1}{r|}{1.00} &
  \multicolumn{1}{r|}{1} \\
\multicolumn{1}{|l|}{Security} &
  \multicolumn{1}{r|}{1.00} &
  \multicolumn{1}{r|}{1.00} &
  \multicolumn{1}{r|}{1.00} &
  \multicolumn{1}{r|}{1.00} &
  \multicolumn{1}{r|}{2} &
  \multicolumn{1}{r|}{0} &
  \multicolumn{1}{r|}{0.60} &
  \multicolumn{1}{r|}{0.20} &
  \multicolumn{1}{r|}{0} &
  \multicolumn{1}{r|}{3} \\ \hline
\multicolumn{11}{|c|}{\textbf{User Interface}} \\ \hline
\multicolumn{1}{|l|}{\begin{tabular}[c]{@{}l@{}}User Interface \\ (main cat.)\end{tabular}} &
  \multicolumn{1}{r|}{0} &
  \multicolumn{1}{r|}{1.00} &
  \multicolumn{1}{r|}{0.48} &
  \multicolumn{1}{r|}{0.44} &
  \multicolumn{1}{r|}{9} &
  \multicolumn{1}{r|}{0} &
  \multicolumn{1}{r|}{1.00} &
  \multicolumn{1}{r|}{0.54} &
  \multicolumn{1}{r|}{0.49} &
  \multicolumn{1}{r|}{8} \\ \hline
\multicolumn{1}{|l|}{\textbf{Overall main categories}} &
  \multicolumn{1}{r|}{0} &
  \multicolumn{1}{r|}{0.79} &
  \multicolumn{1}{r|}{0.40} &
  \multicolumn{1}{r|}{0.45} &
  \multicolumn{1}{r|}{9} &
  \multicolumn{1}{r|}{0.32} &
  \multicolumn{1}{r|}{1.00} &
  \multicolumn{1}{r|}{0.53} &
  \multicolumn{1}{r|}{0.47} &
  \multicolumn{1}{r|}{9} \\ \hline
\multicolumn{1}{|l|}{\textbf{Overall subcategories}} &
  \multicolumn{1}{r|}{0} &
  \multicolumn{1}{r|}{0.68} &
  \multicolumn{1}{r|}{0.34} &
  \multicolumn{1}{r|}{0.37} &
  \multicolumn{1}{r|}{9} &
  \multicolumn{1}{r|}{0.29} &
  \multicolumn{1}{r|}{0.88} &
  \multicolumn{1}{r|}{0.47} &
  \multicolumn{1}{r|}{0.43} &
  \multicolumn{1}{r|}{9} \\ \hline
\end{tabular}}
\caption{Cohen’s $\kappa$ per category between the interview participants and the requirements engineer across all 18 interviews, where $n$ indicates the number of participants considered.}
\label{table:cohen_kappa_interviews}
\end{table*}

Table~\ref{table:cohen_kappa_interviews} presents the Cohen’s $\kappa$ values per category between the interview participants and the requirements engineer across all 18 interviews, where $n$ indicates the number of participants included in each calculation.

Overall, higher $\kappa$ values were observed under delayed taxonomy introduction for most main categories. For example, the median $\kappa$ for the main category \textit{System behavior} increased from 0.47 under the direct taxonomy condition to 0.69 under the delayed taxonomy condition. However, several subcategories such as \textit{Bugs \& Crashes}, \textit{Algorithm}, and \textit{Consequences} showed low or unstable $\kappa$ values, partly because these categories occurred only rarely (e.g., $n<4$).

Agreement in the category \textit{Interaction} was generally lower. The subcategory \textit{Operation} showed very low consistency in both versions (median $\kappa = 0.00$), while \textit{Navigation} improved from a median $\kappa$ of 0.00 to 0.41 under the delayed condition. By contrast, \textit{Introduction} showed comparatively high consistency in both variants.

In these interviews, overall median $\kappa$ was 0.45 with direct and 0.47 with delayed introduction for main categories, and 0.37 versus 0.43 for subcategories. These small descriptive differences are compatible with a possible benefit, but the nine interviews per procedure do not establish improved categorization consistency in general.

\noindent\fbox{%
\parbox{\dimexpr\columnwidth-2\fboxsep-2\fboxrule\relax}{%
\textbf{Findings (Interviews).} Reliability was assessed between each participant and the requirements engineer. Overall main-category medians differed only slightly (0.45 direct; 0.47 delayed), with subcategory medians of 0.37 and 0.43. Category-specific results varied, and some categories were rare. With nine interviews per procedure, the results are suggestive rather than evidence of a consistent timing benefit.%
}}

\subsubsection{Survey}

In the online survey, participants also categorized their own explanation needs using the taxonomy. Since participants provided only a small number of explanation needs each (2.51 on average; see Table~\ref{table:Overview_Methods}), Cohen’s $\kappa$ could not be meaningfully calculated for most respondents, as valid $\kappa$ values require at least two coded instances per rater. We therefore report descriptive matching rates between participants and the requirements engineer for the survey data. These values provide an indicative overview of category-level consistency, but they should not be interpreted as chance-corrected reliability measures and are therefore not directly comparable to the $\kappa$-based results reported for focus groups and interviews.

\begin{table*}[!t]
\centering
\begin{tabular}{lrrrrr|}
\cmidrule{2-6}
\multicolumn{1}{l|}{} &
  \multicolumn{5}{c|}{\textbf{Matching rate}} \\ \hline
\multicolumn{1}{|l|}{\textbf{Category}} &
  \multicolumn{1}{r|}{\textbf{Min}} &
  \multicolumn{1}{r|}{\textbf{Max}} &
  \multicolumn{1}{r|}{\textbf{Avg}} &
  \multicolumn{1}{r|}{\textbf{Median}} &
  \multicolumn{1}{r|}{\textbf{n}} \\ \hline
\multicolumn{6}{|c|}{\textbf{System behavior}} \\ \hline
\multicolumn{1}{|l|}{System behavior (main cat.)} &
  \multicolumn{1}{r|}{0\%} &
  \multicolumn{1}{r|}{100\%} &
  \multicolumn{1}{r|}{47.99\%} &
  \multicolumn{1}{r|}{50\%} &
  \multicolumn{1}{r|}{91} \\ \hline
\multicolumn{1}{|l|}{Unexpected system behavior} &
  \multicolumn{1}{r|}{0\%} &
  \multicolumn{1}{r|}{100\%} &
  \multicolumn{1}{r|}{34.72\%} &
  \multicolumn{1}{r|}{0\%} &
  \multicolumn{1}{r|}{72} \\
\multicolumn{1}{|l|}{Bugs \& crashes} &
  \multicolumn{1}{r|}{0\%} &
  \multicolumn{1}{r|}{100\%} &
  \multicolumn{1}{r|}{40.62\%} &
  \multicolumn{1}{r|}{0\%} &
  \multicolumn{1}{r|}{16} \\
\multicolumn{1}{|l|}{Algorithm} &
  \multicolumn{1}{r|}{0\%} &
  \multicolumn{1}{r|}{100\%} &
  \multicolumn{1}{r|}{12\%} &
  \multicolumn{1}{r|}{0\%} &
  \multicolumn{1}{r|}{25} \\
\multicolumn{1}{|l|}{Consequences} &
  \multicolumn{1}{r|}{0\%} &
  \multicolumn{1}{r|}{100\%} &
  \multicolumn{1}{r|}{8.33\%} &
  \multicolumn{1}{r|}{0\%} &
  \multicolumn{1}{r|}{12} \\ \hline
\multicolumn{6}{|c|}{\textbf{Interaction}} \\ \hline
\multicolumn{1}{|l|}{Interaction (main cat.)} &
  \multicolumn{1}{r|}{0\%} &
  \multicolumn{1}{r|}{100\%} &
  \multicolumn{1}{r|}{27.53\%} &
  \multicolumn{1}{r|}{0\%} &
  \multicolumn{1}{r|}{99} \\ \hline
\multicolumn{1}{|l|}{Operation} &
  \multicolumn{1}{r|}{0\%} &
  \multicolumn{1}{r|}{100\%} &
  \multicolumn{1}{r|}{11.84\%} &
  \multicolumn{1}{r|}{0\%} &
  \multicolumn{1}{r|}{38} \\
\multicolumn{1}{|l|}{Navigation} &
  \multicolumn{1}{r|}{0\%} &
  \multicolumn{1}{r|}{100\%} &
  \multicolumn{1}{r|}{38.33\%} &
  \multicolumn{1}{r|}{0\%} &
  \multicolumn{1}{r|}{60} \\
\multicolumn{1}{|l|}{Introduction} &
  \multicolumn{1}{r|}{0\%} &
  \multicolumn{1}{r|}{100\%} &
  \multicolumn{1}{r|}{15.38\%} &
  \multicolumn{1}{r|}{0\%} &
  \multicolumn{1}{r|}{26} \\ \hline
\multicolumn{6}{|c|}{\textbf{Feature missing}} \\ \hline
\multicolumn{1}{|l|}{Feature missing} &
  \multicolumn{1}{r|}{0\%} &
  \multicolumn{1}{r|}{100\%} &
  \multicolumn{1}{r|}{45.41\%} &
  \multicolumn{1}{r|}{33.33\%} &
  \multicolumn{1}{r|}{57} \\ \hline
\multicolumn{6}{|c|}{\textbf{Domain knowledge}} \\ \hline
\multicolumn{1}{|l|}{Domain knowledge (main cat.)} &
  \multicolumn{1}{r|}{0\%} &
  \multicolumn{1}{r|}{100\%} &
  \multicolumn{1}{r|}{22.06\%} &
  \multicolumn{1}{r|}{0\%} &
  \multicolumn{1}{r|}{101} \\ \hline
\multicolumn{1}{|l|}{System-specific elements} &
  \multicolumn{1}{r|}{0\%} &
  \multicolumn{1}{r|}{100\%} &
  \multicolumn{1}{r|}{9.8\%} &
  \multicolumn{1}{r|}{0\%} &
  \multicolumn{1}{r|}{92} \\
\multicolumn{1}{|l|}{Terminology} &
  \multicolumn{1}{r|}{0\%} &
  \multicolumn{1}{r|}{100\%} &
  \multicolumn{1}{r|}{13.02\%} &
  \multicolumn{1}{r|}{0\%} &
  \multicolumn{1}{r|}{32} \\ \hline
\multicolumn{6}{|c|}{\textbf{Business}} \\ \hline
\multicolumn{1}{|l|}{Business} &
  \multicolumn{1}{r|}{0\%} &
  \multicolumn{1}{r|}{100\%} &
  \multicolumn{1}{r|}{33.33\%} &
  \multicolumn{1}{r|}{0\%} &
  \multicolumn{1}{r|}{12} \\ \hline
\multicolumn{6}{|c|}{\textbf{Security \& Privacy}} \\ \hline
\multicolumn{1}{|l|}{\begin{tabular}[c]{@{}l@{}}Security \& Privacy\\ (main cat.)\end{tabular}} &
  \multicolumn{1}{r|}{0\%} &
  \multicolumn{1}{r|}{100\%} &
  \multicolumn{1}{r|}{40.74\%} &
  \multicolumn{1}{r|}{0\%} &
  \multicolumn{1}{r|}{9} \\ \hline
\multicolumn{1}{|l|}{Privacy} &
  \multicolumn{1}{r|}{0\%} &
  \multicolumn{1}{r|}{100\%} &
  \multicolumn{1}{r|}{44.44\%} &
  \multicolumn{1}{r|}{33.33\%} &
  \multicolumn{1}{r|}{6} \\
\multicolumn{1}{|l|}{Security} &
  \multicolumn{1}{r|}{0\%} &
  \multicolumn{1}{r|}{100\%} &
  \multicolumn{1}{r|}{33.33\%} &
  \multicolumn{1}{r|}{0\%} &
  \multicolumn{1}{r|}{3} \\ \hline
\multicolumn{6}{|c|}{\textbf{User Interface}} \\ \hline
\multicolumn{1}{|l|}{\begin{tabular}[c]{@{}l@{}}User Interface \\ (main cat.)\end{tabular}} &
  \multicolumn{1}{r|}{0\%} &
  \multicolumn{1}{r|}{100\%} &
  \multicolumn{1}{r|}{38.83\%} &
  \multicolumn{1}{r|}{0\%} &
  \multicolumn{1}{r|}{94} \\ \hline
\multicolumn{1}{|l|}{\textbf{Overall main categories}} &
  \multicolumn{1}{r|}{0\%} &
  \multicolumn{1}{r|}{100\%} &
  \multicolumn{1}{r|}{51.86\%} &
  \multicolumn{1}{r|}{50\%} &
  \multicolumn{1}{r|}{188} \\ \hline
\multicolumn{1}{|l|}{\textbf{Overall subcategories}} &
  \multicolumn{1}{r|}{0\%} &
  \multicolumn{1}{r|}{100\%} &
  \multicolumn{1}{r|}{43.44\%} &
  \multicolumn{1}{r|}{50\%} &
  \multicolumn{1}{r|}{188} \\ \hline
\end{tabular}
\caption{Descriptive matching rates per category between the 188 survey participants and the requirements engineer, based on the version with delayed taxonomy introduction, where $n$ indicates the number of participants considered.}
\label{table:agreement_umfrage}
\end{table*}

Table~\ref{table:agreement_umfrage} presents the descriptive matching rates between the survey participants and the requirements engineer. Since Cohen’s $\kappa$ could not be computed meaningfully for most respondents, these values should be interpreted only as descriptive indicators of category-level consistency.

Overall, the matching rates suggest substantial heterogeneity in how participants applied the taxonomy in the survey. The average matching rate was 51.86\% for main categories and 43.44\% for subcategories. Several subcategories, such as \textit{Algorithm} (12\%), \textit{Operation} (11.84\%), and \textit{Introduction} (15.38\%), showed particularly low average matching rates, indicating that these distinctions were difficult to apply consistently in the survey setting.

By contrast, broader or more concrete categories such as \textit{System behavior} (47.99\%), \textit{Feature missing} (45.41\%), and \textit{User Interface} (38.83\%) reached comparatively higher average matching rates. Overall, these findings suggest that while the taxonomy can be applied in an online survey setting, the absence of interactive clarification likely contributed to lower and more heterogeneous consistency, especially for narrower or more abstract subcategories.

\subsubsection{Exploratory Analysis of Role and Usage Frequency}
\label{sec:exploratory}

To explore the role of domain familiarity, we linked the 188 survey respondents' existing participant--analyst categorization pairs to their self-reported HR/management status and software usage frequency using the response IDs. The analysis uses 466 paired categorizations and yields overall mean matching rates of 51.86\% for main categories and 43.44\% for subcategories. These pairs are the basis of the survey agreement analysis; they are distinct from the 471 needs counted in the elicitation analysis. For each participant and category level, the matching rate is the number of identical assignments divided by the number of paired assignments. Group means weight participants equally, irrespective of how many needs they categorized. These are descriptive, non-chance-corrected rates.

\begin{table*}[!t]
\centering
\small
\begin{tabular}{lrrrr}
\toprule
\textbf{Group} & \textbf{Participants} & \textbf{Pairs} & \textbf{Main (\%)} & \textbf{Subcat. (\%)} \\
\midrule
\multicolumn{5}{l}{\textit{Self-reported role group}} \\
Management & 18 & 49 & 50.86 & 48.40 \\
HR & 5 & 18 & 36.67 & 36.67 \\
Other & 165 & 399 & 52.43 & 43.10 \\
\midrule
\multicolumn{5}{l}{\textit{Software usage frequency}} \\
Daily & 20 & 68 & 56.18 & 48.15 \\
Weekly & 50 & 114 & 48.60 & 34.30 \\
Monthly & 112 & 270 & 53.41 & 47.09 \\
Yearly & 6 & 14 & 35.71 & 35.71 \\
\bottomrule
\end{tabular}
\caption{Exploratory mean participant--analyst matching rates by role group and software usage frequency. Each participant has equal weight.}
\label{tab:exploratory}
\end{table*}

The rates in Table~\ref{tab:exploratory} do not show a monotonic association between more frequent use and higher agreement. The HR group had lower mean rates than the other role groups, but contained only five participants. These unadjusted comparisons do not establish an association or causal effect of domain knowledge. Role group and usage frequency are limited proxies, not direct measures of domain knowledge, and the number and types of categorized needs can differ between groups. The exploratory results therefore leave the relationship between measured domain knowledge and categorization reliability open.

\subsubsection{Summary and Comparison Across Methods}

The focus groups showed lower and more variable overall chance-corrected agreement than interviews. Overall agreement was descriptively higher in the delayed focus group, but only one group was observed per procedure.

In the interviews, overall mean participant--analyst agreement was higher with delayed introduction. The main-category medians differed only slightly, from $\kappa=0.45$ (direct) to $0.47$ (delayed), based on nine participants per procedure. Category-specific patterns varied, including lower Security \& Privacy agreement under delayed introduction.

For the survey, only descriptive matching rates are reported. They are not directly comparable with the chance-corrected focus-group and interview results, and the survey does not provide an independent timing comparison. The exploratory role and usage-frequency summaries do not show a clear, consistent pattern.

Taken together, the qualitative-session results suggest that delayed introduction may support agreement in some settings. They do not establish a consistent benefit across categories, methods, or populations, or isolate taxonomy timing from other procedural differences.

\section{Discussion}
\label{sec:discussion}

In the following, we answer the research questions, present threats to validity, and interpret the results.

\subsection{Answers to the Research Questions}
\label{sec:beantworten-der-forschungsfragen}

\textbf{RQ1: Which of the elicitation methods (focus groups, interviews, or online surveys) is the most efficient for collecting explainability requirements?}  
Interviews were the most efficient elicitation method with respect to time- and effort-normalized distinct needs, achieving the highest values for distinct needs per participant per average time and per personnel effort, while surveys followed closely on some metrics. Focus groups were the least efficient across these normalized measures. However, when considering absolute numbers rather than normalized efficiency measures, surveys collected the highest total number of explanation needs.

\textbf{RQ2: Which of the elicitation methods (focus groups, interviews, or online surveys) is the most effective for collecting explainability requirements?}  
The answer depends on how effectiveness is operationalized. Surveys collected the highest total number of explanation needs, but also showed the highest redundancy. Interviews achieved the highest number of distinct needs per participant, making them the most effective method in terms of eliciting diverse explanation needs at the participant level.

\textbf{RQ3: How do the \textit{results} from the focus groups, interviews, and online survey \textit{differ}?}  
The distribution of distinct explanation needs varied across methods. Interviews and focus groups had substantial domain-related shares, whereas surveys provided the largest absolute pool across categories, with more repetition. Business-related needs occurred exclusively in the survey: six in the open phase and nine in the cumulative delayed procedure, with none in either focus group or interview procedure. Security \& Privacy needs were rare: the delayed survey had four distinct needs, while the delayed focus group had two and the delayed interviews three. The corresponding proportion was higher in the focus group (7\%) than in the survey (1\%).

\textbf{RQ4: How do the collected explanation needs differ depending on when an explainability need taxonomy is applied?}  
Delayed qualitative sessions had higher distinct-need counts per participant than direct sessions. The interview counts were 133 versus 105 distinct needs, approximately 27\% more with delayed introduction. This independent comparison is based on nine interviews per procedure and one focus group per procedure. It is suggestive rather than evidence of a consistent timing benefit. Without is the initial open phase of delayed sessions, so its lower cumulative count is not an independent control. The survey provides only this within-procedure phase comparison. The efficiency metrics also show that adding the taxonomy-supported phase required additional time.

\textbf{RQ5: To what extent do users’ categorizations of explanation needs differ from those made by the requirements analyst?}  
Users' categorizations showed partial alignment with the requirements analyst. Interviews had the highest overall chance-corrected agreement. Overall means were descriptively higher with delayed introduction, but the interview main-category medians differed only slightly (0.45 versus 0.47), and category-specific results did not uniformly improve. Focus-group comparisons are based on one group per procedure. Survey matching rates are descriptive and provide no direct-versus-delayed comparison. Thus, the evidence for better alignment with delayed introduction is suggestive.

\textbf{RQ6: To what extent do users' categorizations of explanation needs differ among themselves?}  
Overall inter-user agreement was higher in the delayed focus group than in the direct focus group, at both category levels. Inter-user agreement could be assessed only for focus groups, because interview and survey participants categorized their own needs individually. With one focus group per procedure, this descriptive difference cannot establish a general effect of delayed introduction or collective reflection.

\subsection{Interpretation}
\label{sec:interpretation}

The results of our study provide several insights into the efficiency and effectiveness of different elicitation methods for explainability requirements. Interviews emerged as the most efficient method, achieving the highest values for distinct needs per participant per average time, while focus groups were the least efficient. Surveys collected the highest total number of explanation needs, making them the most productive in absolute volume, whereas interviews produced the highest number of distinct needs per participant. This aligns with prior research~\cite{anwar2012practical, pacheco2018requirements}, which has shown that interviews and surveys can yield large amounts of data, while workshops and focus groups offer more structured, interactive discussions. It also aligns with earlier empirical work showing that the internal structuring of elicitation matters: structured interviewing~\cite{agarwal1990interviewing}, semantically guided questioning~\cite{marakas1998requirements}, and theory-driven prompting~\cite{browne01elicitation} have all been shown to improve elicitation outcomes in related contexts. In addition to efficiency and effectiveness, our interrater analyses reveal how consistently users and the requirements engineer applied the taxonomy’s categories and provide insights into its practical interpretability, clarity, and conceptual robustness. Although the number of elicited and distinct explanation needs provides a useful indicator of breadth and diversity, it does not capture all dimensions of elicitation effectiveness. In particular, our analysis does not assess how deeply individual needs were articulated, how actionable they were for requirements engineering, or how relevant they were for subsequent implementation decisions. Therefore, our findings on effectiveness should be interpreted primarily as reflecting the quantity and diversity of elicited explanation needs rather than the overall quality of the elicited requirements.

Moreover, the elicited explanation needs represent participants’ articulated perceptions in the study setting and were not independently validated against actual system use, implementation feasibility, or later stakeholder prioritization. The findings should therefore be interpreted as evidence about elicitation performance rather than as a validated requirements baseline for development.

Beyond efficiency and effectiveness, our findings reveal that different elicitation methods tend to capture distinct types of explanation needs. Interviews elicited a high proportion of \textit{Domain} needs, while surveys identified more \textit{System behavior} needs. Focus groups, despite yielding fewer overall needs, contributed a mix of categories, though not with particular dominance in any single one. The low overlap between methods further supports that they elicit different perspectives on explainability requirements, emphasizing the necessity of a mixed-methods approach to achieve comprehensive coverage.

The observed methods differed in distinct-need yield per participant and in total volume. Interviews yielded more distinct needs per participant, whereas the survey enabled broader participation and a larger overall pool of needs, alongside higher redundancy. These counts do not establish a trade-off in response detail or generalizability, which we did not directly measure. The results come from one organizational setting.

Our conclusions depend on the response variable considered. This context sensitivity is consistent with prior work on elicitation technique selection. Rather than assuming that one method is universally superior, selection-oriented frameworks emphasize that method suitability depends on the type of knowledge sought, the project setting, and the interactional constraints of the elicitation situation~\cite{maiden1996acquisition,hickey2003elicitation,hickey2003elicitationselection}. Our findings support this view: interviews were strongest on normalized efficiency measures and on diversity per participant, whereas surveys were strongest in terms of total volume, indicating that different elicitation goals justify different method choices. Likewise, delayed qualitative sessions had higher distinct-need counts per participant than direct sessions, but the small independent samples make this a suggestive pattern. Counts from successive phases of the same sessions also reflect the extra collection time. The interpretation of a method as “better” therefore depends on whether breadth, diversity, or efficiency is prioritized.

\subsubsection{The Role of Taxonomy Usage} 
The observed qualitative-session counts are compatible with a potential benefit of collecting needs openly before taxonomy-based prompting and categorization. However, the independent comparison is limited to nine direct versus nine delayed interviews and one focus group per procedure. Differences in participant composition and procedure can also contribute. The without-to-delayed increase is cumulative by design and includes extra elicitation time and prompts. It does not isolate the effect of taxonomy timing, and the survey cannot establish a direct-versus-delayed effect.

Overall agreement means were descriptively higher with delayed introduction in the qualitative sessions, but the difference in interview main-category medians was small and category-level results were not uniformly higher. These findings are suggestive and require replication before recommending delayed introduction as a generally superior procedure.

The taxonomy categories also functioned as prompts directing attention to different aspects of the software. This is compatible with previous work on prompting and semantically structured questioning~\cite{browne01elicitation,marakas1998requirements}. Our design does not compare the taxonomy with equally prepared alternative prompts or context-free questions, so it cannot separate the contribution of the taxonomy's specific structure from prompting more generally. The novelty lies in examining taxonomy timing and categorization reliability in explainability elicitation, rather than in the general idea of open elicitation followed by structuring.

\subsubsection{Reliability and Practical Applicability of the Taxonomy}
Assessing interrater agreement between participants and the requirements engineer, as well as among participants themselves, provides valuable insights into the taxonomy’s interpretability and its practical applicability in real-world elicitation settings. The first comparison shows to what extent lay users’ categorizations align with those of the requirements engineer, thereby providing an indication of the taxonomy’s practical interpretability and the degree to which its categories can be applied without expert support. The second comparison, among participants, reflects the consistency of users’ interpretations and the taxonomy’s potential for shared understanding in collaborative elicitation contexts, such as workshops or feedback sessions.

For the survey, however, only descriptive matching rates could be analyzed, since the small number of coded instances per participant did not allow meaningful $\kappa$ calculations. Therefore, the survey results provide only indicative evidence and are not directly comparable to the chance-corrected agreement measures from the focus groups and interviews.

The moderate $\kappa$ values observed for several categories do not invalidate the taxonomy as a structuring aid, but they do indicate that taxonomy-based findings should be interpreted with caution, especially at the subcategory level. Accordingly, the results of RQ3 and RQ4 are more robust as broad patterns of category distribution than as precise statements about fine-grained category boundaries.

Delayed qualitative sessions showed higher overall agreement means, but the interview main-category medians differed only slightly and category-specific patterns varied. With one focus group and nine interviews per procedure, these results suggest a possible benefit rather than establish improved understanding. Even under delayed introduction, several categories, including \textit{Operation} and \textit{Algorithm}, remained difficult to distinguish. Additional facilitation or examples may therefore be useful when applying the taxonomy.

One hypothesis is that semantically narrower and more salient categories such as \textit{Security \& Privacy} may be easier to interpret. The high focus-group agreement does not establish this explanation: the category-relevant item sets contained only four items with direct introduction and two with delayed introduction for Fleiss' $\kappa$ (Table~\ref{tab:fokusg_zwischen_rater}), and two items per procedure for majority-vote--analyst agreement (Table~\ref{tab:majority_voting_fokusg}). The participant-level $n$ values in Table~\ref{table:cohen_kappa_rater_mir_fokusg} count raters, not additional independent items. Other results do not uniformly support the hypothesis: mean interview $\kappa$ for Security \& Privacy was 1.00 with direct introduction but 0.40 with delayed introduction (median 0.30), and the mean survey matching rate was 40.74\%. We did not measure semantic salience directly. Broader claims that these categories are intrinsically easier to apply therefore require further evidence.

Domain familiarity may influence both articulation and categorization. The exploratory survey analysis (Section~\ref{sec:exploratory}) addresses self-reported role group and software usage frequency, but shows no clear pattern supporting a general domain-familiarity explanation. These variables are limited proxies, and subgroup sizes are imbalanced. Direct measurement of domain knowledge and larger, controlled comparisons remain necessary.

From a research perspective, these results highlight that user-facing taxonomies require both conceptual robustness and communicative clarity to be reliably applied by non-experts. In requirements engineering practice, this means that taxonomies should not be used as rigid classification schemes but as adaptive tools that support discussion and refinement. Hence, interrater analyses serve not only as a reliability check but also as an empirical validation of a taxonomy’s practical usability.

\subsubsection{Recommendations for Companies}  
Based on these findings, we propose the following recommendations for companies seeking to elicit explainability requirements:
\begin{enumerate}
    \item Use interviews for efficiency and surveys for scalability. If time and resources are limited, interviews provide the best balance between depth and efficiency. If broader participation and higher total volume are priorities, surveys are an option to consider, while allowing for the redundancy observed in this case study.
    \item Consider a two-phase elicitation approach. First, collect explanation needs openly without imposing a predefined taxonomy, then introduce a structured taxonomy to refine and categorize responses. The observed counts make this a procedure worth evaluating locally, but do not demonstrate that it maximizes creativity or guarantees completeness.  
    \item Combine multiple elicitation methods. Prior studies~\cite{pacheco2018requirements, alflen2020model} suggest that combining qualitative and quantitative methods leads to better requirements coverage. Our findings reinforce this by demonstrating that surveys, interviews, and focus groups all have unique strengths.
    \item Ensure active moderation in focus groups. Since group discussions do not inherently prevent redundant responses, facilitators should encourage participants to build on previous answers rather than repeat them.
    \item Consider brief examples or guidance when using taxonomies with end users. Some categories (e.g., \textit{Operation}, \textit{Algorithm}) were interpreted inconsistently in our study. Examples or short explanations are therefore a candidate support measure to evaluate. We did not test whether they improve understanding or categorization agreement.
\end{enumerate} 

\subsubsection{Contributions} 
Our study builds on a broader body of prior work regarding elicitation technique comparison~\cite{agarwal1990interviewing,burton1990elicitation,browne01elicitation,marakas1998requirements,anwar2012practical,alflen2020model} and framework-oriented method selection~\cite{maiden1996acquisition,hickey2003elicitation,hickey2003elicitationselection}. Against this background, our primary contribution is not to introduce elicitation comparison as such, but to extend it to the domain of explainability requirements and to combine it with an empirical analysis of taxonomy timing and categorization reliability. 

The retained RQ1--RQ4 analyses describe how focus groups, interviews, and surveys differ in explanation-need yields and category coverage. The journal extension adds the RQ5--RQ6 reliability analyses, the GQM mapping, and the exploratory survey analysis, as summarized in the Introduction. Higher delayed-versus-direct counts and overall agreement means in the qualitative sessions suggest a procedure worth further evaluation, but the small independent samples do not establish delayed introduction as generally preferable.

Furthermore, our interrater analyses provide empirical evidence on how consistently users apply an explainability taxonomy compared to a professional analyst, particularly in the focus groups and interviews where chance-corrected agreement could be assessed. This adds a reliability perspective to the study of explainability requirements and offers concrete evidence on the taxonomy’s interpretability in industrial practice.

Beyond extending the comparison of elicitation methods, RQ5 and RQ6 add a validation perspective by examining whether the taxonomy can be applied consistently by non-experts in practice. This is important because the usefulness of taxonomy-based elicitation depends not only on whether a taxonomy structures responses, but also on whether its categories can be understood and applied with sufficient reliability.

Overall, our findings suggest that there is no universally superior elicitation method; rather, the most suitable method depends on the goals of the elicitation process. Interviews performed best when efficiency and diversity per participant were prioritized, whereas surveys were strongest when broad coverage and high overall volume were desired. If sufficient resources are available, combining interviews and surveys appears particularly promising for balancing depth and breadth in explainability requirements elicitation. The observed timing patterns suggest evaluating an initial open elicitation phase followed by taxonomy-based prompting, but do not establish this ordering as generally preferable.

\subsection{Threats to Validity}
\label{sec:validiteat}

The following section applies the "Threats to Validity" as described by Wohlin~\cite{wohlin2024experimentation} to the content of this work. These threats are categorized into \textit{construct}, \textit{internal}, \textit{conclusion}, and \textit{external} validity.

\subsubsection{Construct Validity}
One potential threat is the reliance on the number of distinct explanation needs as a primary indicator of effectiveness. While this measure reduces inflation through redundant responses, it emphasizes breadth over other potentially important quality aspects of elicited requirements. In particular, it does not capture differences in the depth, actionability, or practical relevance of individual explanation needs across elicitation methods. As a result, methods that yield more distinct needs should not automatically be interpreted as producing higher-quality requirements in a broader sense.

Another construct validity threat is that elicited statements were treated as reported explanation needs without additional validation beyond the elicitation setting. We did not systematically triangulate these statements with observed system usage, follow-up stakeholder validation, or feasibility and implementation relevance assessments. Consequently, our results should be interpreted as reflecting perceived and articulated explanation needs rather than fully validated or prioritized requirements.

The categorization of needs was performed by a single requirements engineer, who consulted a second expert in cases of uncertainty. However, interrater agreement for this coding step was not explicitly measured, which could impact reproducibility. The classification of unique needs also carries the risk of misclassification, potentially affecting the accuracy of the results.

The without and delayed observations are not independent: without is the initial open phase of the same delayed sessions and the delayed counts are cumulative. Their difference includes additional collection time, repeated reflection, and taxonomy-based prompts. It cannot isolate a taxonomy-timing effect. The only independent timing comparison is direct versus delayed, with nine interviews and one focus group per procedure; participant and group differences can influence those comparisons.

A potential researcher-allegiance threat arises from familiarity with the taxonomy and expectations about its usefulness. We mitigated this risk by treating the taxonomy as the subject of empirical evaluation rather than as ground truth, by separating participant-side categorization from analyst-side coding, by preventing facilitators from suggesting categories for specific needs, and by explicitly reporting disagreement and only moderate reliability where observed.

The inclusion of interrater agreement analyses between participants and the requirements engineer mitigates the threat of uncontrolled subjectivity by empirically assessing the consistency of taxonomy application. However, as these reliability measures were based on a relatively small number of raters per method, they should be interpreted cautiously. Differences in the raters' familiarity with the taxonomy or with requirements engineering concepts may also have influenced observed agreement levels.

\subsubsection{Internal Validity}
A key limitation is the difference in data collection conditions: focus groups were conducted in person, while interviews and surveys took place online. This discrepancy may have influenced engagement, discussion flow, and facilitator interaction. Additionally, the two focus groups differed in composition—one consisted of participants who knew each other well, while the other was composed of individuals with less prior interaction, potentially affecting group dynamics.

Another threat concerns facilitation bias: the specific role and behavior of facilitators in interviews and focus groups were not systematically documented or controlled, which may have influenced the responses and depth of elicited needs.

The survey exhibited a high dropout rate, particularly after the software usage questions and the introduction to explainability. This may indicate that some participants perceived the survey as more time-consuming or demanding than expected, leading to a degree of self-selection bias. Responses may therefore predominantly reflect the views of more motivated participants. In addition, since the survey was conducted remotely, we cannot determine whether participants remained actively engaged throughout the entire session or if they left the survey open while attending to other tasks. While this affects internal validity, such behavior is common in real-world online surveys, making it less of a threat to ecological validity.

Variations in session duration could have influenced participant attention, particularly in longer sessions where cognitive fatigue may have played a role. Full session durations differed between methods, and adjusted elapsed time removes different recorded activities according to the procedure. The efficiency results therefore concern the explicitly defined time windows rather than the total cost of an elicitation project.

As reliability was assessed separately for each elicitation method, potential method-specific effects (e.g., different levels of guidance or participant interaction) may have influenced agreement levels, limiting direct comparability.

\subsubsection{Conclusion Validity}
The participant distribution across methods was imbalanced, with 188 survey respondents compared to 18 interview participants and 12 in focus groups, which affects the direct comparability of methods due to differences in statistical power. However, to ensure a fair evaluation of efficiency and effectiveness, the metrics were normalized (e.g., per participant or per unit time), allowing for a more balanced comparison across elicitation methods.

No statistical tests were conducted to assess the significance of differences observed between elicitation methods. As a result, reported differences should be interpreted as descriptive rather than statistically confirmed.

While taxonomy usage was controlled in a structured manner, participants’ prior knowledge of explainability concepts was not explicitly measured. Differences in familiarity could have influenced how well participants articulated their needs. 

The interrater agreement analyses provide valuable descriptive insights, but were not subjected to statistical significance testing. Therefore, differences in agreement levels between methods or taxonomy introduction conditions should be interpreted as indicative rather than conclusive. Moreover, because Cohen’s~$\kappa$ and the descriptive matching rates reported for the survey are sensitive to sample size and category frequency, the reliability results may be less stable for rarely occurring explanation need subcategories.

In addition, the survey-based consistency results rely on descriptive matching rates rather than chance-corrected agreement measures, which limits direct comparability with the focus-group and interview results.

Because agreement was only moderate for several categories, taxonomy-based comparisons should be interpreted as indicative rather than exact, particularly for narrower subcategories that proved difficult to distinguish consistently.

\subsubsection{External Validity}
The study was conducted within a single German company using personnel management software. The findings may not fully generalize to other domains, such as security-critical or AI-driven applications, where explanation needs could differ. Moreover, as the study focused on human resources software, the specific domain context may have biased the types of explanation needs collected. The influence of domain characteristics was acknowledged as a potential factor but not analyzed in depth. Furthermore, all participants were employees of the same company, limiting the diversity of perspectives. Explanation needs specific to digital games~\cite{droste2026immersive}, further motivate replication beyond personnel management software.

Only three elicitation methods—focus groups, interviews, and surveys—were examined. Alternative approaches, such as ethnographic studies, participatory design, or observational techniques, were not included. Additionally, the high survey dropout rate suggests that online elicitation methods require careful design to maintain engagement, particularly for complex topics like explainability.

The role of taxonomies in elicitation was explored, but their impact beyond this stage remains unclear. Further research is needed to determine whether taxonomies support prioritization, validation, and implementation of explainability requirements in software development.

The interrater analyses provide initial insights into how consistently users in an industrial context interpret a research-based taxonomy. However, as all participants were employees of the same organization and domain, their shared professional background may have led to more homogeneous interpretations than would be expected in more diverse or cross-domain samples. Future studies should replicate this approach in different domains and with participants of varying technical and requirements expertise to assess the generalizability of these reliability results.

\subsection{Future Work}
\label{sec:future-work}

Our study provides valuable insights into the efficiency and effectiveness of different elicitation methods for explainability requirements. However, several avenues for future research remain open.

To confirm the generalizability of our results, similar studies should be conducted in different software domains (e.g., safety-critical systems, AI-driven applications) and across companies in different countries. This would help determine whether cultural or industry-specific factors influence the optimal choice of elicitation methods. Additionally, further research could explore automated or semi-automated approaches to support the elicitation process, such as AI-driven questionnaires or natural language processing techniques to refine and categorize explanation needs dynamically.

While our study focused on focus groups, interviews, and surveys, future research could investigate additional elicitation methods such as workshops, observations, user diaries, ethnographic studies, or participatory design approaches. These methods might offer alternative advantages in different organizational settings, especially when explanation needs are complex and context-dependent. Furthermore, extended studies could examine how group size, facilitator involvement, or interaction styles influence the effectiveness of these elicitation methods.

Another promising direction is to broaden the scope beyond explainability requirements and apply a similar methodology to other NFRs, such as usability, security, or transparency. Investigating whether elicitation methods yield different patterns for various NFRs could help refine best practices for software requirements engineering in general.

Additionally, the role of taxonomy usage in elicitation could be further explored. The suggestive delayed-versus-direct patterns warrant replication with larger independent samples and balanced procedures. Clarifying ambiguous categories or extending the taxonomy where necessary may also be useful. Future work could also investigate whether taxonomies not only aid in collecting requirements but also support requirements engineers and developers in structuring, prioritizing, and implementing explanations more effectively. Furthermore, using different taxonomies tailored to specific domains or software types could provide insights into their adaptability across various projects.

The present exploratory analysis used self-reported HR/management status and software usage frequency as limited proxies for domain familiarity. Future research should directly measure domain knowledge and account for differences in the number and type of needs classified. Larger subgroups would help assess whether familiarity is associated with more consistent categorizations or with more specific, detailed, or actionable needs.

Future research should also further explore the reliability and interpretability of taxonomy-based requirements elicitation. While our study provides initial evidence on how consistently participants and the requirements engineer applied the taxonomy, the results were based on a limited number of raters and may vary across diverse domains or user groups and, in the survey setting, reliability could only be approximated descriptively rather than assessed using chance-corrected agreement measures. Subsequent studies could therefore replicate the interrater analyses with larger and more diverse samples to assess the robustness of the findings and to identify factors influencing agreement, such as user expertise or familiarity with the taxonomy. Categories that showed low agreement, such as \textit{Operation} or \textit{Algorithm}, could be candidates for refinement, clarification, or restructuring to enhance conceptual clarity. Methodological extensions—such as applying additional reliability metrics (e.g., Krippendorff’s~$\alpha$) or combining quantitative reliability measures with qualitative explanations of disagreement—could provide a deeper understanding of how users interpret taxonomy categories. Longitudinal studies could also investigate whether repeated exposure to the taxonomy over time leads to improved consistency in categorization and a shared conceptual understanding among stakeholders.

Finally, our findings suggest that taxonomy usage impacts the diversity of collected needs, but the long-term impact of taxonomy usage in software development remains unclear. Future work could explore how taxonomies influence requirement validation, prioritization, and integration into agile development workflows. Investigating how teams adopt taxonomies beyond the elicitation phase—such as in design, implementation, and evaluation—could provide further guidance on their overall value in software engineering.

\section{Conclusion}
\label{sec:conclusion}
This study investigated the efficiency and effectiveness of different elicitation methods for collecting explainability requirements. We conducted a case study at a large German IT consulting firm, comparing focus groups, interviews, and surveys. In this context, we examined the impact of using a taxonomy for categorizing explanation needs, evaluating whether introducing it (1) at the beginning, or (2) after an initial elicitation phase influenced the number and distribution of collected requirements, noting that “no taxonomy usage” occurred only during the initial open-ended phase of the delayed condition.

Our results showed that interviews were the most efficient method, yielding the highest number of distinct needs per participant per time spent. Surveys proved to be the most effective in terms of total volume of elicited explanation needs, but also had the highest redundancy, with many needs being stated multiple times. Focus groups, while generating rich discussions, contributed fewer needs relative to the effort invested.  
These findings indicate that there is no universally superior elicitation method; instead, the choice depends on the objective and on the response variable considered. Interviews were the most efficient in terms of distinct needs per participant per time and per personnel effort, whereas surveys were the most effective in terms of total volume. Delayed qualitative sessions yielded more distinct needs per participant than direct sessions, but the evidence is suggestive given the small independent samples. The survey only supports a cumulative phase comparison. Accordingly, organizations should select elicitation methods and taxonomy timing based on whether their primary goal is efficiency, breadth, or diversity of elicited needs.

Notably, different elicitation methods captured different types of explanation needs, with little overlap between them. A substantial number of needs were unique to a single method, and only a small fraction appeared across multiple methods. This suggests that combining methods may broaden coverage in this context.

Beyond efficiency and effectiveness, our interrater analyses provided additional insights into how consistently users and the requirements engineer applied the taxonomy. In the focus groups and interviews, chance-corrected agreement varied across categories and methods, while the survey provided only descriptive evidence of category-level consistency. Overall, the results indicate that some categories, such as \textit{Operation} and \textit{Algorithm}, may require clarification or more illustrative examples to support more consistent interpretations in practice. These findings highlight the importance of refining taxonomies not only conceptually but also empirically, based on how end users and professionals apply them.

Future work should explore how automated approaches could further support the elicitation process, particularly in integrating taxonomies more seamlessly into different elicitation methods and in improving the reliability of their application across stakeholders.

\backmatter

\section*{Supplementary Information}
The online version contains supplementary material available at \url{https://doi.org/10.1007/s00766-026-00482-9}.

\section*{Acknowledgments}
This work was funded by the Deutsche Forschungsgemeinschaft (DFG, German Research Foundation) under Grant No. 470146331, project softXplainer (2026--2028).

\section*{Author Contributions}
Writing the manuscript: all seven authors. Developing the study design: authors 1, 5, and 6. Planning and conducting the elicitation phases: authors 1 and 5. Analyzing the data from the elicitation: authors 1 and 5. Reviewing the manuscript: authors 2, 3, 4, 6, and 7.

\section*{Funding}
Open Access funding enabled and organized by \mbox{Projekt DEAL}.

\section*{Data Availability}
The anonymized coded data and study materials are available in the Zenodo replication package. The dataset includes coded and aggregated results from all elicitation methods (focus groups, interviews, and survey), the questionnaires, and the coding guidelines used for categorizing explanation needs according to the taxonomy by Droste et al.~\cite{droste2024taxonomy,droste2025operationaltaxonomy}. All excerpts and examples in this paper have been anonymized and paraphrased to ensure participant confidentiality. The study data and materials are available as described in Sect.~\ref{sec:dataavailability}.

\section*{Code availability}
The script for reproducing the efficiency metrics and exploratory survey summaries is included in the supplementary material described in Sect.~\ref{sec:dataavailability}.

\section*{Materials availability}
The materials produced for this work are available as described in Sect.~\ref{sec:dataavailability}.

\section*{Declarations}
\noindent\textbf{Conflict of interest} The authors declare no conflict of interest.

\input{main.bbl}

\end{document}

%% file: main.bbl

%% file: main.bbl
\begin{thebibliography}{68}
\ifx \bisbn   \undefined \def \bisbn  #1{ISBN #1}\fi
\ifx \binits  \undefined \def \binits#1{#1}\fi
\ifx \bauthor  \undefined \def \bauthor#1{#1}\fi
\ifx \batitle  \undefined \def \batitle#1{#1}\fi
\ifx \bjtitle  \undefined \def \bjtitle#1{#1}\fi
\ifx \bvolume  \undefined \def \bvolume#1{\textbf{#1}}\fi
\ifx \byear  \undefined \def \byear#1{#1}\fi
\ifx \bissue  \undefined \def \bissue#1{#1}\fi
\ifx \bfpage  \undefined \def \bfpage#1{#1}\fi
\ifx \blpage  \undefined \def \blpage #1{#1}\fi
\ifx \burl  \undefined \def \burl#1{\textsf{#1}}\fi
\ifx \doiurl  \undefined \def \doiurl#1{\url{https://doi.org/#1}}\fi
\ifx \betal  \undefined \def \betal{\textit{et al.}}\fi
\ifx \binstitute  \undefined \def \binstitute#1{#1}\fi
\ifx \binstitutionaled  \undefined \def \binstitutionaled#1{#1}\fi
\ifx \bctitle  \undefined \def \bctitle#1{#1}\fi
\ifx \beditor  \undefined \def \beditor#1{#1}\fi
\ifx \bpublisher  \undefined \def \bpublisher#1{#1}\fi
\ifx \bbtitle  \undefined \def \bbtitle#1{#1}\fi
\ifx \bedition  \undefined \def \bedition#1{#1}\fi
\ifx \bseriesno  \undefined \def \bseriesno#1{#1}\fi
\ifx \blocation  \undefined \def \blocation#1{#1}\fi
\ifx \bsertitle  \undefined \def \bsertitle#1{#1}\fi
\ifx \bsnm \undefined \def \bsnm#1{#1}\fi
\ifx \bsuffix \undefined \def \bsuffix#1{#1}\fi
\ifx \bparticle \undefined \def \bparticle#1{#1}\fi
\ifx \barticle \undefined \def \barticle#1{#1}\fi
\bibcommenthead
\ifx \bconfdate \undefined \def \bconfdate #1{#1}\fi
\ifx \botherref \undefined \def \botherref #1{#1}\fi
\ifx \url \undefined \def \url#1{\textsf{#1}}\fi
\ifx \bchapter \undefined \def \bchapter#1{#1}\fi
\ifx \bbook \undefined \def \bbook#1{#1}\fi
\ifx \bcomment \undefined \def \bcomment#1{#1}\fi
\ifx \oauthor \undefined \def \oauthor#1{#1}\fi
\ifx \citeauthoryear \undefined \def \citeauthoryear#1{#1}\fi
\ifx \endbibitem  \undefined \def \endbibitem {}\fi
\ifx \bconflocation  \undefined \def \bconflocation#1{#1}\fi
\ifx \arxivurl  \undefined \def \arxivurl#1{\textsf{#1}}\fi
\csname PreBibitemsHook\endcsname

\bibitem[\protect\citeauthoryear{K{\"o}hl
  et~al.}{2019}]{kohl2019explainability}
\begin{bchapter}
\bauthor{\bsnm{K{\"o}hl}, \binits{M.A.}},
\bauthor{\bsnm{Baum}, \binits{K.}},
\bauthor{\bsnm{Langer}, \binits{M.}},
\bauthor{\bsnm{Oster}, \binits{D.}},
\bauthor{\bsnm{Speith}, \binits{T.}},
\bauthor{\bsnm{Bohlender}, \binits{D.}}:
\bctitle{Explainability as a non-functional requirement}.
In: \bbtitle{2019 IEEE 27th International Requirements Engineering Conference
  (RE)},
pp. \bfpage{363}--\blpage{368}
(\byear{2019}).
\bcomment{IEEE}
\end{bchapter}
\endbibitem

\bibitem[\protect\citeauthoryear{Chazette and
  Schneider}{2020}]{chazette2020explainability}
\begin{botherref}
\oauthor{\bsnm{Chazette}, \binits{L.}},
\oauthor{\bsnm{Schneider}, \binits{K.}}:
Explainability as a non-functional requirement: challenges and recommendations.
REJ
\textbf{25}(4)
(2020)
\end{botherref}
\endbibitem

\bibitem[\protect\citeauthoryear{Chazette et~al.}{2021}]{chazette2021exploring}
\begin{bchapter}
\bauthor{\bsnm{Chazette}, \binits{L.}},
\bauthor{\bsnm{Brunotte}, \binits{W.}},
\bauthor{\bsnm{Speith}, \binits{T.}}:
\bctitle{Exploring explainability: A definition, a model, and a knowledge
  catalogue}.
In: \bbtitle{2021 IEEE 29th International Requirements Engineering Conference
  (RE)},
pp. \bfpage{197}--\blpage{208}
(\byear{2021}).
\doiurl{10.1109/RE51729.2021.00025}
\end{bchapter}
\endbibitem

\bibitem[\protect\citeauthoryear{Droste et~al.}{2024}]{droste2024taxonomy}
\begin{bchapter}
\bauthor{\bsnm{Droste}, \binits{J.}},
\bauthor{\bsnm{Deters}, \binits{H.}},
\bauthor{\bsnm{Obaidi}, \binits{M.}},
\bauthor{\bsnm{Schneider}, \binits{K.}}:
\bctitle{Explanations in everyday software systems: Towards a taxonomy for
  explainability needs}.
In: \bbtitle{2024 IEEE 32nd International Requirements Engineering Conference
  (RE)},
pp. \bfpage{55}--\blpage{66}
(\byear{2024}).
\doiurl{10.1109/RE59067.2024.00016}
\end{bchapter}
\endbibitem

\bibitem[\protect\citeauthoryear{Droste
  et~al.}{2025}]{droste2025operationaltaxonomy}
\begin{barticle}
\bauthor{\bsnm{Droste}, \binits{J.}},
\bauthor{\bsnm{Deters}, \binits{H.}},
\bauthor{\bsnm{Obaidi}, \binits{M.}},
\bauthor{\bsnm{Klünder}, \binits{J.}},
\bauthor{\bsnm{Schneider}, \binits{K.}}:
\batitle{Framing what can be explained -- an operational taxonomy for
  explainability needs}.
\bjtitle{Requirements Engineering}
(\byear{2025})
\doiurl{10.1007/s00766-025-00440-x}
\end{barticle}
\endbibitem

\bibitem[\protect\citeauthoryear{Brunotte et~al.}{2023a}]{brunotte2023context}
\begin{bchapter}
\bauthor{\bsnm{Brunotte}, \binits{W.}},
\bauthor{\bsnm{Droste}, \binits{J.}},
\bauthor{\bsnm{Schneider}, \binits{K.}}:
\bctitle{Context, content, consent-how to design user-centered privacy
  explanations (s).}
In: \bbtitle{SEKE},
pp. \bfpage{86}--\blpage{89}
(\byear{2023})
\end{bchapter}
\endbibitem

\bibitem[\protect\citeauthoryear{Brunotte et~al.}{2023b}]{brunotte2023privacy}
\begin{botherref}
\oauthor{\bsnm{Brunotte}, \binits{W.}},
\oauthor{\bsnm{Specht}, \binits{A.}},
\oauthor{\bsnm{Chazette}, \binits{L.}},
\oauthor{\bsnm{Schneider}, \binits{K.}}:
Privacy explanations--a means to end-user trust.
JSS
\textbf{195}
(2023)
\end{botherref}
\endbibitem

\bibitem[\protect\citeauthoryear{Vigano and
  Magazzeni}{2020}]{vigano2020explainable}
\begin{bchapter}
\bauthor{\bsnm{Vigano}, \binits{L.}},
\bauthor{\bsnm{Magazzeni}, \binits{D.}}:
\bctitle{Explainable security}.
In: \bbtitle{2020 IEEE European Symposium on Security and Privacy Workshops
  (EuroS\&PW)},
pp. \bfpage{293}--\blpage{300}
(\byear{2020}).
\bcomment{IEEE}
\end{bchapter}
\endbibitem

\bibitem[\protect\citeauthoryear{Deters
  et~al.}{2024}]{deters2024UXandExplainability}
\begin{bchapter}
\bauthor{\bsnm{Deters}, \binits{H.}},
\bauthor{\bsnm{Droste}, \binits{J.}},
\bauthor{\bsnm{Hess}, \binits{A.}},
\bauthor{\bsnm{Kl\"{o}s}, \binits{V.}},
\bauthor{\bsnm{Schneider}, \binits{K.}},
\bauthor{\bsnm{Speith}, \binits{T.}},
\bauthor{\bsnm{Vogelsang}, \binits{A.}}:
\bctitle{The x factor: On the relationship between user experience and
  explainability}.
In: \bbtitle{Proceedings of the 13th Nordic Conference on Human-Computer
  Interaction}.
\bsertitle{NordiCHI '24}.
\bpublisher{ACM},
\blocation{New York, NY, USA}
(\byear{2024}).
\doiurl{10.1145/3679318.3685352}
\end{bchapter}
\endbibitem

\bibitem[\protect\citeauthoryear{Obaidi
  et~al.}{2025}]{obaidi2025explanationneeds}
\begin{bchapter}
\bauthor{\bsnm{Obaidi}, \binits{M.}},
\bauthor{\bsnm{Deters}, \binits{H.}},
\bauthor{\bsnm{Droste}, \binits{J.}},
\bauthor{\bsnm{Herrmann}, \binits{M.}},
\bauthor{\bsnm{Schneider}, \binits{K.}},
\bauthor{\bsnm{Voß}, \binits{N.}},
\bauthor{\bsnm{Fischbach}, \binits{J.}}:
\bctitle{Automating explanation need management in app reviews: A case study
  from the navigation app industry}.
In: \bbtitle{2025 IEEE/ACM 47th International Conference on Software
  Engineering: Software Engineering in Practice (ICSE-SEIP)},
pp. \bfpage{653}--\blpage{663}
(\byear{2025}).
\doiurl{10.1109/ICSE-SEIP66354.2025.00063}
\end{bchapter}
\endbibitem

\bibitem[\protect\citeauthoryear{Adadi and Berrada}{2018}]{adadi2018peeking}
\begin{barticle}
\bauthor{\bsnm{Adadi}, \binits{A.}},
\bauthor{\bsnm{Berrada}, \binits{M.}}:
\batitle{Peeking inside the black-box: a survey on explainable artificial
  intelligence (xai)}.
\bjtitle{IEEE access}
\bvolume{6},
\bfpage{52138}--\blpage{52160}
(\byear{2018})
\end{barticle}
\endbibitem

\bibitem[\protect\citeauthoryear{Chazette et~al.}{2022}]{chazette2022can}
\begin{bchapter}
\bauthor{\bsnm{Chazette}, \binits{L.}},
\bauthor{\bsnm{Kl{\"u}nder}, \binits{J.}},
\bauthor{\bsnm{Balci}, \binits{M.}},
\bauthor{\bsnm{Schneider}, \binits{K.}}:
\bctitle{How can we develop explainable systems? insights from a literature
  review and an interview study}.
In: \bbtitle{Proceedings of the International Conference on Software and System
  Processes and International Conference on Global Software Engineering},
pp. \bfpage{1}--\blpage{12}
(\byear{2022})
\end{bchapter}
\endbibitem

\bibitem[\protect\citeauthoryear{Maiden and Rugg}{1996}]{maiden1996acquisition}
\begin{barticle}
\bauthor{\bsnm{Maiden}, \binits{N.A.M.}},
\bauthor{\bsnm{Rugg}, \binits{G.}}:
\batitle{Acre: selecting methods for requirements acquisition}.
\bjtitle{Software Engineering Journal}
\bvolume{11},
\bfpage{183}--\blpage{192}
(\byear{1996})
\doiurl{10.1049/sej.1996.0024}
\end{barticle}
\endbibitem

\bibitem[\protect\citeauthoryear{Hickey and
  Davis}{2003a}]{hickey2003elicitation}
\begin{bchapter}
\bauthor{\bsnm{Hickey}, \binits{A.M.}},
\bauthor{\bsnm{Davis}, \binits{A.M.}}:
\bctitle{Elicitation technique selection: how do experts do it?}
In: \bbtitle{Proceedings. 11th IEEE International Requirements Engineering
  Conference, 2003.},
pp. \bfpage{169}--\blpage{178}
(\byear{2003}).
\doiurl{10.1109/ICRE.2003.1232748}
\end{bchapter}
\endbibitem

\bibitem[\protect\citeauthoryear{Hickey and
  Davis}{2003b}]{hickey2003elicitationselection}
\begin{bchapter}
\bauthor{\bsnm{Hickey}, \binits{A.M.}},
\bauthor{\bsnm{Davis}, \binits{A.M.}}:
\bctitle{Requirements elicitation and elicitation technique selection: model
  for two knowledge-intensive software development processes}.
In: \bbtitle{36th Annual Hawaii International Conference on System Sciences,
  2003. Proceedings of The},
p. \bfpage{10}
(\byear{2003}).
\doiurl{10.1109/HICSS.2003.1174229}
\end{bchapter}
\endbibitem

\bibitem[\protect\citeauthoryear{Anders et~al.}{2023}]{anders2023userfeedback}
\begin{bchapter}
\bauthor{\bsnm{Anders}, \binits{M.}},
\bauthor{\bsnm{Obaidi}, \binits{M.}},
\bauthor{\bsnm{Specht}, \binits{A.}},
\bauthor{\bsnm{Paech}, \binits{B.}}:
\bctitle{What can be concluded from user feedback? — an empirical study}.
In: \bbtitle{2023 IEEE 31st International Requirements Engineering Conference
  Workshops (REW)},
pp. \bfpage{122}--\blpage{128}
(\byear{2023}).
\doiurl{10.1109/REW57809.2023.00027}
\end{bchapter}
\endbibitem

\bibitem[\protect\citeauthoryear{Anders et~al.}{2022}]{anders2022mentalmodels}
\begin{bchapter}
\bauthor{\bsnm{Anders}, \binits{M.}},
\bauthor{\bsnm{Obaidi}, \binits{M.}},
\bauthor{\bsnm{Paech}, \binits{B.}},
\bauthor{\bsnm{Schneider}, \binits{K.}}:
\bctitle{A study on the mental models of users concerning existing software}.
In: \beditor{\bsnm{Gervasi}, \binits{V.}},
\beditor{\bsnm{Vogelsang}, \binits{A.}} (eds.)
\bbtitle{Requirements Engineering: Foundation for Software Quality},
pp. \bfpage{235}--\blpage{250}.
\bpublisher{Springer},
\blocation{Cham}
(\byear{2022}).
\doiurl{10.1007/978-3-030-98464-9\_18}
\end{bchapter}
\endbibitem

\bibitem[\protect\citeauthoryear{Unterbusch
  et~al.}{2023}]{unterbusch2023explanation}
\begin{bchapter}
\bauthor{\bsnm{Unterbusch}, \binits{M.}},
\bauthor{\bsnm{Sadeghi}, \binits{M.}},
\bauthor{\bsnm{Fischbach}, \binits{J.}},
\bauthor{\bsnm{Obaidi}, \binits{M.}},
\bauthor{\bsnm{Vogelsang}, \binits{A.}}:
\bctitle{Explanation needs in app reviews: Taxonomy and automated detection}.
In: \bbtitle{REW}
(\byear{2023}).
\bcomment{IEEE}
\end{bchapter}
\endbibitem

\bibitem[\protect\citeauthoryear{Obaidi et~al.}{2026}]{obaidi2026usefulness}
\begin{bchapter}
\bauthor{\bsnm{Obaidi}, \binits{M.}},
\bauthor{\bsnm{Qengaj}, \binits{K.}},
\bauthor{\bsnm{Deters}, \binits{H.}},
\bauthor{\bsnm{Droste}, \binits{J.}},
\bauthor{\bsnm{Herrmann}, \binits{M.}},
\bauthor{\bsnm{Schneider}, \binits{K.}},
\bauthor{\bsnm{Klünder}, \binits{J.}}:
\bctitle{Understanding usefulness in developer explanations on stack overflow}.
In: \beditor{\bsnm{Guizzardi}, \binits{R.}},
\beditor{\bsnm{Ara{\'u}jo}, \binits{J.}} (eds.)
\bbtitle{Requirements Engineering: Foundation for Software Quality}.
\bpublisher{Springer},
\blocation{Cham}
(\byear{2026}).
\bcomment{Accepted for publication; not yet published}
\end{bchapter}
\endbibitem

\bibitem[\protect\citeauthoryear{Zowghi and
  Coulin}{2005}]{zowghi2005requirements}
\begin{bbook}
\bauthor{\bsnm{Zowghi}, \binits{D.}},
\bauthor{\bsnm{Coulin}, \binits{C.}}:
In: \beditor{\bsnm{Aurum}, \binits{A.}},
\beditor{\bsnm{Wohlin}, \binits{C.}} (eds.)
\bbtitle{Requirements Elicitation: A Survey of Techniques, Approaches, and
  Tools},
pp. \bfpage{19}--\blpage{46}.
\bpublisher{Springer},
\blocation{Berlin, Heidelberg}
(\byear{2005}).
\doiurl{10.1007/3-540-28244-0_2}
\end{bbook}
\endbibitem

\bibitem[\protect\citeauthoryear{Agarwal and
  Tanniru}{1990}]{agarwal1990interviewing}
\begin{barticle}
\bauthor{\bsnm{Agarwal}, \binits{R.}},
\bauthor{\bsnm{Tanniru}, \binits{M.R.}}:
\batitle{Knowledge acquisition using structured interviewing: An empirical
  investigation}.
\bjtitle{Journal of Management Information Systems}
\bvolume{7}(\bissue{1}),
\bfpage{123}--\blpage{140}
(\byear{1990})
\doiurl{10.1080/07421222.1990.11517884}
\end{barticle}
\endbibitem

\bibitem[\protect\citeauthoryear{Browne and Rogich}{2001}]{browne01elicitation}
\begin{barticle}
\bauthor{\bsnm{Browne}, \binits{G.J.}},
\bauthor{\bsnm{Rogich}, \binits{M.B.}}:
\batitle{An empirical investigation of user requirements elicitation: Comparing
  the effectiveness of prompting techniques}.
\bjtitle{Journal of Management Information Systems}
\bvolume{17}(\bissue{4}),
\bfpage{223}--\blpage{249}
(\byear{2001})
\doiurl{10.1080/07421222.2001.11045665}
\end{barticle}
\endbibitem

\bibitem[\protect\citeauthoryear{Marakas and
  Elam}{1998}]{marakas1998requirements}
\begin{barticle}
\bauthor{\bsnm{Marakas}, \binits{G.M.}},
\bauthor{\bsnm{Elam}, \binits{J.J.}}:
\batitle{Semantic structuring in analyst acquisition and representation of
  facts in requirements analysis}.
\bjtitle{Information Systems Research}
\bvolume{9}(\bissue{1}),
\bfpage{37}--\blpage{63}
(\byear{1998})
\doiurl{10.1287/isre.9.1.37}
\end{barticle}
\endbibitem

\bibitem[\protect\citeauthoryear{Fabian et~al.}{2010}]{fabian2010comparison}
\begin{barticle}
\bauthor{\bsnm{Fabian}, \binits{B.}},
\bauthor{\bsnm{G{\"u}rses}, \binits{S.}},
\bauthor{\bsnm{Heisel}, \binits{M.}},
\bauthor{\bsnm{Santen}, \binits{T.}},
\bauthor{\bsnm{Schmidt}, \binits{H.}}:
\batitle{A comparison of security requirements engineering methods}.
\bjtitle{Requirements engineering}
\bvolume{15},
\bfpage{7}--\blpage{40}
(\byear{2010})
\end{barticle}
\endbibitem

\bibitem[\protect\citeauthoryear{Droste et~al.}{2023}]{droste2023designing}
\begin{bchapter}
\bauthor{\bsnm{Droste}, \binits{J.}},
\bauthor{\bsnm{Deters}, \binits{H.}},
\bauthor{\bsnm{Puglisi}, \binits{J.}},
\bauthor{\bsnm{Kl{\"u}nder}, \binits{J.}}:
\bctitle{Designing end-user personas for explainability requirements using
  mixed methods research}.
In: \bbtitle{REW}
(\byear{2023}).
\bcomment{IEEE}
\end{bchapter}
\endbibitem

\bibitem[\protect\citeauthoryear{Corbridge
  et~al.}{1994}]{corbridge1994taxonomy}
\begin{barticle}
\bauthor{\bsnm{Corbridge}, \binits{C.}},
\bauthor{\bsnm{Rugg}, \binits{G.}},
\bauthor{\bsnm{Major}, \binits{N.P.}},
\bauthor{\bsnm{Shadbolt}, \binits{N.R.}},
\bauthor{\bsnm{Burton}, \binits{A.M.}}:
\batitle{Laddering: technique and tool use in knowledge acquisition}.
\bjtitle{Knowledge Acquisition}
\bvolume{6}(\bissue{3}),
\bfpage{315}--\blpage{341}
(\byear{1994})
\doiurl{10.1006/knac.1994.1016}
\end{barticle}
\endbibitem

\bibitem[\protect\citeauthoryear{Obaidi et~al.}{2025}]{obaidi2025elicitation}
\begin{bchapter}
\bauthor{\bsnm{Obaidi}, \binits{M.}},
\bauthor{\bsnm{Droste}, \binits{J.}},
\bauthor{\bsnm{Deters}, \binits{H.}},
\bauthor{\bsnm{Herrmann}, \binits{M.}},
\bauthor{\bsnm{Ochsner}, \binits{R.}},
\bauthor{\bsnm{Schneider}, \binits{K.}},
\bauthor{\bsnm{Klünder}, \binits{J.}}:
\bctitle{How to elicit explainability requirements? a comparison of interviews,
  focus groups, and surveys}.
In: \bbtitle{2025 IEEE 33rd International Requirements Engineering Conference
  (RE)},
pp. \bfpage{167}--\blpage{178}
(\byear{2025}).
\doiurl{10.1109/RE63999.2025.00025}
\end{bchapter}
\endbibitem

\bibitem[\protect\citeauthoryear{Ramos et~al.}{2021}]{ramos2021modeling}
\begin{bchapter}
\bauthor{\bsnm{Ramos}, \binits{H.}},
\bauthor{\bsnm{Fonseca}, \binits{M.}},
\bauthor{\bsnm{Ponciano}, \binits{L.}}:
\bctitle{Modeling and evaluating personas with software explainability
  requirements}.
In: \bbtitle{Human-Computer Interaction: 7th Iberoamerican Workshop, HCI-COLLAB
  2021, Sao Paulo, Brazil, September 8--10, 2021, Proceedings 7},
pp. \bfpage{136}--\blpage{149}
(\byear{2021})
\end{bchapter}
\endbibitem

\bibitem[\protect\citeauthoryear{Gr{\"u}ning
  et~al.}{2024}]{gruning2024stressful}
\begin{bchapter}
\bauthor{\bsnm{Gr{\"u}ning}, \binits{M.}},
\bauthor{\bsnm{Wolf}, \binits{T.}},
\bauthor{\bsnm{Trenz}, \binits{M.}}:
\bctitle{A stressful explanation: The dual effect of explainable artificial
  intelligence in personal health management}.
In: \bbtitle{Proceedings of the 57th Hawaii International Conference on System
  Sciences}
(\byear{2024})
\end{bchapter}
\endbibitem

\bibitem[\protect\citeauthoryear{Nunes and Jannach}{2017}]{nunes2017systematic}
\begin{botherref}
\oauthor{\bsnm{Nunes}, \binits{I.}},
\oauthor{\bsnm{Jannach}, \binits{D.}}:
A systematic review and taxonomy of explanations in decision support and
  recommender systems.
User Modeling and User-Adapted Interaction
\textbf{27}
(2017)
\end{botherref}
\endbibitem

\bibitem[\protect\citeauthoryear{Speith}{2022}]{speith2022XAITaxonomies}
\begin{bchapter}
\bauthor{\bsnm{Speith}, \binits{T.}}:
\bctitle{A review of taxonomies of explainable artificial intelligence (xai)
  methods}.
In: \bbtitle{Proceedings of the 2022 ACM Conference on Fairness,
  Accountability, and Transparency}.
\bsertitle{FAccT '22},
pp. \bfpage{2239}--\blpage{2250}.
\bpublisher{Association for Computing Machinery},
\blocation{New York, NY, USA}
(\byear{2022}).
\doiurl{10.1145/3531146.3534639}
\end{bchapter}
\endbibitem

\bibitem[\protect\citeauthoryear{Obaidi et~al.}{2025}]{obaidi2025mood}
\begin{bchapter}
\bauthor{\bsnm{Obaidi}, \binits{M.}},
\bauthor{\bsnm{Droste}, \binits{J.}},
\bauthor{\bsnm{Deters}, \binits{H.}},
\bauthor{\bsnm{Herrmann}, \binits{M.}},
\bauthor{\bsnm{Klünder}, \binits{J.}},
\bauthor{\bsnm{Schneider}, \binits{K.}}:
\bctitle{Do users' explainability needs in software change with mood?}
In: \beditor{\bsnm{Hess}, \binits{A.}},
\beditor{\bsnm{Susi}, \binits{A.}} (eds.)
\bbtitle{Requirements Engineering: Foundation for Software Quality},
pp. \bfpage{56}--\blpage{71}.
\bpublisher{Springer},
\blocation{Cham}
(\byear{2025}).
\doiurl{10.1007/978-3-031-88531-0\_5}
\end{bchapter}
\endbibitem

\bibitem[\protect\citeauthoryear{Deters et~al.}{2024}]{deters2024qualitymodel}
\begin{bchapter}
\bauthor{\bsnm{Deters}, \binits{H.}},
\bauthor{\bsnm{Droste}, \binits{J.}},
\bauthor{\bsnm{Obaidi}, \binits{M.}},
\bauthor{\bsnm{Schneider}, \binits{K.}}:
\bctitle{How explainable is your system? towards a quality model for
  explainability}.
In: \beditor{\bsnm{Mendez}, \binits{D.}},
\beditor{\bsnm{Moreira}, \binits{A.}} (eds.)
\bbtitle{Requirements Engineering: Foundation for Software Quality},
pp. \bfpage{3}--\blpage{19}.
\bpublisher{Springer},
\blocation{Cham}
(\byear{2024}).
\doiurl{10.1007/978-3-031-57327-9\_1}
\end{bchapter}
\endbibitem

\bibitem[\protect\citeauthoryear{Obaidi et~al.}{2025a}]{obaidi2025explainreqs}
\begin{bchapter}
\bauthor{\bsnm{Obaidi}, \binits{M.}},
\bauthor{\bsnm{Droste}, \binits{J.}},
\bauthor{\bsnm{Deters}, \binits{H.}},
\bauthor{\bsnm{Herrmann}, \binits{M.}},
\bauthor{\bsnm{Schneider}, \binits{K.}},
\bauthor{\bsnm{Klünder}, \binits{J.}},
\bauthor{\bsnm{Villamizar}, \binits{H.}},
\bauthor{\bsnm{Fischbach}, \binits{J.}},
\bauthor{\bsnm{Krätzig}, \binits{S.}}:
\bctitle{Automatic generation of explainability requirements and software
  explanations from user reviews}.
In: \bbtitle{2025 IEEE 33rd International Requirements Engineering Conference
  Workshops (REW)},
pp. \bfpage{49}--\blpage{58}
(\byear{2025}).
\doiurl{10.1109/REW66121.2025.00011}
\end{bchapter}
\endbibitem

\bibitem[\protect\citeauthoryear{Obaidi et~al.}{2025b}]{obaidi2025appfeatures}
\begin{bchapter}
\bauthor{\bsnm{Obaidi}, \binits{M.}},
\bauthor{\bsnm{Qengaj}, \binits{K.}},
\bauthor{\bsnm{Droste}, \binits{J.}},
\bauthor{\bsnm{Deters}, \binits{H.}},
\bauthor{\bsnm{Herrmann}, \binits{M.}},
\bauthor{\bsnm{Schmid}, \binits{E.}},
\bauthor{\bsnm{Schneider}, \binits{K.}},
\bauthor{\bsnm{Klünder}, \binits{J.}}:
\bctitle{From app features to explanation needs: Analyzing correlations and
  predictive potential}.
In: \bbtitle{2025 IEEE 33rd International Requirements Engineering Conference
  Workshops (REW)},
pp. \bfpage{99}--\blpage{106}
(\byear{2025}).
\doiurl{10.1109/REW66121.2025.00017}
\end{bchapter}
\endbibitem

\bibitem[\protect\citeauthoryear{Deters et~al.}{2025a}]{deters2025metrics}
\begin{barticle}
\bauthor{\bsnm{Deters}, \binits{H.}},
\bauthor{\bsnm{Droste}, \binits{J.}},
\bauthor{\bsnm{Obaidi}, \binits{M.}},
\bauthor{\bsnm{Schneider}, \binits{K.}}:
\batitle{Exploring the means to measure explainability: Metrics, heuristics and
  questionnaires}.
\bjtitle{Information and Software Technology}
\bvolume{181},
\bfpage{107682}
(\byear{2025})
\doiurl{10.1016/j.infsof.2025.107682}
\end{barticle}
\endbibitem

\bibitem[\protect\citeauthoryear{Deters
  et~al.}{2025b}]{deters2025explanationcatalog}
\begin{bchapter}
\bauthor{\bsnm{Deters}, \binits{H.}},
\bauthor{\bsnm{Reinhardt}, \binits{L.}},
\bauthor{\bsnm{Droste}, \binits{J.}},
\bauthor{\bsnm{Obaidi}, \binits{M.}},
\bauthor{\bsnm{Schneider}, \binits{K.}}:
\bctitle{Identifying explanation needs: Towards a catalog of user-based
  indicators}.
In: \bbtitle{2025 IEEE 33rd International Requirements Engineering Conference
  (RE)},
pp. \bfpage{31}--\blpage{42}
(\byear{2025}).
\doiurl{10.1109/RE63999.2025.00014}
\end{bchapter}
\endbibitem

\bibitem[\protect\citeauthoryear{Obaidi et~al.}{2025}]{obaidi2025appknowledge}
\begin{bchapter}
\bauthor{\bsnm{Obaidi}, \binits{M.}},
\bauthor{\bsnm{Fischbach}, \binits{J.}},
\bauthor{\bsnm{Herrmann}, \binits{M.}},
\bauthor{\bsnm{Deters}, \binits{H.}},
\bauthor{\bsnm{Droste}, \binits{J.}},
\bauthor{\bsnm{Klünder}, \binits{J.}},
\bauthor{\bsnm{Schneider}, \binits{K.}}:
\bctitle{How does users' app knowledge influence the preferred level of detail
  and format of software explanations?}
In: \beditor{\bsnm{Hess}, \binits{A.}},
\beditor{\bsnm{Susi}, \binits{A.}} (eds.)
\bbtitle{Requirements Engineering: Foundation for Software Quality},
pp. \bfpage{106}--\blpage{122}.
\bpublisher{Springer},
\blocation{Cham}
(\byear{2025}).
\doiurl{10.1007/978-3-031-88531-0\_8}
\end{bchapter}
\endbibitem

\bibitem[\protect\citeauthoryear{Harrison and
  Rutström}{2008}]{hypotheticalBiasPlott}
\begin{bchapter}
\bauthor{\bsnm{Harrison}, \binits{G.W.}},
\bauthor{\bsnm{Rutström}, \binits{E.E.}}:
\bctitle{Chapter 81 experimental evidence on the existence of hypothetical bias
  in value elicitation methods}.
In: \beditor{\bsnm{Plott}, \binits{C.R.}},
\beditor{\bsnm{Smith}, \binits{V.L.}} (eds.)
\bbtitle{Handbook of Experimental Economics Results}
vol. \bseriesno{1},
pp. \bfpage{752}--\blpage{767}.
\bpublisher{Elsevier},
\blocation{Amsterdam}
(\byear{2008}).
\doiurl{10.1016/S1574-0722(07)00081-9}
\end{bchapter}
\endbibitem

\bibitem[\protect\citeauthoryear{Deters et~al.}{2024}]{deters2024pulse}
\begin{bchapter}
\bauthor{\bsnm{Deters}, \binits{H.}},
\bauthor{\bsnm{Droste}, \binits{J.}},
\bauthor{\bsnm{Schneider}, \binits{K.}}:
\bctitle{On the pulse of requirements elicitation: Physiological triggers and
  explainability needs}.
In: \bbtitle{REFSQ Workshops}.
\bpublisher{CEUR Workshop Proceedings},
\blocation{Aachen, Germany}
(\byear{2024})
\end{bchapter}
\endbibitem

\bibitem[\protect\citeauthoryear{Droste
  et~al.}{2026}]{droste2026misunderstandings}
\begin{bchapter}
\bauthor{\bsnm{Droste}, \binits{J.}},
\bauthor{\bsnm{Deters}, \binits{H.}},
\bauthor{\bsnm{Kirchhoff}, \binits{C.}},
\bauthor{\bsnm{Nagel}, \binits{L.}},
\bauthor{\bsnm{Obaidi}, \binits{M.}},
\bauthor{\bsnm{Schneider}, \binits{K.}}:
\bctitle{Misunderstandings by design: Using erroneous tutorials to induce
  mental model conflicts and the need for explanations}.
In: \beditor{\bsnm{Guizzardi}, \binits{R.}},
\beditor{\bsnm{Ara{\'u}jo}, \binits{J.}} (eds.)
\bbtitle{Requirements Engineering: Foundation for Software Quality},
pp. \bfpage{20}--\blpage{35}.
\bpublisher{Springer},
\blocation{Cham}
(\byear{2026}).
\doiurl{10.1007/978-3-032-21423-2_2}
\end{bchapter}
\endbibitem

\bibitem[\protect\citeauthoryear{Chazette et~al.}{2022}]{chazette2022framework}
\begin{bchapter}
\bauthor{\bsnm{Chazette}, \binits{L.}},
\bauthor{\bsnm{Klös}, \binits{V.}},
\bauthor{\bsnm{Herzog}, \binits{F.}},
\bauthor{\bsnm{Schneider}, \binits{K.}}:
\bctitle{Requirements on explanations: A quality framework for explainability}.
In: \bbtitle{RE}
(\byear{2022})
\end{bchapter}
\endbibitem

\bibitem[\protect\citeauthoryear{Obaidi et~al.}{2026a}]{obaidi2026guidelineReq}
\begin{bchapter}
\bauthor{\bsnm{Obaidi}, \binits{M.}},
\bauthor{\bsnm{Droste}, \binits{J.}},
\bauthor{\bsnm{Deters}, \binits{H.}},
\bauthor{\bsnm{Herrmann}, \binits{M.}},
\bauthor{\bsnm{Krahl}, \binits{M.}},
\bauthor{\bsnm{Schneider}, \binits{K.}}:
\bctitle{From quality properties to practice: a guideline and workflow for
  explainability requirements}.
In: \bbtitle{2026 IEEE 34th International Requirements Engineering Conference
  (RE)},
pp. \bfpage{1}--\blpage{13}
(\byear{2026}).
\doiurl{10.1109/RE68928.2026.00024} .
\bcomment{IEEE}.
\burl{https://ieeexplore.ieee.org/document/11676801/}
\end{bchapter}
\endbibitem

\bibitem[\protect\citeauthoryear{Obaidi et~al.}{2026b}]{obaidi2026guidelineExp}
\begin{bchapter}
\bauthor{\bsnm{Obaidi}, \binits{M.}},
\bauthor{\bsnm{Kremser}, \binits{J.-C.}},
\bauthor{\bsnm{Deters}, \binits{H.}},
\bauthor{\bsnm{Droste}, \binits{J.}},
\bauthor{\bsnm{Herrmann}, \binits{M.}},
\bauthor{\bsnm{Schneider}, \binits{K.}}:
\bctitle{Writing better software explanations: A guideline-based approach}.
In: \bbtitle{2026 IEEE 34th International Requirements Engineering Conference
  (RE)},
pp. \bfpage{1}--\blpage{13}
(\byear{2026}).
\doiurl{10.1109/RE68928.2026.00016} .
\bcomment{IEEE}.
\burl{https://ieeexplore.ieee.org/document/11676640/}
\end{bchapter}
\endbibitem

\bibitem[\protect\citeauthoryear{Pacheco
  et~al.}{2018}]{pacheco2018requirements}
\begin{barticle}
\bauthor{\bsnm{Pacheco}, \binits{C.}},
\bauthor{\bsnm{Garc{\'\i}a}, \binits{I.}},
\bauthor{\bsnm{Reyes}, \binits{M.}}:
\batitle{Requirements elicitation techniques: a systematic literature review
  based on the maturity of the techniques}.
\bjtitle{IET Software}
\bvolume{12}(\bissue{4}),
\bfpage{365}--\blpage{378}
(\byear{2018})
\end{barticle}
\endbibitem

\bibitem[\protect\citeauthoryear{Mishra et~al.}{2008}]{mishra2008successful}
\begin{bchapter}
\bauthor{\bsnm{Mishra}, \binits{D.}},
\bauthor{\bsnm{Mishra}, \binits{A.}},
\bauthor{\bsnm{Yazici}, \binits{A.}}:
\bctitle{Successful requirement elicitation by combining requirement
  engineering techniques}.
In: \bbtitle{2008 First International Conference on the Applications of Digital
  Information and Web Technologies (ICADIWT)},
pp. \bfpage{258}--\blpage{263}
(\byear{2008}).
\bcomment{IEEE}
\end{bchapter}
\endbibitem

\bibitem[\protect\citeauthoryear{Younas et~al.}{2017}]{younas2017non}
\begin{barticle}
\bauthor{\bsnm{Younas}, \binits{M.}},
\bauthor{\bsnm{Jawawi}, \binits{D.}},
\bauthor{\bsnm{Ghani}, \binits{I.}},
\bauthor{\bsnm{Kazmi}, \binits{R.}}:
\batitle{Non-functional requirements elicitation guideline for agile methods}.
\bjtitle{Journal of Telecommunication, Electronic and Computer Engineering
  (JTEC)}
\bvolume{9}(\bissue{3-4}),
\bfpage{137}--\blpage{142}
(\byear{2017})
\end{barticle}
\endbibitem

\bibitem[\protect\citeauthoryear{Alflen et~al.}{2020}]{alflen2020model}
\begin{bchapter}
\bauthor{\bsnm{Alflen}, \binits{N.C.}},
\bauthor{\bsnm{Prado}, \binits{E.P.}},
\bauthor{\bsnm{Grotta}, \binits{A.}}:
\bctitle{A model for evaluating requirements elicitation techniques in software
  development projects.}
In: \bbtitle{ICEIS (2)},
pp. \bfpage{242}--\blpage{249}
(\byear{2020})
\end{bchapter}
\endbibitem

\bibitem[\protect\citeauthoryear{Burton et~al.}{1990}]{burton1990elicitation}
\begin{barticle}
\bauthor{\bsnm{Burton}, \binits{A.M.}},
\bauthor{\bsnm{Shadbolt}, \binits{N.R.}},
\bauthor{\bsnm{Rugg}, \binits{G.}},
\bauthor{\bsnm{Hedgecock}, \binits{A.P.}}:
\batitle{The efficacy of knowledge elicitation techniques: a comparison across
  domains and levels of expertise}.
\bjtitle{Knowledge Acquisition}
\bvolume{2}(\bissue{2}),
\bfpage{167}--\blpage{178}
(\byear{1990})
\doiurl{10.1016/S1042-8143(05)80010-X}
\end{barticle}
\endbibitem

\bibitem[\protect\citeauthoryear{Anwar and Razali}{2012}]{anwar2012practical}
\begin{barticle}
\bauthor{\bsnm{Anwar}, \binits{F.}},
\bauthor{\bsnm{Razali}, \binits{R.}}:
\batitle{A practical guide to requirements elicitation techniques selection-an
  empirical study}.
\bjtitle{Middle-East Journal of Scientific Research}
\bvolume{11}(\bissue{8}),
\bfpage{1059}--\blpage{1067}
(\byear{2012})
\end{barticle}
\endbibitem

\bibitem[\protect\citeauthoryear{Alflen et~al.}{2021}]{alflen2021using}
\begin{bchapter}
\bauthor{\bsnm{Alflen}, \binits{N.C.}},
\bauthor{\bsnm{C{\'a}ssia}, \binits{L.}},
\bauthor{\bsnm{Prado}, \binits{E.P.}},
\bauthor{\bsnm{Grotta}, \binits{A.}}:
\bctitle{Using combined techniques for requirements elicitation: A brazilian
  case study.}
In: \bbtitle{ICEIS (2)},
pp. \bfpage{241}--\blpage{248}
(\byear{2021})
\end{bchapter}
\endbibitem

\bibitem[\protect\citeauthoryear{Jiang et~al.}{2005}]{jiang2005combining}
\begin{bchapter}
\bauthor{\bsnm{Jiang}, \binits{L.}},
\bauthor{\bsnm{Eberlein}, \binits{A.}},
\bauthor{\bsnm{Far}, \binits{B.H.}}:
\bctitle{Combining requirements engineering techniques-theory and case study}.
In: \bbtitle{12th IEEE International Conference and Workshops on the
  Engineering of Computer-Based Systems (ECBS'05)},
pp. \bfpage{105}--\blpage{112}
(\byear{2005}).
\bcomment{IEEE}
\end{bchapter}
\endbibitem

\bibitem[\protect\citeauthoryear{Sabahat et~al.}{2010}]{sabahat2010iterative}
\begin{bchapter}
\bauthor{\bsnm{Sabahat}, \binits{N.}},
\bauthor{\bsnm{Iqbal}, \binits{F.}},
\bauthor{\bsnm{Azam}, \binits{F.}},
\bauthor{\bsnm{Javed}, \binits{M.Y.}}:
\bctitle{An iterative approach for global requirements elicitation: A case
  study analysis}.
In: \bbtitle{2010 International Conference on Electronics and Information
  Engineering},
vol. \bseriesno{1},
pp. \bfpage{1}--\blpage{361}
(\byear{2010}).
\bcomment{IEEE}
\end{bchapter}
\endbibitem

\bibitem[\protect\citeauthoryear{Tiwari and
  Rathore}{2017}]{tiwari2017methodology}
\begin{botherref}
\oauthor{\bsnm{Tiwari}, \binits{S.}},
\oauthor{\bsnm{Rathore}, \binits{S.S.}}:
A methodology for the selection of requirement elicitation techniques.
arXiv preprint arXiv:1709.08481
(2017)
\end{botherref}
\endbibitem

\bibitem[\protect\citeauthoryear{Krueger}{2014}]{krueger2014focus}
\begin{bbook}
\bauthor{\bsnm{Krueger}, \binits{R.A.}}:
\bbtitle{Focus Groups: A Practical Guide for Applied Research}.
\bpublisher{Sage publications},
\blocation{Thousand Oaks, CA}
(\byear{2014})
\end{bbook}
\endbibitem

\bibitem[\protect\citeauthoryear{Fehlmann and
  Kranich}{2013}]{fehlmann2013customer}
\begin{bchapter}
\bauthor{\bsnm{Fehlmann}, \binits{T.}},
\bauthor{\bsnm{Kranich}, \binits{E.}}:
\bctitle{Customer-driven software product development software products for the
  social media world--a case study}.
In: \bbtitle{Systems, Software and Services Process Improvement: 20th European
  Conference, EuroSPI 2013, Dundalk, Ireland, June 25-27, 2013. Proceedings
  20},
pp. \bfpage{300}--\blpage{312}
(\byear{2013}).
\bcomment{Springer}
\end{bchapter}
\endbibitem

\bibitem[\protect\citeauthoryear{Carod and Cechich}{2010}]{carod2010cognitive}
\begin{bchapter}
\bauthor{\bsnm{Carod}, \binits{N.M.}},
\bauthor{\bsnm{Cechich}, \binits{A.}}:
\bctitle{Cognitive profiles in understanding and prioritizing requirements: a
  case study}.
In: \bbtitle{2010 Fifth International Conference on Software Engineering
  Advances},
pp. \bfpage{341}--\blpage{346}
(\byear{2010}).
\bcomment{IEEE}
\end{bchapter}
\endbibitem

\bibitem[\protect\citeauthoryear{Engelbrektsson
  et~al.}{2000}]{engelbrektsson2000eliciting}
\begin{bchapter}
\bauthor{\bsnm{Engelbrektsson}, \binits{P.}},
\bauthor{\bsnm{Yesil}, \binits{{\"O}.}},
\bauthor{\bsnm{Karlsson}, \binits{I.}}:
\bctitle{Eliciting customer requirements in focus group interviews: can
  efficiency be increased}.
In: \bbtitle{7th International Product Development Management Conference},
pp. \bfpage{29}--\blpage{30}
(\byear{2000}).
\bcomment{Citeseer}
\end{bchapter}
\endbibitem

\bibitem[\protect\citeauthoryear{Stapel et~al.}{2009}]{stapel2009flow}
\begin{bchapter}
\bauthor{\bsnm{Stapel}, \binits{K.}},
\bauthor{\bsnm{Knauss}, \binits{E.}},
\bauthor{\bsnm{Schneider}, \binits{K.}}:
\bctitle{Using flow to improve communication of requirements in globally
  distributed software projects}.
In: \bbtitle{2009 Collaboration and Intercultural Issues on Requirements:
  Communication, Understanding and Softskills},
pp. \bfpage{5}--\blpage{14}
(\byear{2009})
\end{bchapter}
\endbibitem

\bibitem[\protect\citeauthoryear{Wohlin
  et~al.}{2024}]{wohlin2024experimentation}
\begin{bbook}
\bauthor{\bsnm{Wohlin}, \binits{C.}},
\bauthor{\bsnm{Runeson}, \binits{P.}},
\bauthor{\bsnm{Höst}, \binits{M.}},
\bauthor{\bsnm{Ohlsson}, \binits{M.C.}},
\bauthor{\bsnm{Regnell}, \binits{B.}},
\bauthor{\bsnm{Wesslén}, \binits{A.}}:
\bbtitle{Experimentation in Software Engineering},
\bedition{2}nd edn.,
p. \bfpage{274}.
\bpublisher{Springer},
\blocation{Berlin, Heidelberg}
(\byear{2024}).
\doiurl{10.1007/978-3-662-69306-3}
\end{bbook}
\endbibitem

\bibitem[\protect\citeauthoryear{Basili and
  Rombach}{1988}]{basili1988goaltemplate}
\begin{barticle}
\bauthor{\bsnm{Basili}, \binits{V.R.}},
\bauthor{\bsnm{Rombach}, \binits{H.D.}}:
\batitle{The tame project: towards improvement-oriented software environments}.
\bjtitle{IEEE Transactions on Software Engineering}
\bvolume{14}(\bissue{6}),
\bfpage{758}--\blpage{773}
(\byear{1988})
\doiurl{10.1109/32.6156}
\end{barticle}
\endbibitem

\bibitem[\protect\citeauthoryear{Caldiera and Rombach}{1994}]{caldiera1994goal}
\begin{botherref}
\oauthor{\bsnm{Caldiera}, \binits{V.R.B.G.}},
\oauthor{\bsnm{Rombach}, \binits{H.D.}}:
The goal question metric approach.
Encyclopedia of software engineering,
528--532
(1994)
\end{botherref}
\endbibitem

\bibitem[\protect\citeauthoryear{Cohen}{1960}]{cohen1960kappa}
\begin{botherref}
\oauthor{\bsnm{Cohen}, \binits{J.}}:
A coefficient of agreement for nominal scales.
Educational and Psychological Measurement
\textbf{20}(1)
(1960)
\end{botherref}
\endbibitem

\bibitem[\protect\citeauthoryear{Fleiss}{1971}]{fleiss1971measuring}
\begin{botherref}
\oauthor{\bsnm{Fleiss}, \binits{J.L.}}:
Measuring nominal scale agreement among many raters.
Psychological Bulletin
\textbf{76}(5)
(1971)
\end{botherref}
\endbibitem

\bibitem[\protect\citeauthoryear{Landis and Koch}{1977}]{landis1977measurement}
\begin{botherref}
\oauthor{\bsnm{Landis}, \binits{J.}},
\oauthor{\bsnm{Koch}, \binits{G.}}:
The measurement of observer agreement for categorical data.
Biometrics
\textbf{33 1}
(1977)
\end{botherref}
\endbibitem

\bibitem[\protect\citeauthoryear{Obaidi
  et~al.}{2026a}]{obaidi2026multidimensionaltaxonomy}
\begin{botherref}
\oauthor{\bsnm{Obaidi}, \binits{M.}},
\oauthor{\bsnm{Herrmann}, \binits{M.}},
\oauthor{\bsnm{Schneider}, \binits{K.}}:
Developing and Refining a Multidimensional Taxonomy of Explanation Needs in App
  Reviews.
arXiv preprint arXiv:2611.36661
(2026).
\url{https://arxiv.org/abs/2611.36661}
\end{botherref}
\endbibitem

\bibitem[\protect\citeauthoryear{Obaidi et~al.}{2026b}]{obaidi2026replication}
\begin{botherref}
\oauthor{\bsnm{Obaidi}, \binits{M.}},
\oauthor{\bsnm{Droste}, \binits{J.}},
\oauthor{\bsnm{Deters}, \binits{H.}},
\oauthor{\bsnm{Herrmann}, \binits{M.}},
\oauthor{\bsnm{Ochsner}, \binits{R.}},
\oauthor{\bsnm{Klünder}, \binits{J.}},
\oauthor{\bsnm{Schneider}, \binits{K.}}:
Replication Package: Eliciting Explainability Requirements: Comparing Methods
  and the Role of Taxonomy Use.
Zenodo
(2026).
\doiurl{10.5281/zenodo.23920698}
\end{botherref}
\endbibitem

\bibitem[\protect\citeauthoryear{Droste et~al.}{2026}]{droste2026immersive}
\begin{bchapter}
\bauthor{\bsnm{Droste}, \binits{J.}},
\bauthor{\bsnm{Fuchs}, \binits{R.}},
\bauthor{\bsnm{Deters}, \binits{H.}},
\bauthor{\bsnm{Obaidi}, \binits{M.}},
\bauthor{\bsnm{Dockhorn}, \binits{A.}},
\bauthor{\bsnm{Schneider}, \binits{K.}}:
\bctitle{Immersive and enjoyable explanations on distinct explainability
  requirements in games}.
In: \beditor{\bsnm{Guizzardi}, \binits{R.}},
\beditor{\bsnm{Ara{\'u}jo}, \binits{J.}} (eds.)
\bbtitle{Requirements Engineering: Foundation for Software Quality},
pp. \bfpage{3}--\blpage{19}.
\bpublisher{Springer},
\blocation{Cham}
(\byear{2026}).
\doiurl{10.1007/978-3-032-21423-2_1}
\end{bchapter}
\endbibitem

\end{thebibliography}
